\documentclass[11pt]{article}

\newcommand{\R}{\mathbb{R}}
\newcommand{\Z}{\mathbb{Z}}
\newcommand{\E}{\mathbb{E}}
\newcommand{\Ex}[2]{\E_{#1}[#2]}
\newcommand{\1}{\mathbf{1}}
\newcommand{\indicator}[1]{\1\{#1\}}
\newcommand{\Cost}{\mathrm{Cost}}
\newcommand{\TV}{\operatorname{TV}}
\newcommand{\OPT}{\operatorname{OPT}}
\newcommand{\ALG}{\operatorname{ALG}}
\newcommand{\Flips}{\mathsf{Flips}}
\newcommand{\argmin}{\operatorname*{arg\,min}}

\usepackage[T1]{fontenc}
\usepackage[top=1in,bottom=1in,left=1.25in,right=1.25in]{geometry}
\usepackage{amsmath,amsthm,amssymb,mathtools,microtype}
\usepackage{palatino}
\usepackage[scaled=.95]{helvet}
\usepackage{eulerpx}
\DeclareMathAlphabet{\mathpazocal}{OMS}{zplm}{m}{n}
\DeclareRobustCommand*{\mathcal}[1]{\mathpazocal{#1}}
\DeclarePairedDelimiter{\parens}{\lparen}{\rparen}
\usepackage{csquotes}
\usepackage{thm-restate}
\usepackage{enumitem}
\setlist[enumerate,1]{leftmargin=1.5em}
\usepackage{needspace}
\usepackage[dvipsnames]{xcolor}
\usepackage{booktabs,tikz}
\usetikzlibrary{arrows.meta}
\usepackage{todonotes}
\usepackage{float}
\usepackage{subcaption}
\usepackage[pdfstartview=FitH,pdfpagemode=UseNone,pagebackref,colorlinks,
  linkcolor=NavyBlue,citecolor=OliveGreen,urlcolor=NavyBlue]{hyperref}
\usepackage[capitalize,nameinlink,noabbrev]{cleveref}

\let\PrSymbol\Pr
\renewcommand{\Pr}[2]{\PrSymbol_{#1}\{#2\}}

\renewcommand*{\backref}[1]{}
\renewcommand*{\backrefalt}[4]{%
  \ifcase#1\relax
  \or {\small\textcolor{black!65}{(Cited on p.~#2.)}}%
  \else {\small\textcolor{black!65}{(Cited on pp.~#2.)}}%
  \fi
}

\crefname{theorem}{Theorem}{Theorems}
\crefname{lemma}{Lemma}{Lemmas}
\crefname{claim}{Claim}{Claims}
\crefname{proposition}{Proposition}{Propositions}
\crefname{corollary}{Corollary}{Corollaries}
\crefname{section}{Section}{Sections}
\crefname{subsection}{Section}{Sections}
\crefname{figure}{Figure}{Figures}
\crefname{equation}{Equation}{Equations}
\Crefname{theorem}{Theorem}{Theorems}
\Crefname{lemma}{Lemma}{Lemmas}
\Crefname{claim}{Claim}{Claims}
\Crefname{proposition}{Proposition}{Propositions}
\Crefname{corollary}{Corollary}{Corollaries}
\Crefname{section}{Section}{Sections}
\Crefname{subsection}{Section}{Sections}
\Crefname{figure}{Figure}{Figures}
\Crefname{equation}{Equation}{Equations}
\newtheorem{theorem}{Theorem}

\crefalias{keylemma}{lemma}
\newtheorem{claim}{Claim}
\newtheorem{proposition}{Proposition}
\newtheorem{corollary}{Corollary}
\newtheorem{fact}{Fact}[section]
\theoremstyle{definition}
\newtheorem{definition}{Definition}[section]

\title{Optimal Online Metric Matching on the Line}
\author{Parth Gor\thanks{\href{mailto:parth-gor@uiowa.edu}{\texttt{parth-gor@uiowa.edu}}}
  \qquad Sourya Roy\thanks{\href{mailto:sourya-roy@uiowa.edu}{\texttt{sourya-roy@uiowa.edu}}}\\[0.3em]
  \normalsize University of Iowa}
\date{}
\begin{document}
\maketitle

\begin{abstract}
Online minimum-cost metric matching was introduced more than three
decades ago by Kalyanasundaram and Pruhs and, independently, by Khuller,
Mitchell, and Vazirani, who gave a $(2n-1)$-competitive algorithm for
every metric, including the line. On the line, this was later improved
to $O(\log n)$ by Gupta and Lewi (randomized) and by Raghvendra
(deterministic). Despite extensive study of the problem and its many
variants, no further improvement over $O(\log n)$ has been achieved. Recently (and perhaps surprisingly),
Peserico and Scquizzato (ICALP~2021) proved a lower
bound of $\Omega(\sqrt{\log n})$ for any randomized algorithm. Thus, even for the line, one of the
most basic metrics, the optimal competitive ratio has long remained
elusive. We give an
$O(\sqrt{\log n})$-competitive randomized algorithm, matching the
$\Omega(\sqrt{\log n})$ lower bound, and therefore, settling the optimal competitive ratio on the line.

Remarkably, our algorithm is only a slight modification of the
\textit{permutation algorithm}, which both Kalyanasundaram and Pruhs and
Khuller, Mitchell, and Vazirani used to obtain their
$(2n-1)$-competitive bound. Moreover, the analysis splits cleanly into
two independent parts. The first reduces the analysis of the online
cost to an abstract variational inequality for functions on the line,
and the second proves this inequality through a geometric argument.

\end{abstract}

\setcounter{tocdepth}{2}

\section{Introduction}\label{sec:introduction}

In the online minimum-cost metric matching problem, $n$ servers in a
metric space are given in advance and $n$ requests arrive one at a time in the same metric space.
Upon arrival, each request must be matched to a server that is still
unoccupied, and this choice is final. The goal is to minimize the
total distance between each request and its matched server.
In this paper, we study this problem on the line metric, where servers
and requests are points on the real line and the distance between two
points $x$ and $y$ is $|x-y|$.

Let $\ALG$ denote the cost of an online algorithm, and let $\OPT$ denote
the cost of an optimal offline matching of the entire input. We work within the
oblivious-adversary model, in which the input is fixed before the online
algorithm runs, independently of its random choices. A randomized
algorithm is $\rho(n)$-competitive in this model if
$\Ex{}{\ALG}\le\rho(n)\,\OPT$ for every such input.

Online metric matching was introduced more than three decades ago,
independently by Kalyanasundaram and Pruhs~\cite{KP93} and by Khuller,
Mitchell, and Vazirani~\cite{KMV94}. Both papers gave a deterministic
\((2n-1)\)-competitive algorithm, \textsc{Permutation}, for arbitrary metrics.
Moreover, they showed that this ratio is tight for deterministic algorithms. For
randomized algorithms against an oblivious adversary, Gupta and Lewi~\cite{GL12} gave an $O(\log n)$-competitive
algorithm for metrics of constant doubling dimension which include the
line. More recently, Gor, Roy, and Varadarajan~\cite{GRV26} gave a
reassignment-based algorithm which among other results recovers the
randomized $O(\log n)$ bound for metrics of constant doubling dimension. A logarithmic competitive ratio is also known in the deterministic
setting, due to Raghvendra~\cite{R18}, whose result builds on earlier
work including their own~\cite{R16} and that of Nayyar and
Raghvendra~\cite{NR17}. Raghvendra~\cite{R18} also showed that their
analysis is tight, with a matching lower bound of $\Omega(\log n)$.

The problem has also been studied extensively in other settings, such
as matching with recourse~\cite{GKS20,MN25,DRS26}, random-order and
stochastic arrivals~\cite{R16,GGPW19,BFP23}, matching with
delays~\cite{EKW16}, servers with capacities~\cite{KP00}, and
algorithms with advice~\cite{CN24}.

While the matching problem on the line has received considerable attention in
the literature, establishing its optimal competitive ratio has remained
a challenging open problem. In fact, until recently no superconstant
lower bound was known for randomized algorithms on the line. In 2021,
Peserico and Scquizzato~\cite{PS21}, using a very short and elegant
argument, proved that no randomized algorithm can be
$o(\sqrt{\log n})$-competitive. In this work, we present an
$O(\sqrt{\log n})$-competitive randomized algorithm, thus establishing
the optimal competitive ratio on the line against an oblivious
adversary.

\paragraph*{Statement of AI usage.}
The algorithm and its analysis were obtained almost entirely
autonomously by ChatGPT-6 Astra. In September 2026, we
undertook this project to explore the ability of AI models to solve
long-standing problems. Interestingly, even after running for a long
time, the model initially made no meaningful progress. We then asked it
to consider only the reassignment framework~\cite{BBGN14,GRV26} for
designing the algorithm, and it obtained the current result within a
very short time. Having appreciated the simplicity of the algorithm and
the elegance of the analysis (particularly the geometric argument), we
decided to write up this result and share it with the broader community.
Our contribution has been in verifying, refining, and simplifying the
proofs, and in developing the exposition. We also used GPT-6 Astra to develop
alternative proofs of the variation bound in \cref{sec:static-motion}, and
GPT-6.2 Astra, Sol, and Claude Sonnet and Opus 5.5 to help with the writing and
exposition.

\subsection{\textnormal{\textsc{Biased Permutation}} and the main result}\label{sec:algorithm}

We begin by recalling \textsc{Permutation}, the deterministic algorithm
of Kalyanasundaram and Pruhs~\cite{KP93} and Khuller, Mitchell, and
Vazirani~\cite{KMV94}. When a request arrives, it computes a minimum-cost matching
of all requests received so far, subject to using every server already
chosen. Since one new request has arrived, this matching uses exactly
one additional server. \textsc{Permutation} assigns the new request to that
server. Our algorithm \textsc{Biased Permutation} follows the same rule but
with distances randomly tilted to favor either the left or the right.
This tilt is sampled once in the beginning, before the first request arrives.

Let $S$ be the set of servers, and let $U_t\subseteq S$ be the servers
used for the first $t$ requests. We write $r_1,\ldots,r_n$ for the
requests in their order of arrival, so that $r_t$ is the $t$-th request.
Similarly, $s_1,\ldots,s_n$ denote the servers matched to these
requests, so that $s_t$ is the server matched to $r_t$. With a slight
abuse of notation, we also use the symbol of a request or server, such as
$r_t$ or $s_t$, to denote its location. Throughout this paper, servers at the
same location are treated as distinct, and we fix an ordering of $S$ that the
algorithm uses to break ties.
For $\lambda\in[-1/2,1/2]$, define the biased cost of matching a
request at $r$ to a server at $s$ by
\[
\mathrm{BiasedCost}_\lambda(r,s)=|r-s|+\lambda(s-r).
\]
For a matching $A$, its biased cost $\mathrm{BiasedCost}_\lambda(A)$ is the sum
of $\mathrm{BiasedCost}_\lambda(r,s)$ over all matched pairs $(r,s)$ in $A$.  For a set $U$
of $t$ servers, let $\mathrm{MinCost}_t(U)$ be the minimum of $\mathrm{BiasedCost}_\lambda(A)$
over all matchings $A$ that pair $r_1,\ldots,r_t$ one-to-one with the
servers in $U$. We suppress the dependence on $\lambda$, which is fixed
throughout the run. With this notation, \textsc{Biased Permutation} is as
follows.

\begin{center}
\begingroup\setlength{\fboxsep}{9pt}
\fbox{\begin{minipage}{\dimexpr0.96\linewidth-2\fboxsep-2\fboxrule\relax}
\textsf{\textbf{Algorithm 1: \textnormal{\textsc{Biased Permutation}}}}
\begin{enumerate}
\setlength{\itemsep}{4pt}\setlength{\parskip}{0pt}
\item Sample $\lambda$ uniformly from $[-1/2,1/2]$ once, and set
$U_0=\varnothing$.
\item When $r_t$ arrives, choose an unused server $s_t$ minimizing
$\mathrm{MinCost}_t(U_{t-1}\cup\{s_t\})$, breaking ties according to the fixed ordering of $S$.
\item Match $r_t$  to $s_t$ permanently, and set
$U_t=U_{t-1}\cup\{s_t\}$.
\end{enumerate}
\end{minipage}}
\endgroup
\end{center}

Note that the matching attaining $\mathrm{MinCost}_t(U_{t-1}\cup\{s\})$
serves only to evaluate a candidate server $s$. It may pair the earlier
requests differently from the algorithm, but these pairings are never
carried out. Once $s_t$ is chosen, the algorithm only matches $r_t$ to
$s_t$, and all earlier assignments stay as they are.\footnote{This can be viewed as an instance of the reassignment
framework~\cite{BBGN14}.} We therefore measure
$\ALG=\sum_{t=1}^n|r_t-s_t|$, the total distance of the permanent
assignments.

The role of the bias is to influence which servers are chosen.
For a fixed server set $U$, its total contribution to any matching is
$\lambda\bigl(\sum_{s\in U}s-\sum_{j=1}^t r_j\bigr)$,
independently of the pairings. Hence a minimum-cost matching to $U$
under ordinary distance also minimizes the biased cost. Now we formally state our main result.

\begin{theorem}\label{thm:main}
For every input of $n$ servers and $n$ requests on the line, fixed
independently of the random bias, the cost of
\textnormal{\textsc{Biased Permutation}} satisfies
\[
\Ex{\lambda}{\ALG}\le O\bigl(\sqrt{\log n}\bigr)\,\OPT.
\]
\end{theorem}
Together with the lower bound of Peserico and
Scquizzato~\cite{PS21}, this gives the optimal randomized competitive
ratio $\Theta(\sqrt{\log n})$ on the line.

\paragraph{Quick overview of the analysis.}
The analysis has two parts. In the first part
(\cref{sec:matching-reduction}), we split the line into the intervals
between consecutive input points and charge each assignment the
lengths of the intervals it crosses. For each interval, we encode its
crossings by bits, so that every crossing flips exactly one bit, and
the optimal cost is expressed in terms of the same bits. For
\textsc{Biased Permutation}, each bit is the value of the best step
function approximator of a binary function that records where the unused
servers lie. The bit is one
exactly when the \textit{slope of a certain line} determined by this function
exceeds a threshold set by the random bias. As requests arrive these functions
change, but they all move toward the same final function. Bounding the
number of bit flips, and hence the cost, therefore reduces to an
abstract inequality about sequences of binary functions moving toward a
common target, which makes no reference to matching. In the second part
(\cref{sec:static-motion}), we prove this inequality with a geometric
argument.

Each part requires some setup and notation of its own, so we give a
more detailed overview of each part in the corresponding sections
rather than here.

\section{Reducing matching cost to a variational inequality}\label{sec:matching-reduction}

We first fix some notation used throughout this section.

\paragraph*{Notation.}
Let $x_0<\cdots<x_M$ be the distinct locations of all servers and
requests. As there are at most $2n$ such locations, it holds $0\le M\le 2n-1$.
We denote $[k]=\{1,\ldots,k\}$. For $z\in[M]$, let
$I_z=(x_{z-1},x_z)$ be the interval between consecutive locations, and
let $w_z=x_z-x_{z-1}$ be its length. No input point lies inside $I_z$,
so every server and request is either to its left (at or before
$x_{z-1}$) or to its right (at or after $x_z$).

We say that a pair $(r,s)$ \emph{crosses} an interval $I_z$ if $r$ and
$s$ lie on different sides of it, and hence $|r-s|$ is the total length
of the intervals that $(r,s)$ crosses. The analysis will depend on how
often each interval is crossed, and to track this we define three
quantities for each $z\in[M]$ and $0\le t\le n$:
\begin{itemize}
    \item $S_z:=$ the number of servers to the left of $I_z$.
    \item $R_{t,z}:=$ the number of the first $t$ requests that lie to the
    left of $I_z$.
    \item $N_{t,z}:=$ the number of unused servers to the left of $I_z$ after the first $t$ assignments.
\end{itemize}

When
the matched pair \((r_t,s_t)\) crosses an interval \(I_z\), exactly one of the
following two events occurs: (i) \(s_t\) lies to the left of \(I_z\), and
the count \(N_{t,z}\) decreases by one, or (ii) \(r_t\) lies to the left of
\(I_z\), and the count \(R_{t,z}\) increases by one. If the pair does not
cross \(I_z\), then either both events occur or neither does.

\begin{figure}[!htbp]
\centering
\definecolor{serverblue}{HTML}{235BB5}
\definecolor{requestgreen}{HTML}{79A53E}
\begin{tikzpicture}[
  x=0.72cm,y=0.90cm,font=\small,
  server/.style={draw=serverblue!75!black,fill=serverblue,line width=0.65pt},
  request/.style={draw=requestgreen!64!black,fill=requestgreen,line width=0.65pt},
  used/.style={draw=serverblue!75!black,fill=white,line width=0.8pt},
  future/.style={draw=requestgreen!64!black,fill=white,line width=0.8pt},
  assign/.style={draw=black!70,dashed,line width=0.6pt,-latex}
]
  \draw[black!65,line width=0.6pt,-latex] (-0.35,0)--(12.75,0);
  \foreach \x/\i in {0/0,2.7/1,6/2,8.4/3,12.3/4} {
    \draw[black!35,line width=0.45pt] (\x,0.04)--(\x,0.34);
    \fill (\x,0) circle (1.5pt);
    \node[below=4pt] at (\x,0) {$x_{\i}$};
    \draw[black!45] (\x,-0.71)--(\x,-0.93);
  }

  \fill[black!7] (2.8,0.05) rectangle (5.9,0.32);

  \foreach \a/\b/\i in {0/2.7/1,2.7/6/2,6/8.4/3,8.4/12.3/4} {
    \node[above=3pt] at ({(\a+\b)/2},0) {$I_{\i}$};
    \draw[black!65,line width=0.45pt,latex-latex]
      ({\a+0.04},-0.82)--({\b-0.04},-0.82)
      node[midway,below=3pt] {$w_{\i}$};
  }

  \foreach \x/\y in {0/0.52,0/0.94,0/1.36} {
    \draw[server] ({\x-0.13},{\y-0.13}) rectangle ({\x+0.13},{\y+0.13});
  }
  \foreach \x/\y in {6/0.94,12.3/0.52} {
    \draw[used] ({\x-0.13},{\y-0.13}) rectangle ({\x+0.13},{\y+0.13});
  }
  \foreach \x/\y in {2.7/0.94,8.4/0.94} {
    \draw[request] (\x,{\y+0.15})--({\x-0.16},{\y-0.13})
      --({\x+0.16},{\y-0.13})--cycle;
  }
  \foreach \x/\y in {2.7/0.52,6/0.52,8.4/0.52} {
    \draw[future] (\x,{\y+0.15})--({\x-0.16},{\y-0.13})
      --({\x+0.16},{\y-0.13})--cycle;
  }
  \node[left=3pt] at (2.7,0.94) {$r_1$};
  \node[left=3pt] at (8.4,0.94) {$r_2$};

  \draw[assign] (2.7,1.14) to[out=40,in=140] (6,1.12);
  \draw[assign] (8.4,1.14) to[out=40,in=120] (12.3,0.70);

  \draw[server] (13.07,1.52) rectangle (13.33,1.78);
  \node[anchor=west] at (13.5,1.65) {unused server};
  \draw[used] (13.07,0.97) rectangle (13.33,1.23);
  \node[anchor=west] at (13.5,1.10) {used server};
  \draw[request] (13.20,0.70)--(13.04,0.42)--(13.36,0.42)--cycle;
  \node[anchor=west] at (13.5,0.55) {arrived request};
  \draw[future] (13.20,0.15)--(13.04,-0.13)--(13.36,-0.13)--cycle;
  \node[anchor=west] at (13.5,0.00) {future request};
\end{tikzpicture}
\caption{An input with $n=5$ after $t=2$ assignments, shown by the dashed
arcs; stacked symbols share a location. For the shaded interval $I_2$, we
have $S_2=3$, $R_{2,2}=1$, $R_{5,2}=2$, and $N_{2,2}=3$, and hence
$D_{2,2}=2$. The assignment of $r_1$ crosses $I_2$ and raises the
imbalance from $1$ to $2$, whereas that of $r_2$ leaves it unchanged.}
\label{fig:intervals-and-multiplicities}
\end{figure}
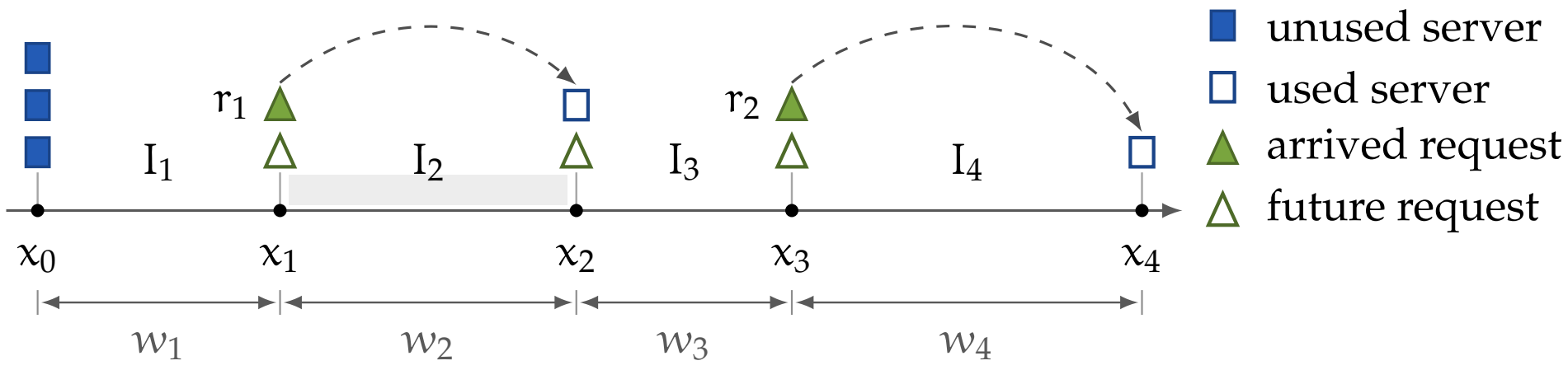

Thus, the sum $N_{t,z}+R_{t,z}$
changes by one at a crossing and stays the same otherwise. For the
analysis, it will be convenient to subtract the constant $R_{n,z}$ from the
sum, which preserves the changes. The resulting quantity is the
\emph{remaining imbalance}:
\[
D_{t,z}=N_{t,z}-(R_{n,z}-R_{t,z}).
\]
Initially all servers are unused, so $D_{0,z}=S_z-R_{n,z}$, while at the end
every server is used and no request remains, so $D_{n,z}=0$.
\cref{fig:intervals-and-multiplicities} illustrates the above quantities.

\paragraph*{Overview of the reduction.}
We first express the cost through the imbalances $D_{t,z}$. An
assignment crosses $I_z$ exactly when its request and server lie on
opposite sides of $I_z$, and in that case $D_{t,z}$ goes up or down by
one. Otherwise $D_{t,z}$ does not change. So the number of times the
algorithm crosses $I_z$ equals the number of steps at which $D_{t,z}$
changes, and $\ALG$ is the sum of these counts weighted by the lengths
$w_z$.

Next, we record each imbalance by $2n$ \emph{level bits}. For every
$q=1,\ldots,n$, one bit indicates whether $D_{t,z}\ge q$, and
another indicates whether $D_{t,z}\le-q$. We call the first a positive
bit and the second a negative bit, and we call $q$ their level. For
example, if $D_{t,z}=2$, the positive bits at levels $1$ and $2$ are
one and all other bits are zero. Since each crossing moves $D_{t,z}$ by exactly one, it
flips exactly one of these bits. The cost of the algorithm is therefore
the total number of bit flips over time, weighted by interval length.
The optimal cost also has a simple description in the same bits, as it equals
$\sum_z w_z|D_{0,z}|$, which is the weighted number of bits that are
one at the start.

It remains to count the bit flips of \textsc{Biased Permutation}. In
$D_{t,z}$, only the number $N_{t,z}$ of unused servers depends on the
algorithm, while $S_z$ and $R_{t,z}$ are fixed by the input. So each bit
asks whether there are at least a certain number of unused servers to
the left of $I_z$, where that number is fixed by the input; equivalently, it asks whether a particular unused server lies to the left of $I_z$.
We show that this server sits where a certain cost is smallest, and that
this cost depends only on the input and the bias $\lambda$, not on the
earlier choices of the algorithm. As a result, at each interval and
level, the bits over time are the values of the best step function approximators
(which depend on the bias) of a sequence of binary functions on the
intervals that is determined by the input alone.

These sequences of functions share a simple structure. Fix a level $q$ and an
interval $I_i$, and follow the binary function used at $I_i$ as requests
arrive. Its values to the left of $I_i$ can only change from zero to
one, its values to the right can only change from one to zero, and its
value at $I_i$ never changes. After the last request it equals a
function $g$ that is the same for every interval $I_i$. Its value at
$I_z$ is one exactly when $D_{0,z}\ge q$, that is, when the positive
bit at level $q$ is one at the start. The output variation lemma (\cref{lem:static-variation}) implies that,
for any sequences with this structure, the expected number of bit
flips, weighted by interval length, is at most $O(\sqrt{\log n})$ times
$\sum_z w_z g(z)$. Summing over the levels, and treating the negative
bits by reflecting the line, gives $\Ex{}{\ALG}\le O(\sqrt{\log n})\,\OPT$.

\subsection{Representing crossings by indicator functions }\label{sec:crossings}

Recall that $|r_t-s_t|$ is the total length of the intervals crossed by
$(r_t,s_t)$. Summing over all the assignments and grouping the terms by
interval, one can write the total cost of the algorithm as,
\[
\ALG=\sum_{z=1}^M w_z\,\bigl(\text{number of assignments crossing }I_z\bigr).
\]

As noted above, at a fixed interval $I_i$ the imbalance $D_{t,i}$
changes by exactly one unit at each crossing and stays the same
otherwise. Therefore, to count the crossings, we sum the absolute
changes. For a finite sequence of numbers $a_0,\ldots,a_T$, write
$\TV(a_0,\ldots,a_T)=\sum_{t=1}^T|a_t-a_{t-1}|$ for its total variation.

\begin{claim}[Crossing identity]\label{clm:crossing-identity}
For every assignment and every interval $I_i$, the number of matched
pairs crossing $I_i$ is
$\TV(D_{0,i},\ldots,D_{n,i})$. Consequently,
\begin{equation}\label{eq:count-costs}
\ALG=\sum_{z=1}^M w_z\TV(D_{0,z},\ldots,D_{n,z}).
\end{equation}
\end{claim}
\begin{proof}
Fix $I_i$. Since $R_{n,i}$ is constant, the change of $D_{t,i}$ at time
$t$ is that of $N_{t,i}+R_{t,i}$, and so
\begin{align*}
D_{t,i}-D_{t-1,i}
&=(N_{t,i}-N_{t-1,i})+(R_{t,i}-R_{t-1,i})\\
&=\1\{r_t\text{ lies to the left of }I_i\}
 -\1\{s_t\text{ lies to the left of }I_i\}.
\end{align*}
The two indicators agree when the request and server are on the same side of $I_i$, and exactly one of them is one when they lie on
opposite sides. Thus $|D_{t,i}-D_{t-1,i}|$ is one precisely when the assignment
crosses $I_i$, and zero otherwise. Summing over $t$ gives the crossing
count for $I_i$. Finally, each such crossing contributes $w_i$ to the cost,
so adding the contributions of all intervals gives
\cref{eq:count-costs}.
\end{proof}

\paragraph*{Counting crossings with level bits.}
As mentioned in the overview, to analyze how the imbalance changes over
time, we encode it by $2n$ bits so that each change flips exactly one of
them. Towards this, fix an interval $I_i$ and write $D_t=D_{t,i}$. For each level $q\in[n]$ we define a positive
and a negative \emph{level bit},
\[
B_t^+(q)=\1\{D_t\ge q\},\qquad B_t^-(q)=\1\{D_t\le -q\}.
\]
The positive level bit is one when there are at least $q$ more unused servers
to the left of $I_i$ than future requests there, and the negative level bit is
one when there are at least $q$ more such requests than servers.

It is easy to see that whenever $D_t$ changes by one unit, exactly one of these level bits gets flipped.
Therefore, the variation of $D_t$ equals the total number of flips of its
level bits. Summing over levels and intervals and using
\cref{eq:count-costs}, we obtain
\begin{equation}\label{eq:bit-cost}
\ALG=\sum_{q=1}^n\sum_{i=1}^M w_i
\bigl(\TV(B^+(q,i))+\TV(B^-(q,i))\bigr),
\end{equation}
where \(B^\pm(q,i)=\bigl(B_0^\pm(q,i),\ldots,B_n^\pm(q,i)\bigr)\).
Note that so far we have not used any property of \textsc{Biased
Permutation}, so this identity holds for any online matching algorithm. To
bound its right-hand side for \textsc{Biased Permutation}, we next express
the level bits in terms of the input and the sampled bias.

\subsection{Identifying the unused servers}
\label{sec:unused-identification}

In the expression of $D_{t,i}$, the counts $R_{t,i}$ and $R_{n,i}$ are fixed by the input.
Only $N_{t,i}$, the number of unused servers to the left of $I_i$,
depends on the choices of \textsc{Biased Permutation}. Hence the level
bits are determined by the locations of the unused servers. The main
task of this subsection is to obtain explicit expressions for these
locations in terms of the input and the sampled bias.

We first focus on the positive bits, and handle the negative bits at the end
by reflecting the line. Fix a level $q\in[n]$ and an interval $I_i$.
Substituting the definition of $D_{t,i}$ and rearranging, we get
\begin{equation}\label{eq:required-count}
B_t^+(q,i)=\1\{D_{t,i}\ge q\}=\1\{N_{t,i}\ge \ell_{t,i}\},
\qquad\text{where } \ell_{t,i}=q+R_{n,i}-R_{t,i}.
\end{equation}
When the interval $I_i$ is fixed, we suppress $i$ and write $\ell_t$ to denote \(\ell_{t,i}\).
By \cref{eq:required-count}, the bit asks whether at least $\ell_t$ unused
servers lie to the left of $I_i$. Note that $\ell_t$ depends only on the
input, since $R_{n,i}$ and $R_{t,i}$ count requests. After $t$ assignments
exactly $n-t$ servers remain unused, so if $\ell_t>n-t$, the bit is zero.
Otherwise, the bit is one exactly when the $\ell_t$-th unused server from
the left lies to the left of $I_i$.

We now turn to finding the locations of the unused servers. These
locations can be found using the fact that the algorithm's occupied set minimizes
the biased cost of matching the first $t$ requests, among all sets of $t$
servers. This cost splits into one term for each unused server. Each such term can be
minimized separately, and the separate minimizers fit together into a
single set of unused servers that minimizes the full cost. This leads us to approximate
binary functions determined by the input by step functions, whose jumps give
the locations of the unused servers for the sampled bias. The flips are then
counted by tracking the resulting bits over time.

\paragraph*{Approximation by step functions.}
We will recover the bit by locating the $\ell_t$-th unused server. To this
end, we approximate binary functions $f\colon[M]\to\{0,1\}$ on the
intervals by step functions. For $0\le k\le M$, let $h_k(z)=\1\{z>k\}$
denote the step function at $x_k$, which is zero on the intervals to the
left of $x_k$ and one on those to its right. We say that $h_k$ jumps at
$x_k$. Since $h_k$ is determined by the location of its jump, we overload
notation and use the index $k$ to refer both to the step function $h_k$ and
to its jump location $x_k$.

The approximation uses the rescaled bias $\alpha=(1+\lambda)/2$, which is
uniform on $[1/4,3/4]$ and stays fixed throughout the run. We measure how
well $h_k$ approximates $f$ by a quantity that we refer to as the
\emph{boundary cost},
\[
\Cost_\alpha^f(k)=\sum_{z=1}^k w_z\bigl(f(z)-\alpha\bigr),
\qquad k\in\{0,1,\ldots,M\}.
\]
Note that the boundary cost of $h_0$ is zero, and moving the jump across
$I_z$ raises the cost by $w_z(1-\alpha)$ if $f(z)=1$ and lowers it by
$w_z\alpha$ if $f(z)=0$. We approximate $f$ by the step function of minimum
boundary cost, breaking ties in favor of the rightmost jump. We call it the
\emph{best step function approximator} of $f$ and write $k_f(\alpha)$ for its
index, that is,
\[
k_f(\alpha)=\max\argmin_{0\le k\le M}\Cost_\alpha^f(k).
\]
Its value at an interval $I_i$ records whether its jump lies to the left of
$I_i$, and we write
\[
b_\alpha^f(i)=h_{k_f(\alpha)}(i).
\]

\paragraph*{Locating an unused server.}  Fix a time
$0\le t<n$ and an integer $1\le\ell\le n-t$. In order to locate the $\ell$-th
unused server, we will use the best step function approximator of the function
$u_{t,\ell}\colon[M]\to\{0,1\}$ given by
\[
u_{t,\ell}(z)=\1\{S_z-R_{t,z}\ge \ell\},\qquad z\in[M].
\]
The value $u_{t,\ell}(z)$ records whether the initial server count to the
left of $I_z$ exceeds the arrived request count there by at least $\ell$.
The following proposition shows that the jump of its best step function
approximator is indeed the location of the $\ell$-th unused server.

\Needspace{9\baselineskip}
\begin{proposition}[Unused-server locations]\label{clm:unused-location}\label{clm:output-identity}
Let $\lambda$ be the bias sampled by \textnormal{\textsc{Biased Permutation}},
and let $\alpha=(1+\lambda)/2$. Then, almost surely, for every $0\le t<n$ and
$1\le \ell\le n-t$, the $\ell$-th unused server from the left lies at the
jump of the best step function approximator of $u_{t,\ell}$. Consequently, for every interval $I_i$,
\[
\1\{N_{t,i}\ge \ell\}=b_\alpha^{u_{t,\ell}}(i).
\]
\end{proposition}

We prove the proposition in \cref{sec:auxiliary-proofs}. The proposition
applies directly to \cref{eq:required-count}, since the positive bit
$B_t^+(q,i)=\1\{N_{t,i}\ge\ell_t\}$ is exactly the indicator in the
proposition with $\ell=\ell_t$. Together with the case $\ell_t>n-t$, in
which the bit is zero, this gives, almost surely, for every $t$,
\begin{equation}\label{eq:positive-bit-rule}
B_t^+(q,i)=
\begin{cases}
b_\alpha^{u_{t,\ell_t}}(i), & \ell_t\le n-t,\\
0, & \ell_t>n-t.
\end{cases}
\end{equation}
Since events of probability zero do not affect the expected cost, from now
on we use such identities without repeating ``almost surely''.

\paragraph*{The negative bit.}
To handle the negative bit, we use a symmetry-based argument. The idea is to consider the reflected input, obtained by reflecting all the request and server
locations across the origin. We compare the run of the algorithm on this
input, with bias $-\lambda$, to the actual run on the original input.\footnote{This run is considered only for the sake of the analysis. The algorithm itself is never run on the reflected input.}

Note that reflecting a pair and replacing the bias $\lambda$ by $-\lambda$
does not change its biased cost, since
$\mathrm{BiasedCost}_{-\lambda}(-r,-s)=\mathrm{BiasedCost}_\lambda(r,s)$.
As a result, the two runs make corresponding choices at every arrival.
Indeed, both start with no occupied servers. If, before some arrival, the
occupied set of one run is the reflection of that of the other, then each
candidate server and its reflection have the same value of
$\mathrm{MinCost}_t$. Since both runs use the same tie order, they select
corresponding servers. By induction, this holds at every arrival.

Next observation is that reflection turns the imbalance into its negative. Indeed,
the counts to the left of the reflected copy of $I_i$ are the original
counts to the right of $I_i$. After $t$ assignments there are $n-t$ unused
servers and $n-t$ requests still to arrive in total, so on the right of
$I_i$ there are $(n-t)-N_{t,i}$ unused servers and
$(n-t)-(R_{n,i}-R_{t,i})$ remaining requests. Their difference is
$-D_{t,i}$. As a result, the negative bit $B_t^-(q,i)=\1\{D_{t,i}\le -q\}$
of the actual run is exactly the positive bit at level $q$ of the reflected
run, at the reflected copy of $I_i$. The reflected run uses the bias $-\lambda$,
which, like $\lambda$, is uniform on $[-1/2,1/2]$. So the reflected run is
itself a run of \textsc{Biased Permutation}, and
\cref{clm:unused-location}, and hence \cref{eq:positive-bit-rule}, apply
to it. Thus $B_t^-(q,i)$ is also the value of a best step
function approximator.

To summarize, every level bit in \cref{eq:bit-cost} is the
value of the best step function approximator of a function determined by
the input. As the input fixes all of these functions, the level bits depend only on the draw of
$\lambda$, or equivalently of $\alpha$. Hence the matching analysis reduces to bounding the expected
variation of these outputs over time.

\subsection{Output variation with a common target}\label{sec:static-problem}

Our goal is to bound the expected flips of the level bits in
\cref{eq:bit-cost}. Fix a level $q$ and consider the positive bits. By
\cref{eq:positive-bit-rule}, the bit at $I_i$ at time $t$ is the value of the
best step function approximator of $u_{t,\ell_t}$ as long as $\ell_t\le n-t$, and zero
afterwards. These functions have a simple
structure. As $t$ grows, their values to the left of $I_i$ can only change
from zero to one, their values to the right only from one to zero, and their
value at $I_i$ never changes. Moreover, after the last request they all reach
the same function $g$, given by the initial level bits,
$g(z)=\1\{D_{0,z}\ge q\}$, regardless of the interval $I_i$. That is, $g$
identifies the intervals $I_z$ whose initial imbalance $D_{0,z}$ is at
least $q$. We verify these facts
in \cref{sec:static-embedding}.

Because of this structure, each such sequence can be extended back to the
step function that is zero to the left of $I_i$, one to its right, and
agrees with $g$ at $I_i$, and its updates can be split so that each changes a
single entry. The process begins at this step function, sets the entries in which it differs from $g$
to their values in $g$ one at a time, and eventually ends at $g$. Extending and splitting
in this way can only increase the number of output flips. It therefore
suffices to bound the flips along sequences of this form, in the worst case
over the order in which the entries are set. We now formally state this problem.

\paragraph*{The variation problem.}
Let $g\colon[M]\to\{0,1\}$ be a Boolean-valued function, which we refer to
as the \emph{target}. As explained above, for an interval \(I_i\), we start
from the step function that is zero to the left of $I_i$, one to its right,
and agrees with $g$ at $I_i$. Recall that $h_k$ denotes the step function
at $x_k$. In this notation, the starting function is $f_0=h_{i-g(i)}$, that is, the step function at
$x_{i-1}$ if $g(i)=1$ and the step function at $x_i$ if $g(i)=0$.

Suppose that $f_0$ differs
from $g$ in $K$ entries, and let $\pi$ be an order of these entries. Consider the sequence of
functions $f_0,f_1,\ldots,f_K=g$ obtained by setting these entries to their
values in $g$ one at a time, in the order given by $\pi$. We call this
sequence the \emph{history} at $I_i$ for the order $\pi$.

\begin{figure}[!htbp]
\centering
\begin{tikzpicture}[x=0.36cm,y=0.45cm,font=\small]
\newcommand{\fplot}[6]{%
  \begin{scope}[shift={(#1,#2)}]
    \draw[gray] (0,-0.3)--(4,-0.3);
    \foreach \z in {0,...,4}{\draw[gray] (\z,-0.4)--(\z,-0.2);}
    \foreach \z/\v in {1/#3,2/#4,3/#5,4/#6}{
      \draw[line width=1.4pt] (\z-1,\v)--(\z,\v);}
    \foreach \z/\u/\w in {1/#3/#4,2/#4/#5,3/#5/#6}{%
      \ifnum\u=\w\relax\else\draw[densely dotted] (\z,0)--(\z,1);\fi}
    \foreach \z in {1,...,4}{\node[font=\scriptsize,gray] at (\z-0.5,-0.75) {$\z$};}
  \end{scope}}
\foreach \t/\fa/\fb/\fc/\fd/\k/\ha/\hb/\hc/\hd/\b in {
   0/0/0/0/1/3/0/0/0/1/0,
   1/0/1/0/1/1/0/1/1/1/1,
   2/0/1/0/0/4/0/0/0/0/0,
   3/1/1/0/0/0/1/1/1/1/1}{
  \pgfmathsetmacro{\X}{7*\t}
  \fplot{\X}{0}{\fa}{\fb}{\fc}{\fd}
  \node at (\X+2,1.7) {$f_{\t}$};
  \node at (\X+2,-1.95) {$b_{\t,3}=\b$};
  \fplot{\X}{-4.6}{\ha}{\hb}{\hc}{\hd}
  \node at (\X+2,-6.3) {$h_{k_{f_{\t}}(\alpha)}=h_{\k}$};
  \ifnum\t<3
    \draw[->] (\X+4.6,0.5)--(\X+6.4,0.5);
    \draw[->] (\X+4.6,-4.1)--(\X+6.4,-4.1);
  \fi}
\end{tikzpicture}
\caption{Bit flips at $I_3$ for target $g=(1,1,0,0)$, ordering $\pi=(2,4,1)$ and $\alpha=0.4$. The top row shows the history, the bottom row the best step function approximators, and the middle row the bits $b_{t,3}$. The history starts at the step function $f_0=h_{3-g(3)}=h_3$.}
\label{fig:flips-example}
\end{figure}
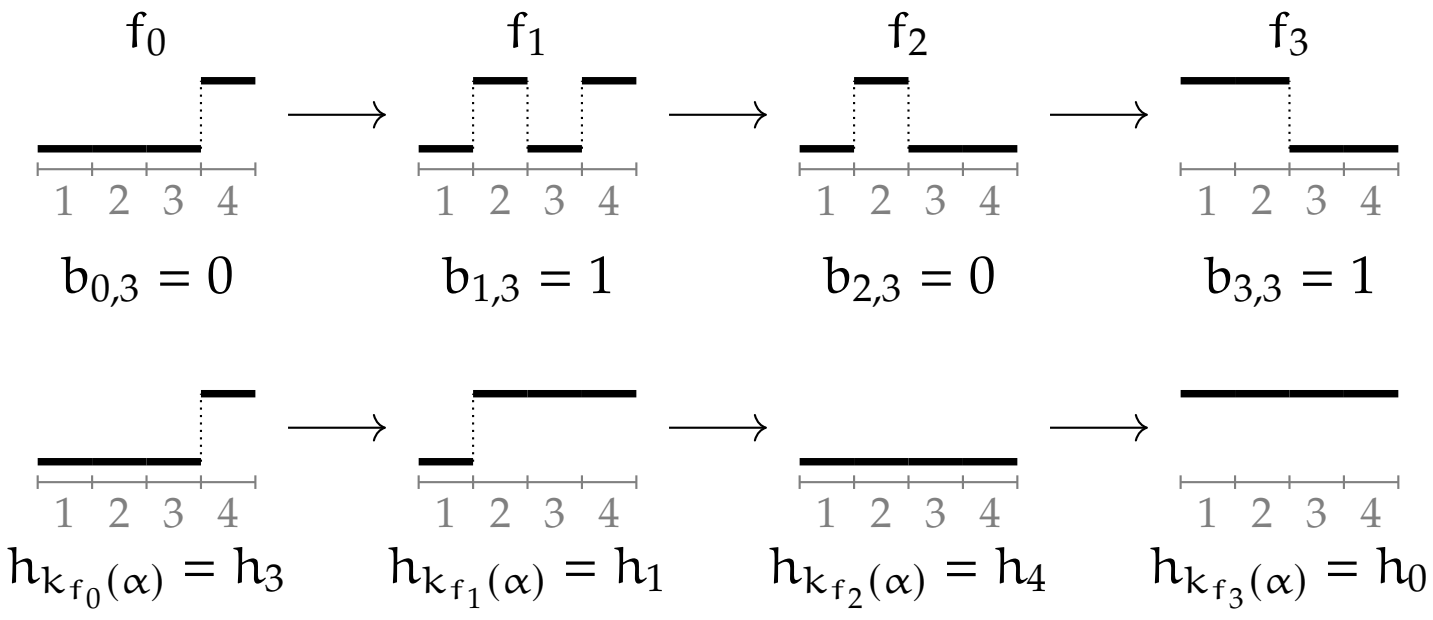

Along this history, we will follow the value of the best step function
approximator at $I_i$.
To this end, fix an arbitrary update order $\pi$, and then draw $\alpha$
uniformly from \([1/4,3/4]\). For $0\le t\le K$, let $b_{t,i}=b_\alpha^{f_t}(i)$, keeping
the dependence on the bias implicit. Our quantity of interest is the number
of times $b_{t,i}$ changes, plus one final change to zero if $b_{K,i}=1$,
since in the matching problem the bit is set to zero once too few unused
servers remain.\footnote{The role of this final reset, and of the quantities defined here, will become clear in \cref{sec:static-embedding}.} Accordingly, we define the total
number of flips along the history as
\[
\Flips_{\pi,i}(\alpha)
=b_{K,i}+\sum_{t=1}^K\1\{b_{t,i}\ne b_{t-1,i}\}.
\]
An example is shown in \cref{fig:flips-example}.
Since the update order $\pi$ arising from the matching problem depends on the
input, we will need to consider the worst case over all orders,
$V_g(i)=\max_\pi\Ex{\alpha}{\Flips_{\pi,i}(\alpha)}$. The following lemma
bounds the weighted sum of these values in terms of the total mass of the target,
$G=\sum_{i=1}^M w_i g(i)$.

\begin{restatable*}[Output variation]{keylemma}{staticvariation}\label{lem:static-variation}
For every target \(g:[M]\to\{0,1\}\),
\[
 \sum_{i=1}^{M}w_i\,V_g(i)=O \parens[\Big]{G\sqrt{\log_2M}}\;.
\]
\end{restatable*}
We use this lemma to prove \cref{thm:main} in \cref{sec:static-embedding},
and prove the lemma itself in \cref{sec:static-motion}.

\subsection{Bounding the competitive ratio}
\label{sec:static-embedding}\label{sec:finish-reduction}\label{sec:targets}
We will now prove \cref{thm:main}, assuming \cref{lem:static-variation} and a
couple of auxiliary claims. Recall from \cref{eq:bit-cost} that the expected online
cost is a sum (over all levels, signs and intervals) of the expected number
of flips of the level bits, weighted by the interval lengths. The following
claim shows that $\OPT$ has a similar structure.

\begin{claim}[Optimal cost in terms of the initial bits]
\label{clm:optimal-cost}
The optimal matching cost satisfies
\begin{equation}\label{eq:target-cost}
\OPT=\sum_{z=1}^M w_z|D_{0,z}|
=\sum_{q=1}^n\sum_{z=1}^M w_z\bigl(B_0^+(q,z)+B_0^-(q,z)\bigr).
\end{equation}
\end{claim}
\begin{proof}
Recall from \cref{sec:crossings} that the cost of any matching is the sum,
over all intervals $I_z$, of $w_z$ times the number of its pairs that cross
$I_z$. Fix an interval $I_z$. Any matching assigns each request $r_t$ to some
server, so by \cref{clm:crossing-identity} it crosses $I_z$ exactly
$\TV(D_{0,z},\ldots,D_{n,z})$ times. Since $D_{n,z}=0$, this is at least
$|D_{0,z}-D_{n,z}|=|D_{0,z}|$. Hence $\OPT\ge\sum_z w_z|D_{0,z}|$.

To see that this bound is attained, consider the sorted matching, which
pairs the $k$-th server from the left with the $k$-th request from the left,
for $k=1,\ldots,n$. The points to the left of $I_z$ are exactly the first $S_z$
servers and the first $R_{n,z}$ requests. So the $k$-th server lies to the
left of $I_z$ exactly when $k\le S_z$, and the $k$-th request does exactly
when $k\le R_{n,z}$. The $k$-th pair crosses $I_z$ when only one of these
holds, that is, when $\min(S_z,R_{n,z})<k\le\max(S_z,R_{n,z})$. This happens
for exactly $|S_z-R_{n,z}|$ values of $k$. Hence the sorted matching crosses
every interval $I_z$ exactly $|D_{0,z}|$ times, its cost is
$\sum_z w_z|D_{0,z}|$, and the first equality in \cref{eq:target-cost}
follows.

For the second equality, fix $z$ and recall that
$B_0^+(q,z)=\1\{D_{0,z}\ge q\}$ and $B_0^-(q,z)=\1\{D_{0,z}\le -q\}$. If
$D_{0,z}\ge0$, the positive bits at levels $1,\ldots,D_{0,z}$ are one and all
other bits are zero, and symmetrically if $D_{0,z}<0$. Hence
$\sum_{q=1}^n\bigl(B_0^+(q,z)+B_0^-(q,z)\bigr)=|D_{0,z}|$.
\end{proof}

\begin{proof}[Proof of \cref{thm:main}]
If $M=0$ then every matching has zero cost, so we assume that $M\ge1$. Taking
expectations in \cref{eq:bit-cost} and using \cref{eq:target-cost}, the expected online cost and the
optimal cost are both sums over levels and signs, so it suffices to compare
the corresponding terms.

We begin with the positive sign at a level $q\in[n]$ and take
$g(z)=B_0^+(q,z)$ to be the \textit{target} function. Our goal is to apply
\cref{lem:static-variation} with this target. To this end, we start from a sequence of
functions $\hat f_0,\ldots,\hat f_n$ obtained from the functions
$u_{t,\ell_t}$ at an interval $I_i$. We then extend this sequence to a new
sequence $f_0,\ldots,f_K$ that starts at the step function $h_{i-g(i)}$.
Finally, we show that this sequence is a valid history and that it has at
least as many output flips as $B^+(q,i)$.

Fix an interval $I_i$.  Recall, the bit \(B_t^+(q,i)\) checks whether at least
\(\ell_{t}=q+R_{n,i}-R_{t,i}\) unused servers are located to the left of \(I_i\).
By \cref{eq:positive-bit-rule}, while \(\ell_t\le n-t\), this bit is the
value of the best step function approximator of \(u_{t,\ell_t}\). To obtain a sequence of functions that
ends at \(g\), we use the formula for this function at every time
\(0\le t\le n\), setting
\[
\hat f_t(z)=\1\{S_z-R_{t,z}\ge \ell_{t}\}.
\]
Note that $\hat f_t$ is determined by the input alone, since $S_z$,
$R_{t,z}$, and $\ell_t$ count servers and requests. We now extend the sequence $\hat f_0,\ldots,\hat f_n$ to a sequence
$f_0,\ldots,f_K$ of the required form. We start at the step function
$h_{i-g(i)}$ and first change the entries in which it differs from
$\hat f_0$ one at a time. Each update from
$\hat f_{t-1}$ to $\hat f_t$ is likewise carried out one entry at a time. Moreover, within the initial changes and
within each update, we change the entries in increasing coordinate order. The
resulting order of changes then depends only on the input, $q$, and $i$, and
is therefore independent of the bias.

We now show that $f_0,\ldots,f_K$ has the following properties.
\begin{itemize}
\item[(i)] at every interval, the sequence ends at the function \(g\);
\item[(ii)] every entry moves only towards its value in $g$;
\item[(iii)] the sequence has at least as many output flips as $B^+(q,i)$.
\end{itemize}
Properties (i) and (ii) make the sequence a valid history of the form in
\cref{sec:static-problem}, and (iii) bounds the flips of $B^+(q,i)$ by those
of this history.

Since $\ell_{n,i}=q$ for every $i$, it follows that
$\hat f_n(z)=\1\{S_z-R_{n,z}\ge q\}=g(z)$. This implies (i) as the sequence ends at
$\hat f_n$.

To prove (ii), we substitute the value of $\ell_t$ and write
\[
\hat f_t(z)=\1\{S_z+(R_{t,i}-R_{t,z})\ge R_{n,i}+q\},
\]
where only the difference $R_{t,i}-R_{t,z}$ depends on $t$. For $z<i$, it is
the number of requests that have arrived between $I_z$ and $I_i$, so $\hat f_t(z)$
can only increase as $t$ grows, whereas for $z>i$, it is the negative of such a number, so
$\hat f_t(z)$ can only decrease. Finally, the difference vanishes at $z=i$, and
hence $\hat f_t(i)=g(i)$ at all times. Thus each update from
$\hat f_{t-1}$ to $\hat f_t$ moves entries only towards $g$. The same holds
for the initial changes. Since the step function is zero to the left of $I_i$
and one to its right, these changes turn zeros to the left of $I_i$ into ones
and ones to its right into zeros. By the same argument as above, entries to the
left of $I_i$ can only increase and those to its right can only decrease, so
these entries keep their new values up to $\hat f_n=g$. This proves (ii).

Since the entries are Boolean, (ii) implies that each entry changes at most
once. Together with (i), it follows that the sequence changes each entry in
which the step function differs from $g$ exactly once and leaves all others
fixed. Hence it is the history at $I_i$ for the order of changes fixed above,
which we denote by $\pi$.

To prove (iii), recall from \cref{eq:positive-bit-rule} that
\(B_t^+(q,i)=b_\alpha^{\hat f_t}(i)\) as long as \(\ell_t\le n-t\), and
\(B_t^+(q,i)=0\) otherwise. Substituting the value of \(\ell_t\), this
condition becomes
\[
q\le(n-t)-(R_{n,i}-R_{t,i}).
\]
As noted in the reflection argument, the right-hand side is the number of
requests still to arrive to the right of \(I_i\). Hence the bit
follows the best step function approximator as long as at least \(q\) such requests remain, and
is zero afterwards. This count never increases over time and is zero at
time \(n\). We consider two cases.

If the count is below \(q\) already at time \(0\), then \(B_t^+(q,i)=0\) for
every \(t\). Hence \(\TV(B^+(q,i))=0\), and the bound
\(\TV(B^+(q,i))\le\Flips_{\pi,i}(\alpha)\) holds trivially.

Otherwise, let \(T<n\) be the last time at which the count is at least
\(q\). Then the sequence of online bits is
\[
b_\alpha^{\hat f_0}(i),\ldots,b_\alpha^{\hat f_T}(i),0,\ldots,0.
\]
We compare it with the outputs along the history. Recall that
\(\Flips_{\pi,i}(\alpha)\) counts the changes of \(b_{0,i},\ldots,b_{K,i}\),
plus one final change to zero if \(b_{K,i}=1\). In other words, it is the
total variation of the sequence \(b_{0,i},\ldots,b_{K,i},0\). Since the history
passes through \(\hat f_0,\ldots,\hat f_T\) in order, the outputs
\(b_\alpha^{\hat f_0}(i),\ldots,b_\alpha^{\hat f_T}(i)\) appear in this
sequence in the same order, followed later by its final zero. Thus, after
merging consecutive repetitions, including the trailing zeros, the online
sequence is a subsequence of
\(b_{0,i},\ldots,b_{K,i},0\). Merging consecutive repeats does not change the
total variation, and by the triangle inequality, removing entries from a
sequence cannot increase it. Therefore
\(\TV(B^+(q,i))\le\Flips_{\pi,i}(\alpha)\) in this case as well.

Finally, the update order \(\pi\) is fixed before the bias is drawn, so
taking expectations over \(\alpha\) gives
\(\Ex{\alpha}{\TV(B^+(q,i))}\le\Ex{\alpha}{\Flips_{\pi,i}(\alpha)}\le V_g(i)\)
for every \(I_i\).

Summing over the intervals and applying \cref{lem:static-variation}, with
constant $C$, we get
\begin{align*}
\sum_{i=1}^M w_i\,\Ex{\alpha}{\TV(B^+(q,i))}
&\le\sum_{i=1}^M w_i V_g(i)\\
&\le C\sqrt{\log_2 M}\sum_{i=1}^M w_i B_0^+(q,i).
\end{align*}
The same bound for the negative sign follows by applying this argument to the
reflected input, since reflection exchanges the positive and negative bits and
keeps the interval lengths, while the reflected (rescaled) bias $1-\alpha$ has the same
distribution as $\alpha$. Summing over all levels and both signs, and using
\cref{eq:bit-cost,eq:target-cost}, we obtain
\[
\Ex{\alpha}{\ALG}\le C\sqrt{\log_2 M}\,\OPT.
\]
Since $M\le2n-1$ and $\alpha=(1+\lambda)/2$, this is the claimed bound on
$\Ex{\lambda}{\ALG}$.
\end{proof}

\subsection{Proofs of the auxiliary claims}\label{sec:auxiliary-proofs}

In \cref{sec:unused-identification}, we used \cref{clm:unused-location}
to express the level bits as values of best step function approximators. To prove the
proposition, we first show that the occupied set $U_t$ minimizes the
biased cost of matching the first $t$ requests among all sets of $t$
servers. This is not immediate from the definition of
\textsc{Biased Permutation}, since the algorithm considers only sets
obtained by adding one server to $U_{t-1}$. We use the alternating-path
argument for \textsc{Permutation}~\cite{KP93,KMV94,GKS20} to show that
this restriction does not change the minimum.

\begin{claim}[Prefix optimality]\label{clm:prefix-optimum}
Fix $\lambda\in[-1/2,1/2]$. For each $t\in\{0,\ldots,n\}$, the set $U_t$
chosen by \textsc{Biased Permutation} satisfies
\[
\mathrm{MinCost}_t(U_t)=\min_{U\subseteq S,\ |U|=t}\mathrm{MinCost}_t(U).
\]
\end{claim}

\begin{proof}
The proof is by induction on $t$. For $t=0$, the empty matching is
optimal. Let $t\ge1$. By the induction hypothesis, there is a matching
$\mathcal{A}$ of the first $t-1$ requests to $U_{t-1}$ whose biased cost is
minimum over all sets of $t-1$ servers. Let $\mathcal{O}$ be a
minimum biased-cost matching of the first $t$ requests over all sets of
$t$ servers. Since the algorithm compares the extensions of $U_{t-1}$ by
one server, it suffices to find a matching with the same cost as
$\mathcal{O}$ that uses one of these extensions.

To construct such a matching, consider the connected component (within the graph
formed by the edges in $\mathcal{A}\triangle\mathcal{O}$) that contains $r_t$. As $r_t$ is
unmatched in $\mathcal{A}$, this component is an alternating path
$P$ that starts with the edge of $r_t$ in $\mathcal{O}$. Every earlier
request on $P$ has an edge in each matching, so $P$ ends at a server $s$
along an edge of $\mathcal{O}$. This server is unused by
$\mathcal{A}$, since otherwise its edge in $\mathcal{A}$ would
extend the path. Now let $\mathcal{A}'$ be obtained from
$\mathcal{A}$ by switching to the edges of $\mathcal{O}$ on $P$.
After the switch, the endpoints $r_t$ and $s$ of $P$ (which are unmatched in
$\mathcal{A}$) become matched, while every other request and server on $P$
remains matched. Thus $\mathcal{A}'$ matches the first $t$
requests with server set $U_{t-1}\cup\{s\}$.

It remains to compare the costs of $\mathcal{A}'$ and $\mathcal{O}$.
The two matchings agree on $P$ and on the edges that $\mathcal{A}$ and
$\mathcal{O}$ have in common, so they can differ only on the other
components of $\mathcal{A}\triangle\mathcal{O}$.  For every component $Q\ne P$ of
$\mathcal{A}\triangle\mathcal{O}$, consider modifying $\mathcal{A}$ by
replacing its edges on $Q$ with those of $\mathcal{O}$. Note that the result is again a matching of the first $t-1$
requests. Indeed, since $r_t$ lies on $P$, every request on $Q$ has one edge
from each matching, so it remains matched after the switch. Moreover, since
the entire component is switched, no server ends up matched twice. The new
matching may use a different set of servers, but it covers the same $t-1$
requests. As the switch adds the edges $Q\cap\mathcal{O}$ and removes the
edges $Q\cap\mathcal{A}$, it changes the biased cost by
\[
\Delta_Q=\mathrm{BiasedCost}_\lambda(Q\cap\mathcal{O})
-\mathrm{BiasedCost}_\lambda(Q\cap\mathcal{A}).
\]
Since $\mathcal{A}$ is optimal over all server sets for these requests, the
switch cannot lower the cost, and hence $\Delta_Q\ge0$.

Finally, $\mathcal{A}'$ coincides with $\mathcal{A}$ on every
component $Q\ne P$. Switching all of these components therefore turns
$\mathcal{A}'$ into $\mathcal{O}$ and changes the cost by $\Delta_Q$
on each of them. Hence
\[
\mathrm{BiasedCost}_\lambda(\mathcal{O})
=\mathrm{BiasedCost}_\lambda(\mathcal{A}')+\sum_{Q\ne P}\Delta_Q
\ge\mathrm{BiasedCost}_\lambda(\mathcal{A}').
\]
By optimality of $\mathcal{O}$, equality holds. Thus the extension
$U_{t-1}\cup\{s\}$ achieves the minimum over all sets of $t$ servers, and
so does $U_t$, which the algorithm chooses as a minimizing extension.
\end{proof}

\paragraph*{Remark.}
The above claim holds for any real-valued cost
function on request--server pairs, with $\mathrm{BiasedCost}_\lambda$
replaced by this function in the definitions of $\mathrm{MinCost}_t$ and of
the algorithm.

\paragraph*{Locating the unused servers.}
By \cref{clm:prefix-optimum}, $U_t$ minimizes the biased cost of
matching the first $t$ requests. Since the unused servers are exactly the servers
outside $U_t$, this optimality also constrains their locations. To make use
of this property, we express $\mathrm{MinCost}_t(U)$ in terms of the locations of the
servers outside $U$.
As outlined in \cref{sec:unused-identification}, the cost then splits
into one term for each unused server, and the best step function
approximators minimize these terms separately. Then we finish the argument by showing that
the locations of the unused servers can be detected by combining the
individual approximators.

Fix $0\le t<n$. Recall that $S_z$ denotes the number of servers to the
left of $I_z$, $R_{t,z}$ is the number of the first $t$ requests there, and
$N_{t,z}$ is the number of unused servers there after $t$ assignments.  Let $U$ be any set of $t$ servers,
$m=n-t$ be the number of servers outside $U$ and $\nu_z=\nu_z(U)$ the number of them
to the left of $I_z$. Note that $\nu_z=N_{t,z}$ when $U=U_t$. We also write
$e_z=S_z-R_{t,z}$ and $u_\ell=u_{t,\ell}$, where $u_{t,\ell}$ is the
function from \cref{sec:unused-identification}, so that
$u_\ell(z)=\1\{e_z\ge\ell\}$.

We will first compute $\mathrm{MinCost}_t(U)$. As noted in \cref{sec:algorithm}, a
matching to $U$ that minimizes the distance also minimizes the biased cost.
The sorted matching is such a matching, so it suffices to count its
crossings. Now, the difference between the rightward and leftward crossings
of an interval \(I_z\) is given by \(R_{t,z}-(S_z-\nu_z)=\nu_z-e_z\). Here, we call a crossing of $I_z$
rightward if its request lies to the left of $I_z$ and its server to the
right, and leftward otherwise. As in the proof of
\cref{clm:optimal-cost}, the sorted matching crosses $I_z$ in at most one
direction, and hence there are $|\nu_z-e_z|$ crossings in total. As a result, we get,
\[
\mathrm{MinCost}_t(U)
=\sum_{z=1}^M w_z\bigl(|\nu_z(U)-e_z|+\lambda(\nu_z(U)-e_z)\bigr).
\]
Now we rewrite the above expression to separate the contributions of the
individual servers counted by \(\nu_z(U)\). This can be done by first writing
the cost at \(I_z\) as the following telescoping sum:
\begin{align*}
|\nu_z-e_z|+\lambda(\nu_z-e_z)
&=|e_z|-\lambda e_z
+\sum_{\ell=1}^{\nu_z}\bigl(|\ell-e_z|-|\ell-1-e_z|+\lambda\bigr)\\
&=|e_z|-\lambda e_z
+\sum_{\ell=1}^{\nu_z}\bigl(1+\lambda-2u_\ell(z)\bigr)
\qquad\text{(using $u_\ell(z)=\1\{e_z\ge\ell\}$)}\\
&=|e_z|-\lambda e_z
+2\sum_{\ell=1}^{\nu_z}\bigl(\alpha-u_\ell(z)\bigr)
\qquad\text{(since $1+\lambda=2\alpha$).}
\end{align*}

Multiplying by $w_z$ and summing over all intervals, we get
\begin{equation}\label{eq:unused-cost-telescope}
\mathrm{MinCost}_t(U)
=\sum_{z=1}^M w_z\bigl(|e_z|-\lambda e_z\bigr)
+2\sum_{z=1}^M\sum_{\ell=1}^{\nu_z}w_z\bigl(\alpha-u_\ell(z)\bigr).
\end{equation}
We write $c_t=\sum_{z=1}^M w_z(|e_z|-\lambda e_z)$ for the first term on the
right-hand side, which does not depend on $U$ since $e_z$ is determined by
the input.
Next, we regroup the double summation by unused server. For
$1\le\ell\le m$, let $k_\ell(U)$ be the index such that the $\ell$-th server
outside $U$ from the left lies at $x_{k_\ell(U)}$, so that
$k_1(U)\le\cdots\le k_m(U)$. Observe that the inner sum in \cref{eq:unused-cost-telescope} runs from
$\ell=1$ to $\nu_z$. Thus the term for $\ell$ appears only when the $\ell$-th
unused server lies to the left of $I_z$. In other words, this server
contributes only to the intervals to its right, and by exchanging the order of
summation we obtain
\begin{align*}
\sum_{z=1}^M\sum_{\ell=1}^{\nu_z}w_z\bigl(\alpha-u_\ell(z)\bigr)
&=\sum_{\ell=1}^m\sum_{z=k_\ell(U)+1}^M w_z\bigl(\alpha-u_\ell(z)\bigr)\\
&=\sum_{\ell=1}^m\left(
  \sum_{z=1}^M w_z\bigl(\alpha-u_\ell(z)\bigr)
  -\sum_{z=1}^{k_\ell(U)} w_z\bigl(\alpha-u_\ell(z)\bigr)
  \right)\\
&=\sum_{\ell=1}^m\sum_{z=1}^M w_z\bigl(\alpha-u_\ell(z)\bigr)
  +\sum_{\ell=1}^m\Cost_\alpha^{u_\ell}\bigl(k_\ell(U)\bigr).
\end{align*}
The last equality follows because the negative of the prefix sum through
$k_\ell(U)$ is exactly the boundary cost $\Cost_\alpha^{u_\ell}(k_\ell(U))$
from \cref{sec:unused-identification}. The sum over all intervals is
also independent of $U$. Hence, setting
$a_t=c_t+2\sum_{\ell=1}^m\sum_{z=1}^M w_z(\alpha-u_\ell(z))$, the cost becomes
\begin{equation}\label{eq:unused-decomposition}
\mathrm{MinCost}_t(U)
=a_t+2\sum_{\ell=1}^m\Cost_\alpha^{u_\ell}\bigl(k_\ell(U)\bigr).
\end{equation}

This identity is one of the key ingredients of our proof, as it allows us to write
$\mathrm{MinCost}_t(U)$ in terms of the boundary costs corresponding to the
individual unused servers.
Note that the
functions $u_\ell$ are fixed by the input, and the best step function
approximator of each $u_\ell$ minimizes its boundary cost over all step
functions. Thus
$\Cost_\alpha^{u_\ell}(k_\ell(U))\ge\min_{0\le j\le M}\Cost_\alpha^{u_\ell}(j)$
for every $\ell$, and summing over $\ell$ gives the following lower bound
for every set $U$ of $t$ servers,
\[
\mathrm{MinCost}_t(U)
\ge a_t+2\sum_{\ell=1}^m\min_{0\le j\le M}\Cost_\alpha^{u_\ell}(j).
\]
Moreover, equality holds if and only if each $k_\ell(U)$ minimizes its term.

The best step function approximator of $u_\ell$ jumps at the rightmost
minimizer of the $\ell$-th term. The lower bound is attained if these jumps
give the unused locations of some set $U$ in left-to-right order. The
following claim shows that this is possible, since the jumps are in order
and no location carries more jumps than it has server copies.

\begin{claim}[Feasible jumps]\label{clm:feasible-boundaries}
Fix $0\le t<n$ and $\alpha\in[1/4,3/4]$, let $m=n-t$, and for
$1\le\ell\le m$ let $k_\ell^*=k_{u_{t,\ell}}(\alpha)$ be the index of
the best step function approximator of $u_{t,\ell}$. Then:
\begin{enumerate}
\item[(a)] The indices are ordered, that is,
$k_1^*\le\cdots\le k_m^*$.
\item[(b)] For each $0\le k\le M$, the number of indices $\ell$ with
$k_\ell^*=k$ is at most the number of server copies at $x_k$.
\end{enumerate}
\end{claim}

\begin{proof}
We keep the notation $e_z$ and $u_\ell$ from above. For (a), it suffices
to compare two consecutive indices. Fix $1\le\ell<m$ and recall that
$k_\ell^*$ minimizes the cost for $u_\ell$ over all indices. To
establish $k_{\ell+1}^*\ge k_\ell^*$, it suffices to show that $k_\ell^*$
also minimizes the cost for $u_{\ell+1}$ among the indices
$0,\ldots,k_\ell^*$, since the best step function approximator jumps at the
rightmost minimizer.

For any index $b<k_\ell^*$, the cost at $k_\ell^*$ minus the cost
at $b$ is the sum of $w_z(u_\ell(z)-\alpha)$ over $b<z\le k_\ell^*$.
Since $u_\ell(z)=\1\{e_z\ge\ell\}$, we have $u_{\ell+1}(z)\le u_\ell(z)$
for every $z$. Hence replacing $u_\ell$ by $u_{\ell+1}$ cannot increase
this difference. We obtain
\[
\Cost_\alpha^{u_{\ell+1}}(k_\ell^*)-\Cost_\alpha^{u_{\ell+1}}(b)
\le \Cost_\alpha^{u_\ell}(k_\ell^*)-\Cost_\alpha^{u_\ell}(b)\le 0,
\]
where the last inequality holds because $k_\ell^*$ minimizes the cost for
$u_\ell$. Hence $k_{\ell+1}^*\ge k_\ell^*$.

For (b), fix $0\le k\le M$. To bound the number of indices $\ell$ for
which the jump lies at $x_k$, we use the fact that the cost at $k$ must be
at most the cost at each neighboring index.
Since $\alpha\in[1/4,3/4]$, the cost falls across $I_z$
when $u_\ell(z)=0$ and rises when $u_\ell(z)=1$. In particular,
adjacent indices have distinct costs.

The cost at $x_k$ is therefore strictly smaller than at both $x_{k-1}$ and
$x_{k+1}$ when $0<k<M$, and so the cost falls across $I_k$ and rises across
$I_{k+1}$. Thus $u_\ell$ changes from zero to one at $x_k$, which by
definition means that $e_k<\ell\le e_{k+1}$. At the end locations, the same
argument gives the upper bound $\ell\le e_1$ at $x_0$ and the lower bound
$e_M<\ell$ at $x_M$. Before $x_0$ there are no servers or requests, so
$e_0=0$. After $x_M$ the count includes all $n$ servers and all $t$
arrived requests, so $e_{M+1}=n-t=m$. The other bound in each case
now follows from $1\le\ell\le m$.

It follows that the jump can lie at $x_k$ only for indices $\ell$ in
$(e_k,e_{k+1}]$. This interval is empty if $e_{k+1}\le e_k$ and contains
exactly $e_{k+1}-e_k$ integers otherwise.

To relate this difference to the number of server copies at $x_k$, recall
that $e_z=S_z-R_{t,z}$. In $e_k$ we count the servers and arrived requests
strictly to the left of $x_k$, while in $e_{k+1}$ we also count those at
$x_k$ itself. The contributions from all locations to the left therefore
cancel in $e_{k+1}-e_k$, leaving the number of server copies at $x_k$
minus the number of requests that have arrived there. Hence
\[
\#\{\ell: k_\ell^*=k\}
\le\max\{e_{k+1}-e_k,0\}
\le\#\{\text{server copies at }x_k\}.\qedhere
\]
\end{proof}

We now return to \cref{clm:unused-location}. Fix a time $0\le t<n$ and
recall the two locations we wish to compare for each $1\le\ell\le n-t$.
\begin{itemize}[nosep,topsep=4pt]
\item The algorithm's $\ell$-th unused server from the left lies at $x_{k_\ell(U_t)}$.
\item The best step function approximator of $u_{t,\ell}$ jumps at
$x_{k_\ell^*}$, where $k_\ell^*=k_{u_{t,\ell}}(\alpha)$
is the rightmost minimizer of $\Cost_\alpha^{u_{t,\ell}}$.
\end{itemize}
We will show that for all but finitely many $\alpha$, $k_\ell(U_t)=k_\ell^*$
for every $\ell$.

\begin{proof}[Proof of \cref{clm:unused-location}]
When $M=0$, all servers lie at $x_0$, the only possible jump location.
For $M\ge1$, we first compare the costs at the two indices.
By \cref{clm:feasible-boundaries}, the locations $x_{k_1^*},\ldots,x_{k_{n-t}^*}$
are those of $n-t$ distinct server copies in left-to-right order.
The remaining $t$ servers form a set $U$ with $k_\ell(U)=k_\ell^*$ for
every $\ell$. Replacing $U_t$ by $U$ in
\eqref{eq:unused-decomposition} therefore cannot increase any term.
If any term decreased, the sum would decrease as well, contradicting
the optimality of $U_t$ established in \cref{clm:prefix-optimum}.
Hence for every $\ell$,
\[
\Cost_\alpha^{u_{t,\ell}}\bigl(k_\ell(U_t)\bigr)
=\Cost_\alpha^{u_{t,\ell}}(k_\ell^*).
\]

The only way $k_\ell(U_t)$ and $k_\ell^*$ can now differ is if two
distinct indices have the same cost. For any $a<b$, the difference
between their costs is
\[
\Cost_\alpha^{u_{t,\ell}}(b)-\Cost_\alpha^{u_{t,\ell}}(a)
=\sum_{z=a+1}^b w_z u_{t,\ell}(z)-\alpha(x_b-x_a),
\]
so the two costs agree only when $\alpha$ equals the weighted average of
$u_{t,\ell}$ over the intervals between $x_a$ and $x_b$. This average
is determined before $\alpha$ is drawn, since the input fixes both the
widths $w_z$ and the function $u_{t,\ell}$. Hence ties are possible only
at the finitely many such averages obtained as $t,\ell,a,b$ vary. Since
$\alpha$ is uniform on $[1/4,3/4]$, this finite set has probability zero. For
every other $\alpha$, equality of the costs implies $k_\ell(U_t)=k_\ell^*$
for all $t$ and $\ell$. As $N_{t,i}\ge\ell$ exactly when the $\ell$-th
unused server lies to the left of $I_i$, we conclude from the definition of
$h_k$ that
\[
\1\{N_{t,i}\ge\ell\}
=\1\{k_\ell(U_t)<i\}
=\1\{k_\ell^*<i\}
=b_\alpha^{u_{t,\ell}}(i).\qedhere
\]
\end{proof}

\section{Bounding bit flips}\label{sec:static-motion}

In this section, we prove the abstract variation lemma
(\cref{lem:static-variation}) that we used to obtain our main result. We
first recall the notation from \cref{sec:matching-reduction} that we need,
and then introduce a few new definitions.

\paragraph*{Recalled notation.} As before, ${\sf X} = \{x_0<\cdots<x_M\}$ are
the distinct locations of all servers and requests, \(I_i=(x_{i-1},x_i)\) is
the \(i\)-th interval and \(w_i=x_i-x_{i-1}\) is its width, for
\(i\in[M]=\{1,\ldots,M\}\). For \(0\le k\le M\), \(h_k\) is the step function at
\(x_k\), and we use the index \(k\) to refer both to \(h_k\) and to its jump
location \(x_k\). For a function \(f\colon[M]\to\{0,1\}\) and a bias
\(\alpha\), \(\Cost_\alpha^f\) is the boundary cost, \(k_f(\alpha)\) is the
index of the best step function approximator of \(f\), and
\(b_\alpha^f(i)=h_{k_f(\alpha)}(i)\) is its value at \(I_i\)
(\cref{sec:unused-identification}).

We also recall from \cref{sec:static-problem} the target
\(g\colon[M]\to\{0,1\}\), which is arbitrary but fixed throughout this section.
For an interval \(I_i\) and an order \(\pi\), the history at \(I_i\) is the
sequence \(f_0=h_{i-g(i)},f_1,\ldots,f_K=g\), along which we follow the bits
\(b_{t,i}=b_\alpha^{f_t}(i)\). The quantities of interest are the flip count
\(\Flips_{\pi,i}(\alpha)\), its worst-case expectation \(V_g(i)\), and the total
mass \(G=\sum_{i=1}^M w_i g(i)\) of the target. When the interval \(I_i\) is
fixed, we suppress \(i\) and write \(\Flips_\pi(\alpha)\), and we restore it
whenever different intervals are involved. An example is shown in
\cref{fig:flips-example}. For convenience, we restate the lemma that we prove
in this section.

\staticvariation

Some letters used in \cref{sec:matching-reduction}, such as \(D\), \(q\),
\(\ell\) and \(B\), take new meanings in this section.

\paragraph*{New notation.} We write \(D=[x_0,x_M]\), and for an interval \(J\)
we write \(|J|\) for its length. Given any
function \(f:[M]\to\R\) on the intervals, we write \(\tilde f:\R\to\R\)
for its extension to the line: \(\tilde f(x)=f(i)\) whenever
\(x\in I_i\) for some \(i\), and \(\tilde f(x)=0\) otherwise.

Given any function \(f:[M]\to\{0,1\}\), we define two quantities:
(1)~the \emph{cumulative mass curve} (or \emph{mass curve}, for short)
of \(f\), denoted by \(m_f\); and (2)~the average of \(\tilde f\) over a
closed interval \([c,d]\) with \(c<d\), which is the slope of the \emph{chord}
of \(m_f\) (the line connecting \((c,m_f(c))\) and \((d,m_f(d))\)) between \(c\)
and \(d\). We refer to the latter as the \emph{gradient} of \(m_f\) over \([c,d]\)
and denote it by \(\langle \tilde{f}\rangle_{[c,d]}\). Formally,
\[
 m_f(y)=\int_{-\infty}^{y}\tilde f(s)\,ds,\quad y\in\R,
 \qquad\qquad
 \langle \tilde{f}\rangle_{[c,d]}=\frac{m_f(d)-m_f(c)}{d-c}.
\]

\begin{figure}[!htbp]
\centering
\begin{tikzpicture}[x=0.76cm,y=0.62cm,font=\small]
\draw[->,gray] (-0.2,0)--(9.6,0);
\draw[->,gray] (0,-1.32)--(0,5.0);
\node[overlay,left=1pt] at (0,0) {$x_0$};
\fill[black!8] (4.2,0) rectangle (4.8,4.75);
\draw[densely dotted] (4.2,0)--(4.2,4.75);
\draw[densely dotted] (4.8,0)--(4.8,4.75);
\node[below,text height=1.5ex,text depth=0.4ex] at (4.2,0) {$a$};
\node[below,text height=1.5ex,text depth=0.4ex] at (4.8,0) {$b$};
\node at (4.5,4.45) {$I_i$};
\draw[line width=1.2pt] (0,0)--(0.8,0.8)--(1.8,0.8)--(2.7,0.8)--(3.4,1.5)
  --(4.2,2.3)--(4.8,2.3)--(5.5,3.0)--(6.6,3.0)--(7.5,3.0)--(8.3,3.8)--(9.1,4.6);
\node[above left] at (8.7,4.2) {$m_f$};
\draw[dashed,thick] (0,-0.96)--(8.1,3.9);
\node[below] at (5.7,1.76) {slope $\alpha$};
\fill (6.6,3.0) circle (2pt);
\draw[densely dotted] (6.6,0)--(6.6,3.0);
\node[below,text height=1.5ex,text depth=0.4ex] at (6.6,0) {$x_k$};
\draw[black!55, densely dotted] (0,1.56)--(4.2,1.56);
\draw[black!65, thin] (-0.12,1.56)--(0.12,1.56);
\fill (0,-0.96) circle (1.45pt);
\fill (4.2,1.56) circle (1.45pt);
\draw[<->,black!65,thin] (4.04,0)--(4.04,1.56);
\begin{scope}[overlay,every node/.style={anchor=east,font=\footnotesize,text=black!80,inner sep=1pt}]
  \node at (-0.21,1.56) {$\zeta_{\alpha,f}(k)$};
  \node at (-0.21,-0.96) {$\Cost_\alpha^f(k)$};
\end{scope}
\end{tikzpicture}
\caption{The heights of the line of slope $\alpha$ at $x_0$ and $a$.}
\label{fig:boundary-height}
\label{fact:zeta-minimizer}
\end{figure}
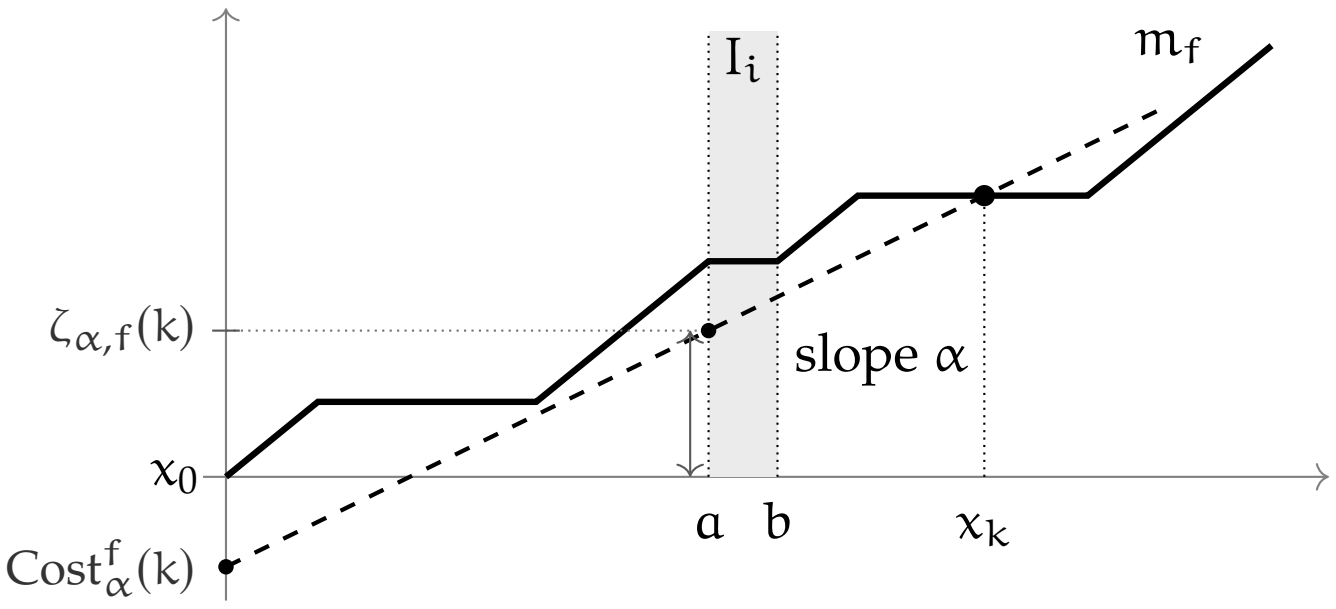

Before proceeding further, we relate the boundary cost
\(\Cost_\alpha^f(k)\) to the mass curve \(m_f\). Since
\(m_f(x_k)=\sum_{z=1}^k w_z f(z)\), we have
\[
 \Cost_\alpha^f(k)=\sum_{z=1}^k w_z\bigl(f(z)-\alpha\bigr)
 =m_f(x_k)-\alpha(x_k-x_0).
\]
Now imagine raising a line of slope \(\alpha\) from below \(m_f\). It reaches
the point \((x_k,m_f(x_k))\) when its height at \(x_0\) is
\(\Cost_\alpha^f(k)\) (see \cref{fig:boundary-height}). Thus the first
jump locations it touches are precisely those of minimum cost, and the best
step function approximator jumps at the rightmost of them.

A useful observation is that we can measure the height of the line at
any fixed point without changing which step function is selected.
In particular, when the line reaches \((x_k,m_f(x_k))\), its height
at the left endpoint \(a=x_{i-1}\) of \(I_i\) is
\[
 \zeta_{\alpha,f}(k):=\Cost_\alpha^f(k)+\alpha(a-x_0)
 =m_f(x_k)+\alpha(a-x_k).
\]
The shift is independent of \(k\), so \(\zeta_{\alpha,f}\) and
\(\Cost_\alpha^f\) have the same rightmost minimizer.

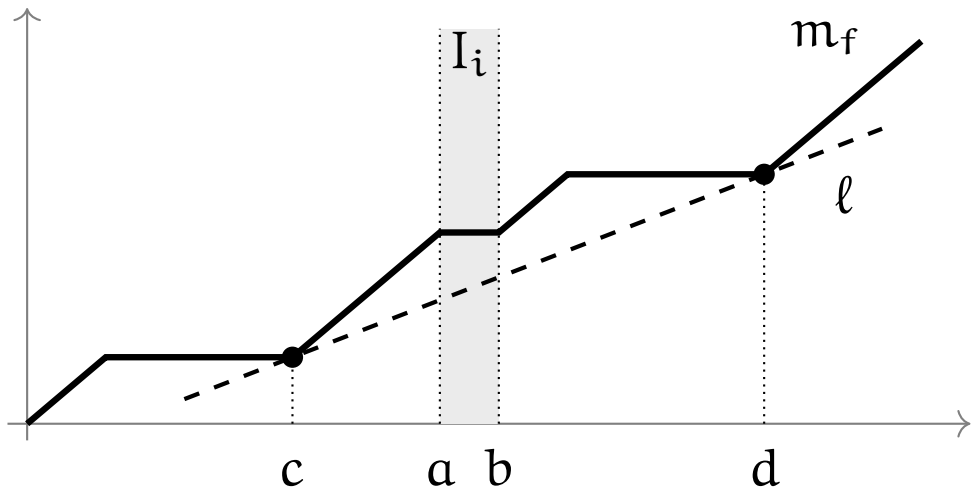
\begin{figure}[!htbp]
\centering
\begin{tikzpicture}[x=0.65cm,y=0.55cm,font=\small]
\draw[->,gray] (-0.2,0)--(9.6,0);
\draw[->,gray] (0,-0.2)--(0,5.0);
\fill[black!8] (4.2,0) rectangle (4.8,4.75);
\draw[densely dotted] (4.2,0)--(4.2,4.75);
\draw[densely dotted] (4.8,0)--(4.8,4.75);
\node[below,text height=1.5ex,text depth=0.4ex] at (4.2,0) {$a$};
\node[below,text height=1.5ex,text depth=0.4ex] at (4.8,0) {$b$};
\node at (4.5,4.45) {$I_i$};
\draw[line width=1.2pt] (0,0)--(0.8,0.8)--(1.8,0.8)--(2.7,0.8)--(3.4,1.5)
  --(4.2,2.3)--(4.8,2.3)--(5.5,3.0)--(6.6,3.0)--(7.5,3.0)--(8.3,3.8)--(9.1,4.6);
\node[above left] at (8.7,4.2) {$m_f$};
\draw[dashed,thick] (1.6,0.296)--(8.7,3.548);
\node[below right] at (8.0,3.22) {$\ell$};
\fill (2.7,0.8) circle (2pt);
\fill (7.5,3.0) circle (2pt);
\draw[densely dotted] (2.7,0)--(2.7,0.8);
\draw[densely dotted] (7.5,0)--(7.5,3.0);
\node[below,text height=1.5ex,text depth=0.4ex] at (2.7,0) {$c$};
\node[below,text height=1.5ex,text depth=0.4ex] at (7.5,0) {$d$};
\end{tikzpicture}
\caption{A line $\ell$ resting on the mass curve $m_f$ from below on both
sides of the interval $I_i=(a,b)$ that is being tracked: it touches $m_f$ at $c\le a$
and $d\ge b$ and lies below $m_f$ everywhere else.}
\label{fig:resting-line}
\end{figure}

\paragraph{A first claim.} Before we try to prove ~\cref{lem:static-variation}, we will reduce the problem of bounding
the quantity \( V_g(i)\) to a geometric question. To be a bit more specific, consider any function \(f: [M] \to \{0,1\} \) and its mass curve over an interval \(I_i=(a,b)\). Let \(p\) be the slope of the line \(\ell\) that rests on  \(m_f\) from below (on both sides of the interval \(I_i\)), as shown in \cref{fig:resting-line}.
We will show that the value of bit \( b_{t,i}\) depends on \(p\) via the relation
\( b_{t,i}= \indicator{p>\alpha}.   \)

\begin{definition}[Resting line]\label{def:resting-line}
	A line \(\ell\) \emph{rests on \(m_f\) from below on both sides of
		\(I_i=(a,b)\)} if \(\ell\le m_f\) on \(D=[x_0,x_M]\) and \(\ell\) touches \(m_f\) at
	\(c\le a\) and \(d\ge b\) for some \(c,d\in{\sf X}\).
\end{definition}

\begin{claim}\label{clm:resting-line}
	Let  \(f: [M] \to \{0,1\} \) be any function. There is a unique resting line \(\ell_f\) with respect to \(I_i\) such that for every bias \(\alpha\in \R\),
	\[b_\alpha^f(i)=\indicator{\alpha< p_f}, \]
	where \(p_f\) is the slope of \(\ell_f\).
\end{claim}

\begin{proof}
	We first show that such a line exists and then prove that it is unique.
	Let
	\[
	 \zeta^{-}(\alpha)=\min_{0\le k\le i-1}\zeta_{\alpha,f}(k)
	 \qquad\text{and}\qquad
	 \zeta^{+}(\alpha)=\min_{i\le k\le M}\zeta_{\alpha,f}(k)
	\]
	be the smallest values achieved by the step functions whose jump lies at or left of
	\(x_{i-1}=a\), and at or right of \(x_i=b\), respectively. Since
	\(h_k(i)=1\) exactly when \(k\le i-1\), and ties are broken in favor of the
	rightmost minimizer, the observation preceding \cref{fig:boundary-height} gives
	\[
	 b_\alpha^f(i)=\begin{cases}
	  1, & \zeta^{-}(\alpha)<\zeta^{+}(\alpha),\\
	  0, & \zeta^{-}\ge\zeta^{+}.
	 \end{cases}
	\]
If we define \(\gamma(\alpha):= \zeta^{+}(\alpha)-\zeta^{-}(\alpha)\) (see \cref{fig:gamma-gap}), then it follows from the above condition that \(\indicator{ \gamma(\alpha)>0 }= b_\alpha^f(i)\).
\begin{figure}[H]
\centering
\begin{tikzpicture}[x=0.76cm,y=0.855cm,font=\small]
\draw[->,gray] (-0.2,0)--(9.6,0);
\draw[->,gray] (0,-0.2)--(0,5.0);
\fill[black!8] (4.2,0) rectangle (4.8,4.75);
\draw[densely dotted] (4.2,0)--(4.2,4.75);
\draw[densely dotted] (4.8,0)--(4.8,4.75);
\node[below,text height=1.5ex,text depth=0.4ex] at (4.2,0) {$a$};
\node[below,text height=1.5ex,text depth=0.4ex] at (4.8,0) {$b$};
\node at (4.5,4.45) {$I_i$};
\draw[line width=1.2pt] (0,0)--(0.8,0.8)--(1.8,0.8)--(2.7,0.8)--(3.4,1.5)
  --(4.2,2.3)--(4.8,2.3)--(5.5,3.0)--(6.6,3.0)--(7.5,3.0)--(8.3,3.8)--(9.1,4.6);
\node[above left] at (8.7,4.2) {$m_f$};
\draw[dashed,thick] (0,0)--(4.2,0.84);
\fill (0,0) circle (2pt);
\draw[dashed,thick] (4.2,2.18)--(8.6,3.06);
\fill (4.8,2.3) circle (2pt);
\fill (4.2,0.84) circle (1.6pt);
\fill (4.2,2.18) circle (1.6pt);
\node[below,inner sep=2pt] at (5.34,2.18) {$\zeta^{+}$};
\node[below,inner sep=2pt] at (5.34,0.84) {$\zeta^{-}$};
\draw[densely dotted] (4.2,0.84)--(5.88,0.84);
\draw[densely dotted] (4.2,2.18)--(5.88,2.18);
\draw[<->,thick] (5.88,0.84)--(5.88,2.18);
\node[right] at (5.88,1.51) {$\gamma(\alpha)$};
\end{tikzpicture}
\caption{The two positions of the line of slope $\alpha$ at first contact
on the left and on the right. The gap at $a$ is
$\gamma(\alpha)=\zeta^{+}(\alpha)-\zeta^{-}(\alpha)$.}
\label{fig:gamma-gap}
\end{figure}
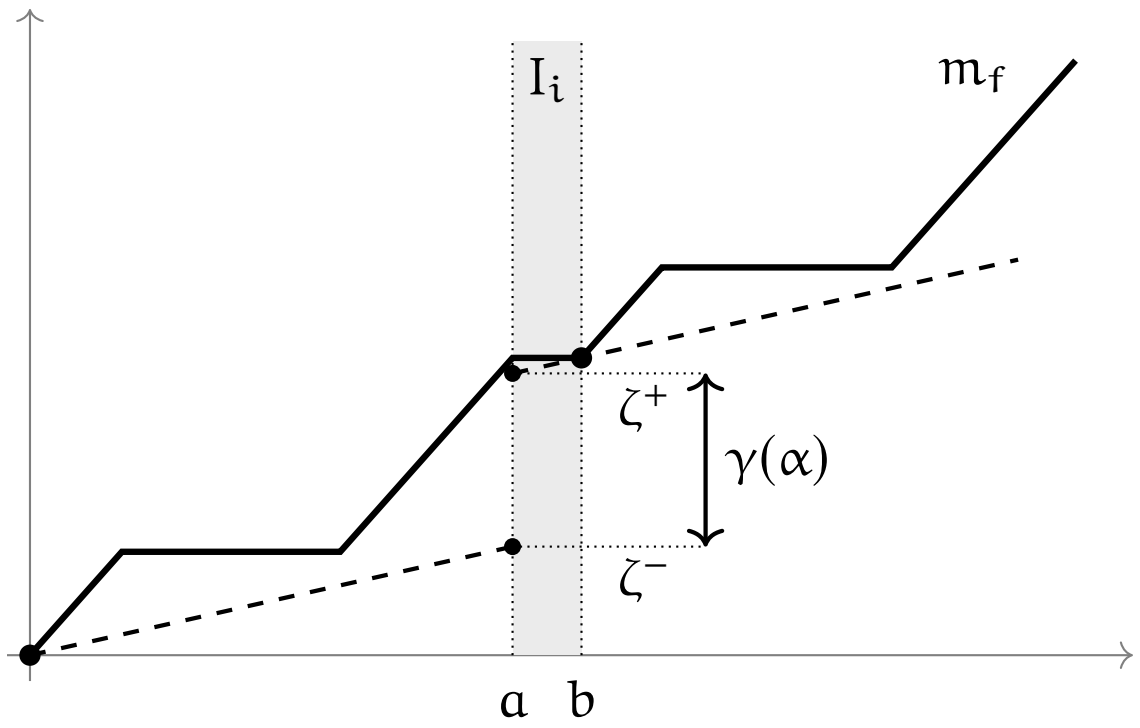

Now we claim that it suffices to show that there exists a unique scalar \(p\) such that \(\gamma(p)=0\) (see \cref{fig:gamma-zero}). To see this set \(\ell\) to be the line s.t. \[ \ell(x)=p(x-a)+\zeta^{+}(p).\]
Since \(\gamma(p)=0\), we have \(\zeta^{-}(p)=\zeta^{+}(p)\), and hence
\(\zeta^{+}(p)=\min_{0\le k\le M}\zeta_{p,f}(k)\). The line \(\ell\) satisfies the following.
\begin{enumerate}
	\item (\emph{\(\ell\) stays below \(m_f\).}) For every \(k\in\{0,1,\ldots,M\}\),
	\begin{align*}
	 \ell(x_k)&=p\,(x_k-a)+\zeta^{+}(p)\\
	 &\le p\,(x_k-a)+\zeta_{p,f}(k)
	 &&\Bigl(\zeta^{+}(p)=\min_{k'}\zeta_{p,f}(k')\Bigr)\\
	 &=m_f(x_k).
	 &&(\text{definition of }\zeta_{p,f})
	\end{align*}
	So \(\ell\le m_f\) on \({\sf X}\). As \(m_f\) is piece-wise linear, it follows that the line \(\ell\) always stays below \(m_f\).

		\item  (\emph{\(\ell\) meets \(m_f\) on both sides of \(I_i\)}) Let \(x_{k^-}\leq a\) and \(x_{k^+}\geq b\) be two locations where \(\zeta^{-}(p)\) and \(\zeta^{+}(p)\) are achieved. So we get,
		\[\ell(x_{k^{-}}) = p(x_{k^-}-a)+ \zeta^{+}(p)= p(x_{k^-}-a)+ \zeta_{p,f}(k^{-})=m_f(x_{k^-}) \]
		and similarly we have \(\ell(x_{k^{+}})=m_f(x_{k^+})\).

\end{enumerate}
\begin{figure}[!htbp]
\centering
\begin{tikzpicture}[x=0.76cm,y=0.855cm,font=\small]
\draw[->,gray] (-0.2,0)--(9.6,0);
\draw[->,gray] (0,-0.2)--(0,5.0);
\fill[black!8] (4.2,0) rectangle (4.8,4.75);
\draw[densely dotted] (4.2,0)--(4.2,4.75);
\draw[densely dotted] (4.8,0)--(4.8,4.75);
\node[below,text height=1.5ex,text depth=0.4ex] at (4.2,0) {$a$};
\node[below,text height=1.5ex,text depth=0.4ex] at (4.8,0) {$b$};
\node at (4.5,4.45) {$I_i$};
\draw[line width=1.2pt] (0,0)--(0.8,0.8)--(1.8,0.8)--(2.7,0.8)--(3.4,1.5)
  --(4.2,2.3)--(4.8,2.3)--(5.5,3.0)--(6.6,3.0)--(7.5,3.0)--(8.3,3.8)--(9.1,4.6);
\node[above left] at (8.7,4.2) {$m_f$};
\draw[dashed,black!35] (0,0)--(4.2,0.84);
\draw[dashed,black!35] (4.2,2.18)--(8.6,3.06);
\fill[black!35] (0,0) circle (2pt);
\fill[black!35] (4.8,2.3) circle (2pt);
\fill[black!35] (4.2,0.84) circle (1.6pt);
\fill[black!35] (4.2,2.18) circle (1.6pt);
\draw[dashed,thick] (1.6,0.296)--(8.6,3.504);
\fill (2.7,0.8) circle (2pt);
\fill (7.5,3.0) circle (2pt);
\node[below right] at (6.3,2.42) {slope $p$};
\fill (4.2,1.4875) circle (1.8pt);
\draw[densely dotted] (4.2,1.4875)--(5.0,0.95);
\node[right] at (5.0,0.95) {$\zeta^{-}(p)=\zeta^{+}(p)$};
\end{tikzpicture}
\caption{Changing the slope from $\alpha$ (gray, as in \cref{fig:gamma-gap})
to $p$ closes the gap at $a$. Then $\gamma(p)=0$ and the two lines
become one line resting on $m_f$ on both sides of $I_i$.}
\label{fig:gamma-zero}
\end{figure}
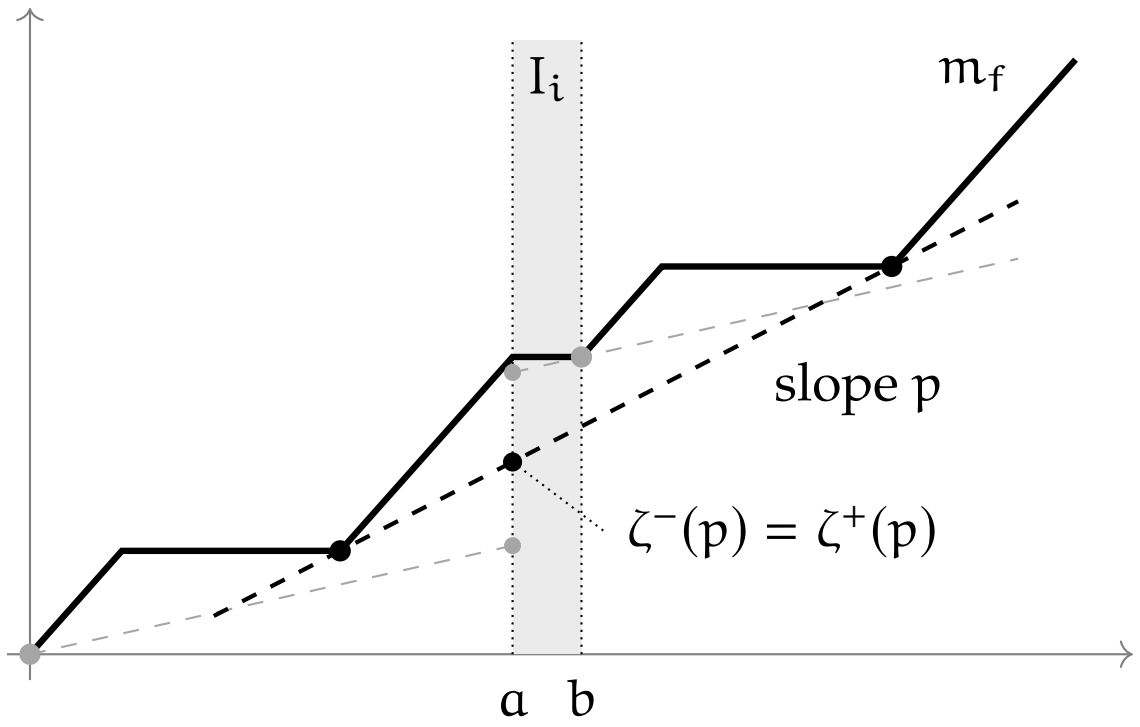
	From these two points it follows that
	\(\ell\) is a \textit{resting line}. Now we will argue the uniqueness of \(\ell\). Assume \(\ell'\) to be any resting line such that \(\ell'(x)=q(x-a)+c\) for some \(q,c\). We will show \(c= \zeta^{+}(p) \) and  \(q=p\)  implying
	\(\ell'=\ell\). For the first, for any \(k\) we have,
	\[
		c=\ell'(x_k)-q(x_k-a)\leq m_f(x_k)-q(x_k-a)=\zeta_{q,f}(k).\]
Therefore \( \zeta^{-}(q)=\min_{0\le k\le i-1}\zeta_{q,f}(k) \geq c \) and similarly,
 \( \zeta^{+}(q) \geq c \).
 Let \(x_{k_1}\leq a\) and \(x_{k_2}\geq b\) be points where \(\ell'\)
 meets \(m_f\). Thus we get,
 \[  \zeta^{-}(q) \le \zeta_{q,f}(k_1) = c \leq   \zeta^{-}(q),    \] where the equality follows from
 \(\ell'\) meeting \(m_f\) at \(x_{k_1}.\) It follows that
 \(c=\zeta^{-}(q)\). An identical argument gives
 \(c=\zeta^{+}(q)\). So we obtain \(\gamma(q)=0\). As \(p\) is the unique root of \(\gamma\), we can conclude \(p=q\) and thus, \(c=\zeta^{+}(p)\).

 It remains to show that indeed  there exists a unique scalar \(p\) such that \(\gamma(p)=0\). We prove this
 by showing:
 \begin{enumerate}[label=\roman*.]
 \item The function \(\gamma(\cdot)\) is continuous and strictly decreasing as \(\alpha\) grows.
 \item \(\gamma(0)\geq 0\geq  \gamma(1)\).
 \end{enumerate}
 We first prove (i). Towards this, first observe that \(\gamma(\cdot)\) is continuous because it is a linear combination of minimum values of affine functions.  Fix \(\alpha\), and let \(x_{k^+}\geq b\) be a location where \(\zeta^{+}(\alpha)\) is achieved. For any \(\delta>0\), we compare
   \(\zeta_{\alpha,f}(k')\) with  \(\zeta_{\alpha+\delta,f}(k')\) for every \(k'\le i-1\), and do the same for  \(\zeta_{\alpha,f}(k^{+})\). For every \(k'\le i-1\) we have,
\begin{align}
 \zeta_{\alpha+\delta,f}(k')
 &=m_f(x_{k'})+(\alpha+\delta)\,(a-x_{k'})
 &&\text{(defn.\ of \(\zeta_{\alpha+\delta,f}\))}\notag\\
 &=\zeta_{\alpha,f}(k')+\delta\,(a-x_{k'})
 &&\text{(defn.\ of \(\zeta_{\alpha,f}\))}\notag\\
 &\ge\zeta_{\alpha,f}(k').
 &&\text{(\(x_{k'}\le a\))}\label{eq:zeta-minus-mono}
\end{align}
On the other hand, we have,
\begin{align}
 \zeta^{+}(\alpha+\delta)
 &\le\zeta_{\alpha+\delta,f}(k^{+})
 &&\text{(defn.\ of \(\zeta^{+}\))}\notag\\
 &=\zeta_{\alpha,f}(k^{+})-\delta\,(x_{k^{+}}-a)
 &&\text{(defn.\ of \(\zeta_{\alpha,f}\))}\notag\\
 &\le\zeta^{+}(\alpha)-\delta\,w_i.
 &&\text{(\(x_{k^{+}}\ge b=a+w_i\))}\label{eq:zeta-plus-drop}
\end{align}
Combining the above two we obtain,
\begin{align*}
 \gamma(\alpha)-\gamma(\alpha+\delta)
 &=\bigl(\zeta^{+}(\alpha)-\zeta^{+}(\alpha+\delta)\bigr)+\bigl(\zeta^{-}(\alpha+\delta)-\zeta^{-}(\alpha)\bigr)
 \tag*{(defn.\ of \(\gamma\))}\\
 &\ge\delta\,w_i+\bigl(\zeta^{-}(\alpha+\delta)-\zeta^{-}(\alpha)\bigr)
 \tag*{(by \eqref{eq:zeta-plus-drop})}\\
 &\ge\delta\,w_i\ >\ 0.
\end{align*}
For the last inequality, let \(x_{k^-}\le a\) be a location where
\(\zeta^{-}(\alpha+\delta)\) is achieved. Applying \eqref{eq:zeta-minus-mono}
with \(k'=k^{-}\) gives
\[
 \zeta^{-}(\alpha+\delta)=\zeta_{\alpha+\delta,f}(k^{-})
 \ \ge\ \zeta_{\alpha,f}(k^{-})\ \ge\ \zeta^{-}(\alpha).
\]
So \(\bigl(\zeta^{-}(\alpha+\delta)-\zeta^{-}(\alpha)\bigr)\geq 0 \) . It follows that \(\gamma\) is strictly decreasing.

Now we finish the proof of the current claim by showing (ii) holds. For \(\gamma(0)\), we have:
\[
 \gamma(0)=\min_{k\ge i}m_f(x_k)-\min_{k\le i-1}m_f(x_k)=m_f(x_i)-m_f(x_0)\ \ge\ 0,
\]
The inequality holds because  \(\zeta_{0,f}(k)=m_f(x_k)+0\cdot(a-x_k)=m_f(x_k)\) and \(m_f\) is nondecreasing. Finally, for
 \(\gamma(1)\), we have,
 \[
 \gamma(1)=\min_{k\ge i}\bigl(m_f(x_k)+a-x_k\bigr)-\min_{k\le i-1}\bigl(m_f(x_k)+a-x_k\bigr)
 =\bigl(m_f(x_M)+a-x_M\bigr)-m_f(a)\ \le\ 0.
 \]
Here \(\zeta_{1,f}(k)=m_f(x_k)+(a-x_k)\) is nonincreasing in \(k\), since \(m_f\) has
slope at most \(1\); so the two minima are attained at \(k=M\) and \(k=i-1\)
(where \(x_{i-1}=a\)). The inequality holds because \(m_f(x_M)-m_f(a)\le x_M-a\),
again since \(m_f\) has slope at most \(1\).

Setting \(\ell_f=\ell\) and \(p_f=p\) completes the proof.
\end{proof}

Shifting the mass curve vertically shifts its resting line by the same amount
and leaves its slope unchanged, as the following corollary records. Here we say that a line rests on a function
\(\psi\colon D\to\R\) from below on both sides of \(I_i\) if the conditions of
\cref{def:resting-line} hold with \(m_f\) replaced by \(\psi\).
\begin{corollary}\label{cor:shifted-resting}
	Let \(f\colon[M]\to\{0,1\}\) and \(\delta\in\R\). Then \(\ell_f+\delta\) is the unique line
	that rests on \(m_f+\delta\) from below on both sides of \(I_i\), and its slope is
	\(p_f\).
\end{corollary}
\begin{proof}
	A line \(\ell\) satisfies \(\ell\le m_f+\delta\) on \(D\) if and only if
	\(\ell-\delta\le m_f\) on \(D\), and \(\ell\) touches \(m_f+\delta\) at a point if and only if
	\(\ell-\delta\) touches \(m_f\) at that point. Hence \(\ell\) rests on \(m_f+\delta\) from
	below on both sides of \(I_i\) if and only if \(\ell-\delta\) rests on \(m_f\) in the same
	sense. By \cref{clm:resting-line}, the only such line \(\ell-\delta\) is \(\ell_f\), so
	\(\ell=\ell_f+\delta\), which has the same slope \(p_f\) as \(\ell_f\).
\end{proof}
The next corollary shows that, to bound the expected number of bit flips, it suffices
to track how the slopes \(p_{f_t}\) change with \(t\).
\begin{corollary}[From flips to slope changes]\label{cor:flips-to-slopes}
	For every ordering \(\pi\),
	\[
	 \Ex{\alpha}{\Flips_\pi(\alpha)}\le1+2\sum_{t=1}^{K}\bigl|p_{f_t}-p_{f_{t-1}}\bigr|.
	\]
	Moreover, if \(p_{f_t}\le1/4\) for all \(t\), then \(\Ex{\alpha}{\Flips_\pi(\alpha)}=0\).
\end{corollary}
\begin{proof}
	By \cref{clm:resting-line}, \(b_{t,i}=b_\alpha^{f_t}(i)=\indicator{\alpha<p_{f_t}}\)
	for every \(t\). Hence \(b_{t,i}\ne b_{t-1,i}\) exactly when one of the conditions \(\alpha<p_{f_{t-1}}\)
	and \(\alpha<p_{f_t}\) holds and the other fails. A simple case analysis shows that
	this happens precisely when
	\[
	 \alpha\in\bigl[\min(p_{f_{t-1}},p_{f_t}),\,\max(p_{f_{t-1}},p_{f_t})\bigr).
	\]
	Write \(u=\min(p_{f_{t-1}},p_{f_t})\) and \(v=\max(p_{f_{t-1}},p_{f_t})\). Since
	\(\alpha\sim\operatorname{Unif}[1/4,3/4]\), the probability that \(\alpha\) lies in
	an interval is the length of its overlap with \([1/4,3/4]\), divided by the length
	of the interval \([1/4,3/4]\) which is \(1/2\). Hence
	\begin{align*}
	 \Pr{\alpha}{b_{t,i}\ne b_{t-1,i}}
	 &=\Pr{\alpha}{\alpha\in[u,v)}\\
	 &=2\,\bigl|[u,v)\cap[1/4,3/4]\bigr|
	 \tag*{(\(\alpha\) uniform on \([1/4,3/4]\))}\\
	 &\le2\,(v-u)=2\,\bigl|p_{f_t}-p_{f_{t-1}}\bigr|,
	 \tag*{(overlap at most \(v-u\))}
	\end{align*}
	where \(|\cdot|\) applied to an interval denotes its length.
	Summing over \(t\), and using \(b_{K,i}\le1\) for the last term of
	\(\Flips_\pi(\alpha)\), gives the first bound

	 For the second part, if \(p_{f_t}\le1/4\)
	then \(\alpha<p_{f_t}\) is impossible since \(\alpha\ge1/4\), so \(b_{t,i}=0\) for
	every \(t\) and \(\Flips_\pi(\alpha)=0\).
\end{proof}

\paragraph{Proof overview of~\cref{lem:static-variation}.}
So far we have reduced counting bit flips to a purely geometric question. By
\cref{clm:resting-line}, the bit at \(I_i\) at time \(t\) is
\(b_{t,i}=\indicator{\alpha<p_{f_t}}\), where \(p_{f_t}\) is the slope of the line
resting on the mass curve \(m_{f_t}\) from below on both sides of \(I_i\). By
\cref{cor:flips-to-slopes}, the expected number of flips at \(I_i\) is then at most
\(1+2\sum_{t}|p_{f_t}-p_{f_{t-1}}|\). Hence, to bound \(V_g(i)\) it suffices to bound
how much the resting slope \(p_{f_t}\) can move as \(f_t\) changes from \(f_0\) to
\(g\), for any ordering \(\pi\).

The difficulty is that the functions \(f_t\) depend on the ordering \(\pi\), while the
right hand side in \cref{lem:static-variation} depends only on the target \(g\). We therefore
track the resting slopes through the final mass curve \(m_g\) alone, using an
accounting device that we call the \emph{string}.

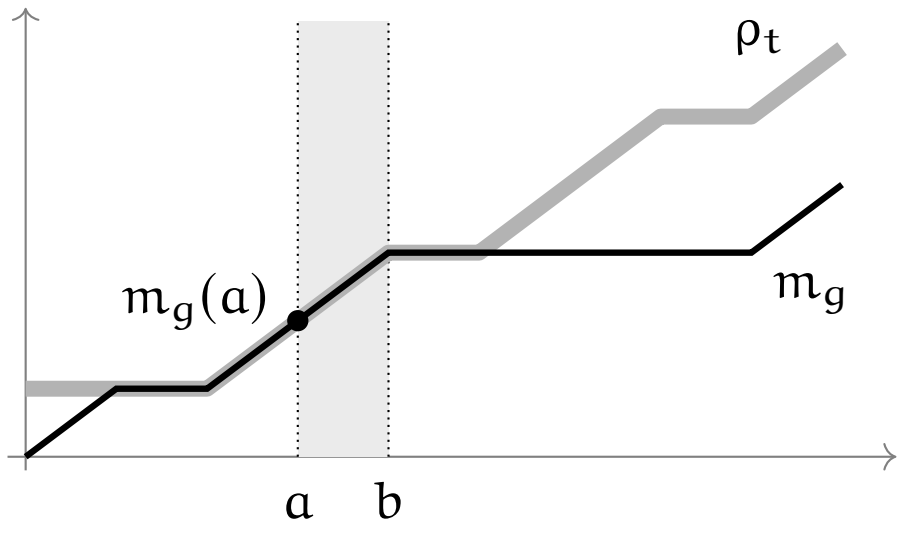
\begin{figure}[!htbp]
\centering
\begin{subfigure}{\textwidth}
\centering
\begin{tikzpicture}[x=0.6cm,y=0.45cm,font=\small]
\draw[->,gray] (-0.2,0)--(9.6,0);
\draw[->,gray] (0,-0.2)--(0,6.6);
\fill[black!8] (3,0) rectangle (4,6.4);
\draw[densely dotted] (3,0)--(3,6.4);
\draw[densely dotted] (4,0)--(4,6.4);
\node[below,text height=1.5ex,text depth=0.4ex] at (3,0) {$a$};
\node[below,text height=1.5ex,text depth=0.4ex] at (4,0) {$b$};
\draw[black!30,line width=3pt,line join=round] (0,1)--(1,1)--(2,1)--(3,2)--(4,3)--(5,3)--(6,4)
  --(7,5)--(8,5)--(9,6);
\node[above left] at (8.6,5.6) {$\rho_t$};
\draw[line width=1.2pt] (0,0)--(1,1)--(2,1)--(3,2)--(4,3)--(5,3)--(6,3)
  --(7,3)--(8,3)--(9,4);
\node[below right] at (8.0,3.0) {$m_g$};
\fill (3,2) circle (2pt);
\node[left] at (2.9,2.3) {$m_g(a)$};
\end{tikzpicture}
\caption{The string \(\rho_t\) (thick gray) is the mass curve \(m_t\) shifted
vertically so that it agrees with the final mass curve \(m_g\) (black) at \(a\).}
\label{fig:string}
\end{subfigure}

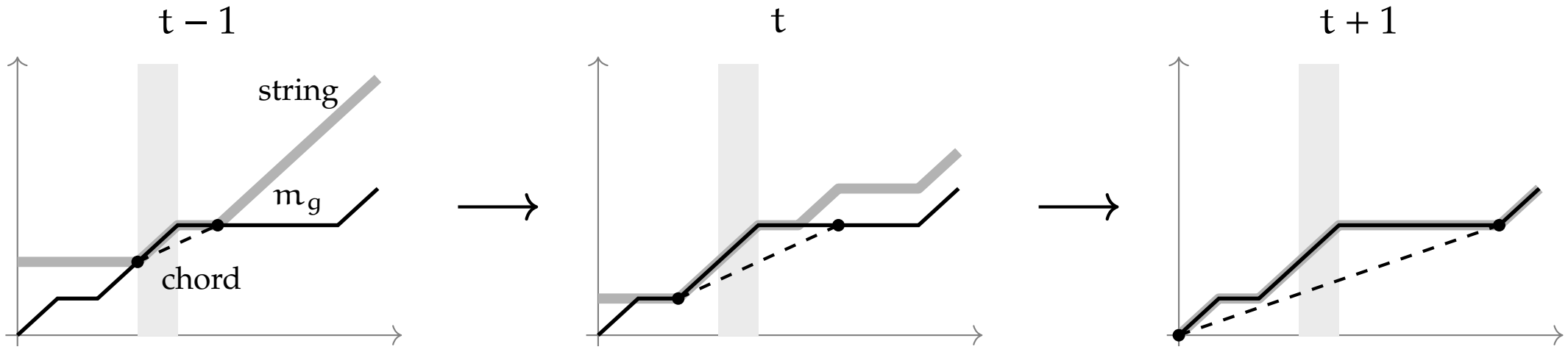
\begin{subfigure}{\textwidth}
\centering
\begin{tikzpicture}[x=0.36cm,y=0.33cm,font=\scriptsize]
\newcommand{\sagpanel}[7]{%
  \begin{scope}[shift={(#1,0)}]
  \draw[->,gray] (-0.3,0)--(9.6,0);
  \draw[->,gray] (0,-0.3)--(0,7.6);
  \fill[black!8] (3,0) rectangle (4,7.4);
  \draw[black!30,line width=2.6pt,line join=round] plot coordinates {#2};
  \draw[line width=1pt] (0,0)--(1,1)--(2,1)--(3,2)--(4,3)--(5,3)--(6,3)
    --(7,3)--(8,3)--(9,4);
  \draw[dashed,thick] (#3,#4)--(#5,#6);
  \fill (#3,#4) circle (1.6pt);
  \fill (#5,#6) circle (1.6pt);
  #7
  \end{scope}}
\sagpanel{0}{(0,2) (1,2) (2,2) (3,2) (4,3) (5,3) (6,4) (7,5) (8,6) (9,7)}
  {3}{2}{5}{3}
  {\node[left] at (8.4,6.6) {string};
   \node[above] at (7.0,2.9) {$m_g$};
   \node[below] at (4.6,2.3) {chord};}
\draw[->,thick] (11,3.5)--(13,3.5);
\sagpanel{14.5}{(0,1) (1,1) (2,1) (3,2) (4,3) (5,3) (6,4) (7,4) (8,4) (9,5)}
  {2}{1}{6}{3}{}
\draw[->,thick] (25.5,3.5)--(27.5,3.5);
\sagpanel{29}{(0,0) (1,1) (2,1) (3,2) (4,3) (5,3) (6,3) (7,3) (8,3) (9,4)}
  {0}{0}{8}{3}{}
\node[font=\small] at (4.5,8.6) {$t-1$};
\node[font=\small] at (19,8.6) {$t$};
\node[font=\small] at (33.5,8.6) {$t+1$};
\end{tikzpicture}
\caption{The string sags onto \(m_g\), and the chord of \(m_g\) cut out by its
resting line (dashed) drops while its interval widens around the interval (shaded) that is being tracked.
.}
\label{fig:sagging}
\end{subfigure}
\caption{The string and how it sags.}
\label{fig:string-sagging}
\end{figure}

The string \(\rho_t\) is the mass
curve \(m_{f_t}\) shifted vertically so that it agrees with \(m_g\) at \(a\). It
agrees with \(m_g\) on the interval that is being tracked, always lies on or above \(m_g\), only
sags as time increases, and finally comes to rest on \(m_g\) at time \(K\) (\cref{fact:string}). The invariant maintained throughout this sagging process is that, at each
time \(t\), the resting line of the string has slope exactly \(p_{f_t}\) (\cref{cor:shifted-resting}).
 Since the string lies
on or above \(m_g\) and agrees with it on \(I_i\), this line crosses \(m_g\) on both
sides of \(I_i\); between the two crossings it is a chord \(\Lambda_t\) of \(m_g\), over
an interval \(J_t\supseteq I_i\), whose slope is exactly \(p_{f_t}\). As the string
sags, these chords only drop and their intervals only grow (\cref{clm:nested-chords}). Thus the movement of the
resting slopes is captured by how far a chord of \(m_g\) around \(I_i\) can drop as
its span widens, a quantity that depends only on \(g\); see \cref{fig:sagging}.

The rest of the proof bounds the sum of these chord drops (weighted by
\(w_i\)) over all intervals in terms of \(G=\sum_{i=1}^{M}w_i\,g(i)\). Since the
chords depend on the ordering \(\pi\), we measure their drops against strips
around \(m_g\) over windows of dyadic lengths, which depend only on \(g\) (see
\cref{sec:dyadic-scales} for the key ideas behind this). We then sum these
contributions of the chord drops over all scales and intervals.

This summation needs some care, since there are about \(O(\log M)\) scales.
Bounding each scale separately and adding up the results would only give a
factor of order \(\log M\). To get around this issue, we use an \textit{oscillation inequality} (\cref{thm:oscillation}), which
controls how far \(m_g\) deviates from its chords over the windows at all
scales simultaneously. Combined with the Cauchy--Schwarz inequality, this gives the desired
\(\sqrt{1+\log_2 M}\) bound (\cref{lem:static-variation}).

\subsection{A chord drop argument.}
In this section we show that the slope of the resting line of each
\(f_t\) can be tracked by observing only the mass curve of the target function \(g\).
To reduce clutter, throughout this section we write \(m_t:=m_{f_t}\) for the
mass curve of \(f_t\), \(\ell_t:=\ell_{f_t}\) for its resting line with respect to
\(I_i\), and \(p_t:=p_{f_t}\) for the slope of \(\ell_t\). A vertical shift of \(m_t\)
does not change this slope (\cref{cor:shifted-resting}), so we can use
the string in \cref{fig:string} to track \(p_t\).

\begin{definition}[String]\label{def:string}
For \(t\in\{0,\ldots,K\}\), the \emph{string} at time \(t\) is the function
\(\rho_t\colon D\to\R\) given by
\[
 \rho_t(x)=m_g(a)+m_t(x)-m_t(a),\qquad x\in D.
\]
That is, \(\rho_t\) is the mass curve \(m_t\) shifted vertically so that it
agrees with \(m_g\) at \(a\).
\end{definition}

We will need the following fact about strings. Intuitively, it states that
(i) the string matches the target mass curve \(m_g\) across the interval that is being tracked
\(I_i=(a,b)\), (ii) the string always lies on or above \(m_g\), and (iii) the
string only sags as time \(t\) increases.

\begin{fact}\label{fact:string}
	For every \(t\in\{0,\ldots,K\}\), the string  \(\rho_t\)  satisfies:
	\begin{enumerate}[label=(\roman*)]
	 \item \(\rho_t=m_g\) on \([a,b]\);
	 \item \(\rho_t\ge m_g\) on \(D\);
	 \item \(\rho_u\le\rho_t\) on \(D\) whenever \(t<u\).
	\end{enumerate}
\end{fact}

\begin{proof}
	First observe that on \(I_i\) the mass curves \(m_t\) and \(m_g\) have
	slopes \(f_t(i)\) and \(g(i)\), respectively. Moreover, \(f_t(i)=g(i)\) for every
	\(t\), since \(f_0\) agrees with \(g\) on \(I_i\) and this entry is never flipped.
	As \(\rho_t\) is a vertical shift of \(m_t\), it follows that \(\rho_t\) has
	the same slope as \(m_g\) on \(I_i\). Moreover, by definition \(\rho_t(a)=m_g(a)\).
	Combining these two observations gives (i).

	For (ii), first observe that \(f_t\le g\) on the intervals left of \(I_i\) and
	\(f_t\ge g\) on the intervals right of \(I_i\), for every \(t\). Indeed, \(f_0\) is
	\(0\) left of \(I_i\) and \(1\) right of \(I_i\), and each update only flips an entry
	of \(f_{t-1}\) that disagrees with \(g\) to its value in \(g\). By (i), it suffices
	to consider inputs \(y\le a\) and \(y\ge b\). For \(y\le a\), the definition of \(\rho_t\) gives
	\[
	 \rho_t(y)-m_g(y)=\bigl(m_g(a)-m_g(y)\bigr)-\bigl(m_t(a)-m_t(y)\bigr)
	 =\int_{y}^{a}\bigl(\tilde g(s)-\tilde f_t(s)\bigr)\,ds\ \ge\ 0,
	\]
	since \(\tilde f_t\le\tilde g\) on \([y,a]\). Similarly, for \(y\ge b\),
	\[
	 \rho_t(y)-m_g(y)=\bigl(m_t(y)-m_t(a)\bigr)-\bigl(m_g(y)-m_g(a)\bigr)
	 =\int_{a}^{y}\bigl(\tilde f_t(s)-\tilde g(s)\bigr)\,ds\ \ge\ 0,
	\]
	since \(\tilde f_t=\tilde g\) on \(I_i\) and \(\tilde f_t\ge\tilde g\) on \([b,y]\).
	This gives (ii).

	For (iii), fix \(t<u\). By the same observation as in the previous step, entries left of \(I_i\) can
	only flip from \(0\) to \(1\), and entries right of \(I_i\) can only flip from
	\(1\) to \(0\). Hence \(f_u\ge f_t\) on the intervals left of \(I_i\),
	\(f_u\le f_t\) on the intervals right of \(I_i\), and \(f_u(i)=f_t(i)\). For
	\(y\le a\), the definition of \(\rho_t\) gives
	\[
	 \rho_u(y)-\rho_t(y)=\bigl(m_t(a)-m_t(y)\bigr)-\bigl(m_u(a)-m_u(y)\bigr)
	 =-\int_{y}^{a}\bigl(\tilde f_u(s)-\tilde f_t(s)\bigr)\,ds\ \le\ 0,
	\]
	since \(\tilde f_u\ge\tilde f_t\) on \([y,a]\). Similarly, for \(y\ge a\),
	\[
	 \rho_u(y)-\rho_t(y)=\bigl(m_u(y)-m_u(a)\bigr)-\bigl(m_t(y)-m_t(a)\bigr)
	 =\int_{a}^{y}\bigl(\tilde f_u(s)-\tilde f_t(s)\bigr)\,ds\ \le\ 0,
	\]
	since \(\tilde f_u\le\tilde f_t\) on \([a,y]\). This gives (iii).

\end{proof}

We now prove the main claim of this section. Intuitively, it says that the
resting slope \(p_t\) of each \(f_t\) can be deduced from the target. More
precisely, \(p_t\) is the slope of a chord of \(m_g\) that lies below \(m_g\) and spans
the interval \(I_i\) that we are tracking. Moreover, as \(t\) increases these chords only move down, and the intervals
they span only grow with \(t\).
\begin{claim}[Nested chords]\label{clm:nested-chords}
For every \(t\in\{0,\ldots,K\}\) there is an
interval \(J_t=[c_t,d_t]\) with \([a,b]\subseteq J_t\subseteq D\) such that the chord
\(\Lambda_t\) of \(m_g\) over \(J_t\), that is, the line through \((c_t,m_g(c_t))\) and
\((d_t,m_g(d_t))\), has slope \(p_t\) and lies below \(m_g\) on \(J_t\). In particular,
\(p_t=\langle\tilde g\rangle_{J_t}\). Moreover, for every \(0\le t<u\le K\):
\begin{enumerate}[label=(\alph*)]
 \item \(\Lambda_u\le\Lambda_t\) on \(J_t\) (both lines extended affinely);
 \item \(J_t\subseteq J_u\).
\end{enumerate}
\end{claim}

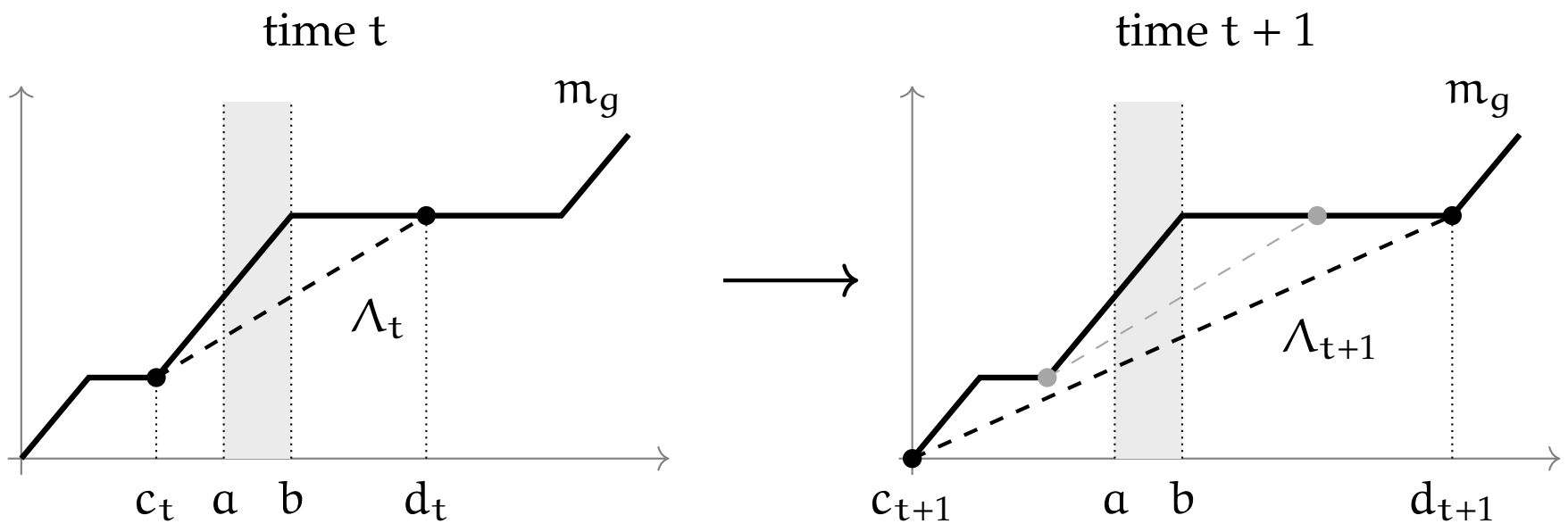
\begin{figure}[!htbp]
\centering
\begin{tikzpicture}[x=0.5cm,y=0.6cm,font=\small]
\newcommand{\mgpanel}{%
  \draw[->,gray] (-0.2,0)--(9.6,0);
  \draw[->,gray] (0,-0.2)--(0,4.6);
  \fill[black!8] (3,0) rectangle (4,4.4);
  \draw[densely dotted] (3,0)--(3,4.4);
  \draw[densely dotted] (4,0)--(4,4.4);
  \node[below,text height=1.5ex,text depth=0.4ex] at (3,0) {$a$};
  \node[below,text height=1.5ex,text depth=0.4ex] at (4,0) {$b$};
  \draw[line width=1.2pt] (0,0)--(1,1)--(2,1)--(3,2)--(4,3)--(5,3)--(6,3)
    --(7,3)--(8,3)--(9,4);
  \node[above] at (8.4,4.0) {$m_g$};}
\begin{scope}
\mgpanel
\node at (4.5,5.3) {time $t$};
\draw[dashed,thick] (2,1)--(6,3);
\fill (2,1) circle (2pt);
\fill (6,3) circle (2pt);
\draw[densely dotted] (2,0)--(2,1);
\draw[densely dotted] (6,0)--(6,3);
\node[below,text height=1.5ex,text depth=0.4ex] at (2,0) {$c_t$};
\node[below,text height=1.5ex,text depth=0.4ex] at (6,0) {$d_t$};
\node[below right] at (4.6,2.2) {$\Lambda_t$};
\end{scope}
\draw[->,thick] (10.4,2.2)--(12.4,2.2);
\begin{scope}[shift={(13.2,0)}]
\mgpanel
\node at (4.5,5.3) {time $t+1$};
\draw[dashed,black!35] (2,1)--(6,3);
\fill[black!35] (2,1) circle (2pt);
\fill[black!35] (6,3) circle (2pt);
\draw[dashed,thick] (0,0)--(8,3);
\fill (0,0) circle (2pt);
\fill (8,3) circle (2pt);
\draw[densely dotted] (8,0)--(8,3);
\node[below,text height=1.5ex,text depth=0.4ex] at (0,0) {$c_{t+1}$};
\node[below,text height=1.5ex,text depth=0.4ex] at (8,0) {$d_{t+1}$};
\node[below right] at (5.2,1.95) {$\Lambda_{t+1}$};
\end{scope}
\end{tikzpicture}
\caption{The chords of $m_g$ at times $t$ and $t+1$. The new chord
$\Lambda_{t+1}$ lies below the old one $\Lambda_t$ (gray) on $J_t=[c_t,d_t]$,
and $J_t\subseteq J_{t+1}=[c_{t+1},d_{t+1}]$.}
\label{fig:nested-chords}
\end{figure}
\begin{proof}
	We first prove the existence of \(J_t\). Fix \(t\).
	 Since
	\(\rho_t=m_t+\bigl(m_g(a)-m_t(a)\bigr)\), \cref{cor:shifted-resting} shows that
	\[
	 \Lambda_t(y)=\ell_t(y)+m_g(a)-m_t(a),\qquad y\in\R,
	\]
	is the line resting on \(\rho_t\) from below on both sides of \(I_i\), and that it
	has slope \(p_t\). That is,
	\begin{equation}\label{eq:rope-line}
	 \Lambda_t\le\rho_t\ \text{on }D,\qquad
	 \Lambda_t(\kappa_t^{\pm})=\rho_t(\kappa_t^{\pm})\ \text{for some }
	 \kappa_t^-\le a<b\le\kappa_t^+\text{ in }{\sf X}.
	\end{equation}
	Now compare \(\Lambda_t\) with \(m_g\) instead, via
	\(\Phi_t=m_g-\Lambda_t\). On \([a,b]\) we have \(m_g=\rho_t\) by
	\cref{fact:string}(i), so \(\Phi_t=\rho_t-\Lambda_t\ge0\) there by
	\eqref{eq:rope-line}. On the other hand, by \eqref{eq:rope-line} and
	\cref{fact:string}(ii),
	\[
	 \Phi_t(\kappa_t^{\pm})=m_g(\kappa_t^{\pm})-\rho_t(\kappa_t^{\pm})\le0.
	\]
	Let \(c_t\) be the largest point of \([\kappa_t^-,a]\) with \(\Phi_t\le0\), and
	\(d_t\) the smallest point of \([b,\kappa_t^+]\) with \(\Phi_t\le0\). By continuity
	of \(\Phi_t\),
	\begin{equation}\label{eq:chord-ends}
	 \Phi_t(c_t)=\Phi_t(d_t)=0,\qquad
	 \Phi_t>0\text{ on }(c_t,a]\text{ if }c_t<a,\qquad
	 \Phi_t>0\text{ on }[b,d_t)\text{ if }d_t>b.
	\end{equation}
	Set \(J_t=[c_t,d_t]\), so that
	\([a,b]\subseteq J_t\subseteq[\kappa_t^-,\kappa_t^+]\subseteq D\). By
	\eqref{eq:chord-ends}, \(\Lambda_t\) meets \(m_g\) at both ends of \(J_t\), so it is
	the chord of \(m_g\) over \(J_t\), and
	\[
	 p_t=\frac{m_g(d_t)-m_g(c_t)}{d_t-c_t}=\langle\tilde g\rangle_{J_t}.
	\]
	Moreover, \(\Lambda_t\) lies below \(m_g\) on \(J_t\), by \eqref{eq:chord-ends} and
	\(\Phi_t\ge0\) on \([a,b]\).

	It remains to prove (a) and (b). For (a), fix \(t<u\), and let \(\kappa\) be either
	of \(\kappa_t^-,\kappa_t^+\). Then
	\begin{align*}
	 \Lambda_u(\kappa)&\le\rho_u(\kappa)
	 \tag*{(by \eqref{eq:rope-line} at time \(u\))}\\
	 &\le\rho_t(\kappa)
	 \tag*{(by \cref{fact:string}(iii))}\\
	 &=\Lambda_t(\kappa).
	 \tag*{(by \eqref{eq:rope-line} at time \(t\))}
	\end{align*}
	So the affine function \(\Lambda_u-\Lambda_t\) is nonpositive at \(\kappa_t^-\) and at
	\(\kappa_t^+\), and hence on the segment between them, which contains \(J_t\).

	For (b), we show \(c_u\le c_t\); the proof of \(d_u\ge d_t\) is identical. If
	\(c_t=a\), there is nothing to show, since \(c_u\le a\). Otherwise, for every
	\(y\in(c_t,a]\) we have
	\begin{align*}
	 \Phi_u(y)&=m_g(y)-\Lambda_u(y)\\
	 &\ge m_g(y)-\Lambda_t(y)
	 \tag*{(by (a))}\\
	 &=\Phi_t(y)>0.
	 \tag*{(by \eqref{eq:chord-ends})}
	\end{align*}
	As \(c_u\) is the largest point of \([\kappa_u^-,a]\) with \(\Phi_u\le0\), it follows
	that \(c_u\le c_t\).
\end{proof}

\subsection{Dyadic scales.}\label{sec:dyadic-scales}
\definecolor{chordold}{RGB}{31,119,180}
\definecolor{chordnew}{RGB}{230,126,34}
\definecolor{chordred}{RGB}{192,57,43}
\definecolor{stripcol}{RGB}{125,70,160}

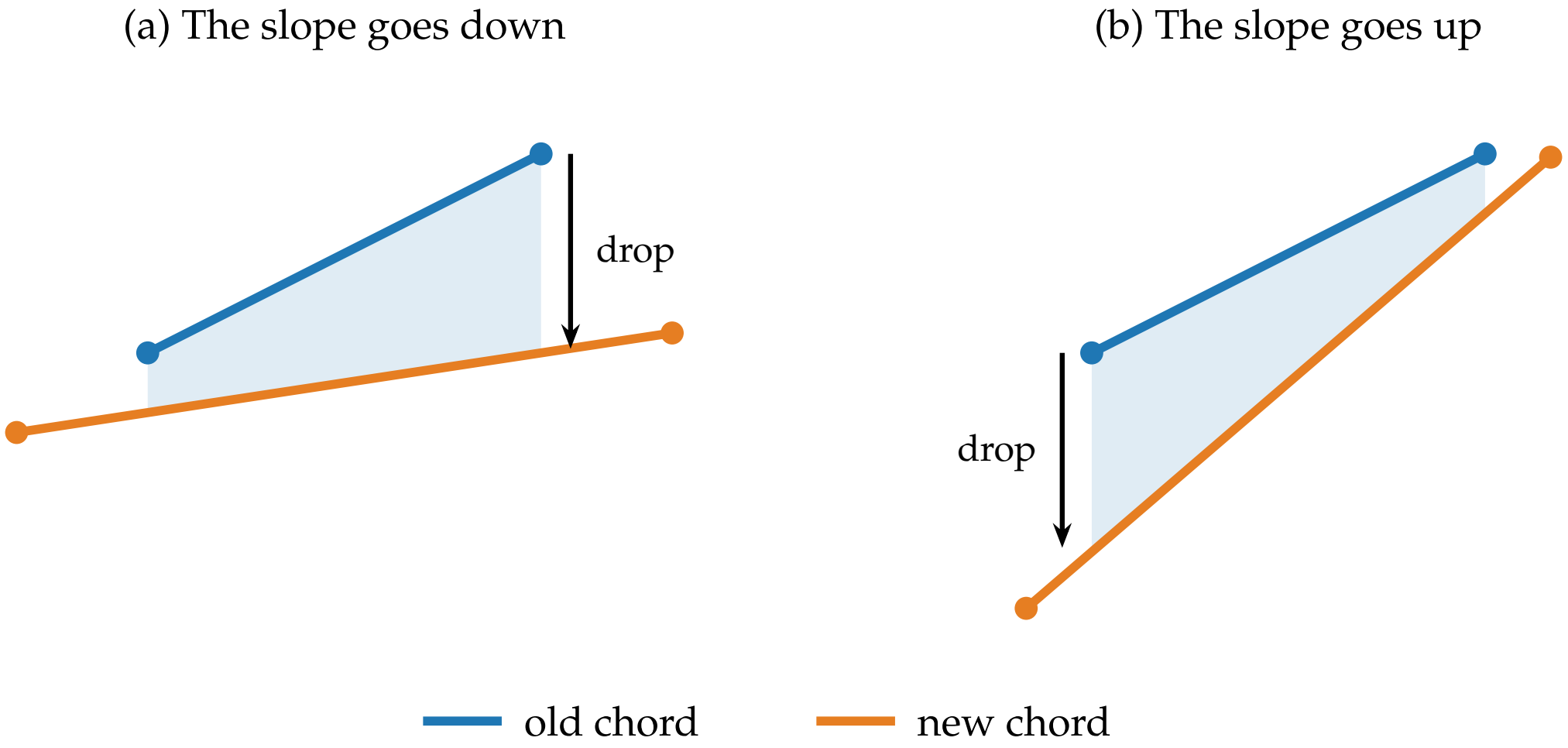
\begin{figure}[ht]
\centering
\begin{tikzpicture}[x=0.56cm,y=0.85cm,font=\small,>=Stealth]
\begin{scope}[shift={(0,0)}]
\node at (5,6.05) {(a) The slope goes down};
\fill[chordold!14] (2,2.8)--(8,4.8)--(8,2.800)--(2,2.200)--cycle;
\draw[chordnew,line width=2.2pt] (0,2.000)--(10,3.000);
\draw[chordold,line width=2.2pt] (2,2.8)--(8,4.8);
\fill[chordold] (2,2.8) circle (2.8pt); \fill[chordold] (8,4.8) circle (2.8pt);
\fill[chordnew] (0,2.000) circle (2.8pt); \fill[chordnew] (10,3.000) circle (2.8pt);
\draw[-{Stealth[length=6pt]},very thick] (8.45,4.800)--(8.45,2.840);
\node[right,font=\footnotesize,align=left] at (8.6,3.800) {drop};
\end{scope}
\begin{scope}[shift={(14.4,0)}]
\node at (5,6.05) {(b) The slope goes up};
\fill[chordold!14] (2,2.8)--(8,4.8)--(8,4.200)--(2,0.800)--cycle;
\draw[chordnew,line width=2.2pt] (1,0.233)--(9,4.767);
\draw[chordold,line width=2.2pt] (2,2.8)--(8,4.8);
\fill[chordold] (2,2.8) circle (2.8pt); \fill[chordold] (8,4.8) circle (2.8pt);
\fill[chordnew] (1,0.233) circle (2.8pt); \fill[chordnew] (9,4.767) circle (2.8pt);
\draw[-{Stealth[length=6pt]},very thick] (1.55,2.800)--(1.55,0.840);
\node[left,font=\footnotesize,align=right] at (1.4,1.800) {drop};
\end{scope}
\begin{scope}[shift={(6.2,-0.9)}]
\draw[chordold,line width=2.2pt] (0,0)--(1.2,0); \node[right] at (1.3,0) {old chord};
\draw[chordnew,line width=2.2pt] (6,0)--(7.2,0); \node[right] at (7.3,0) {new chord};
\end{scope}
\end{tikzpicture}
\caption{The new chord (orange) has a wider span than the old one (blue) and
lies below it. Whether the slope goes down or up, the change of slope comes
with a drop.}
\label{fig:hinge}
\end{figure}

We now describe the high-level idea of how we bound the total movement of
the slopes. Recall that the bit we are tracking is determined by the slope
of a chord of the final mass curve spanning the observed interval.
The slopes themselves can move in either
direction, but since the chords only move downwards, every change of slope can
be charged to a drop of the chord. Indeed, as \cref{fig:hinge} shows, whether
the slope goes down or up, the chord has to drop by an amount that grows with
the length of its span. Thus it suffices to bound how far the chords drop.

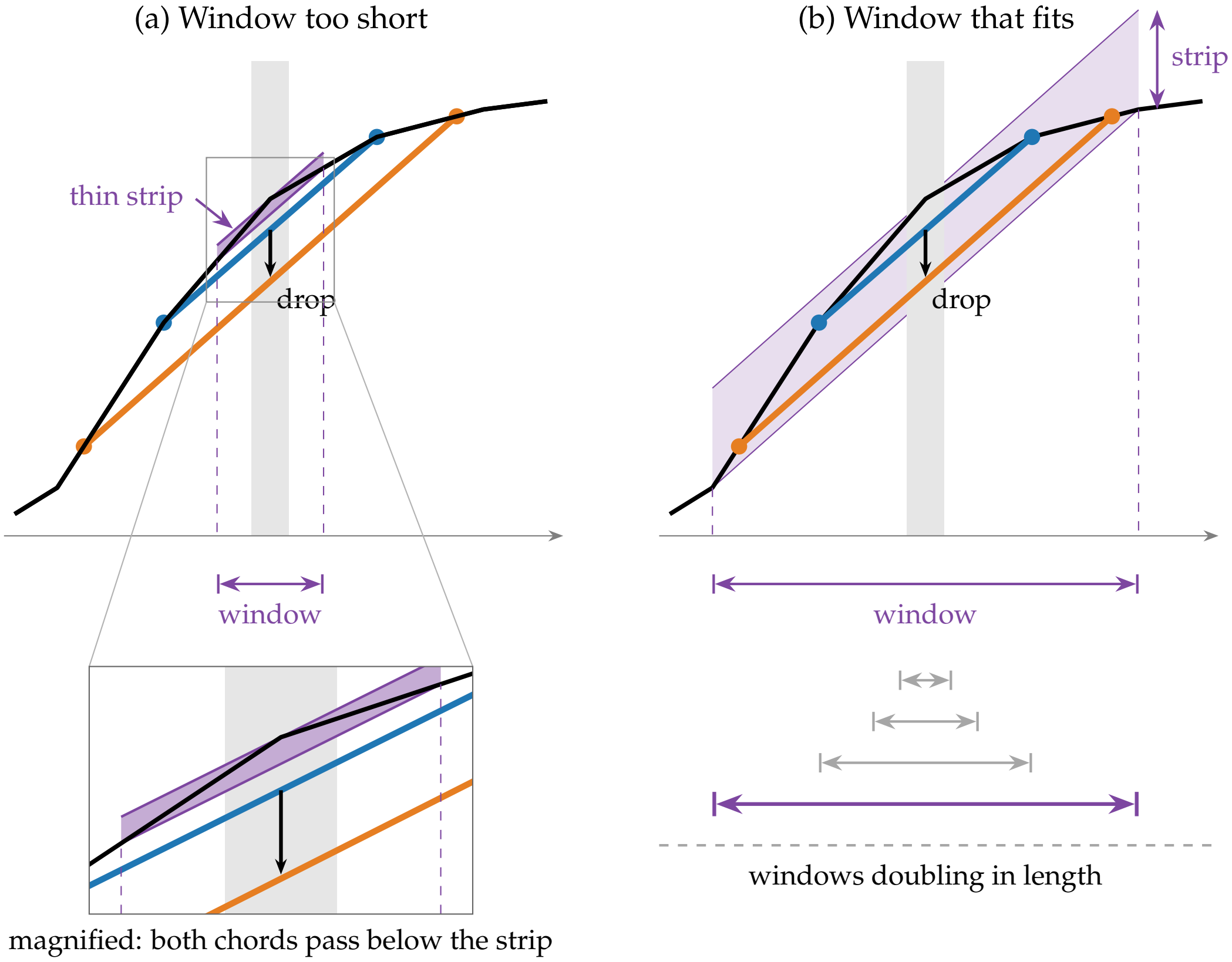
\begin{figure}[ht]
\centering
\begin{tikzpicture}[x=0.6cm,y=1.55cm,font=\small,>=Stealth]
\begin{scope}
\node at (8.2,3.75) {(a) Window too short};
\fill[black!10] (7.65,0) rectangle (8.35,3.45);
\draw[->,black!50] (3.0,0)--(13.5,0);
\draw[line width=1.4pt,line join=round] (3.200,0.158)--(4.000,0.350)--(6.000,1.550)--(8.000,2.450)--(10.000,2.900)--(12.000,3.100)--(13.200,3.160);
\draw[chordold,line width=2pt] (6,1.550)--(10,2.900);
\draw[chordnew,line width=2pt] (4.5,0.650)--(11.5,3.050);
\fill[chordold] (6,1.550) circle (2.6pt); \fill[chordold] (10,2.900) circle (2.6pt);
\fill[chordnew] (4.5,0.650) circle (2.6pt); \fill[chordnew] (11.5,3.050) circle (2.6pt);
\draw[-{Stealth[length=5pt]},very thick] (8.0,2.225)--(8.0,1.880);
\node[below right,font=\footnotesize,inner sep=1pt] at (8.05,1.830) {drop};
\fill[stripcol!45] (7,2.000)--(9,2.675)--(9,2.787)--(7,2.112)--cycle;
\draw[stripcol,thick] (7,2.000)--(9,2.675) (7,2.112)--(9,2.787);
\draw[line width=1.4pt,line join=round] (3.200,0.158)--(4.000,0.350)--(6.000,1.550)--(8.000,2.450)--(10.000,2.900)--(12.000,3.100)--(13.200,3.160);
\draw[stripcol,dashed,thin] (7,2.000)--(7,0) (9,2.675)--(9,0);
\draw[|<->|,stripcol,thick] (7,-0.35)--(9,-0.35);
\node[stripcol,below,font=\footnotesize] at (8.0,-0.39999999999999997) {window};
\node[stripcol,font=\footnotesize,align=right,left] at (6.6,2.450) {thin strip};
\draw[stripcol,->,thick] (6.6,2.450)--(7.3,2.234);
\draw[black!45,thin] (6.8,1.700) rectangle (9.2,2.750);
\draw[black!30,thin] (6.8,1.700)--(4.6,-0.95) (9.2,1.700)--(11.8,-0.95);
\fill[white] (4.6,-2.75) rectangle (11.8,-0.95);
\begin{scope}
\clip (4.6,-2.75) rectangle (11.8,-0.95);
\fill[black!10] (7.150,-2.75) rectangle (9.250,-0.95);
\fill[stripcol!45] (5.200,-2.236)--(11.200,-1.079)--(11.200,-0.886)--(5.200,-2.043)--cycle;
\draw[stripcol,thick] (5.200,-2.236)--(11.200,-1.079);
\draw[stripcol,thick] (5.200,-2.043)--(11.200,-0.886);
\draw[line width=1.4pt,line join=round] (2.200,-3.007)--(8.200,-1.464)--(14.200,-0.693);
\draw[chordold,line width=2pt] (2.200,-3.007)--(14.200,-0.693);
\draw[chordnew,line width=2pt] (-2.300,-4.550)--(18.700,-0.436);
\draw[-{Stealth[length=5pt]},very thick] (8.200,-1.850)--(8.200,-2.463);
\draw[stripcol,dashed,thin] (5.200,-2.75)--(5.200,-2.236) (11.200,-2.75)--(11.200,-1.079);
\end{scope}
\draw[black!60] (4.6,-2.75) rectangle (11.8,-0.95);
\node[font=\footnotesize,below] at (8.2,-2.77) {magnified: both chords pass below the strip};
\end{scope}
\begin{scope}[shift={(12.3,0)}]
\fill[stripcol!18] (4,0.350)--(12,3.100)--(12,3.824)--(4,1.074)--cycle;
\draw[stripcol,thin] (4,0.350)--(12,3.100) (4,1.074)--(12,3.824);
\node at (8.2,3.75) {(b) Window that fits};
\fill[black!10] (7.65,0) rectangle (8.35,3.45);
\draw[->,black!50] (3.0,0)--(13.5,0);
\draw[line width=1.4pt,line join=round] (3.200,0.158)--(4.000,0.350)--(6.000,1.550)--(8.000,2.450)--(10.000,2.900)--(12.000,3.100)--(13.200,3.160);
\draw[chordold,line width=2pt] (6,1.550)--(10,2.900);
\draw[chordnew,line width=2pt] (4.5,0.650)--(11.5,3.050);
\fill[chordold] (6,1.550) circle (2.6pt); \fill[chordold] (10,2.900) circle (2.6pt);
\fill[chordnew] (4.5,0.650) circle (2.6pt); \fill[chordnew] (11.5,3.050) circle (2.6pt);
\draw[-{Stealth[length=5pt]},very thick] (8.0,2.225)--(8.0,1.880);
\node[below right,font=\footnotesize,inner sep=1pt] at (8.05,1.830) {drop};
\draw[stripcol,dashed,thin] (4,0.350)--(4,0) (12,3.100)--(12,0);
\draw[<->,stripcol,thick] (12.35,3.100)--(12.35,3.824);
\node[stripcol,right,font=\footnotesize] at (12.4,3.462) {strip};
\draw[|<->|,stripcol,thick] (4,-0.35)--(12,-0.35);
\node[stripcol,below,font=\footnotesize] at (8.0,-0.39999999999999997) {window};
\draw[|<->|,black!35,thick] (7.5,-1.05)--(8.5,-1.05);
\draw[|<->|,black!35,thick] (7,-1.35)--(9,-1.35);
\draw[|<->|,black!35,thick] (6,-1.65)--(10,-1.65);
\draw[|<->|,stripcol,very thick] (4,-1.95)--(12,-1.95);
\draw[black!35,thick,dashed] (3.0,-2.25)--(13.4,-2.25);
\node[below,font=\footnotesize] at (8,-2.3) {windows doubling in length};
\end{scope}
\end{tikzpicture}
\caption{Two successive chords (blue, then orange) and their drop over the
interval that is being tracked. (a) A window that is too short gives a thin strip that misses
the drop. (b) A window of about the length of the spans gives a strip that
contains both chords and captures the drop. Below, the windows doubling in
length from one scale to the next.}
\label{fig:scales}
\end{figure}

To bound these drops, we enclose the final mass curve over a horizontal window around the
interval that is being tracked in a strip between two parallel lines. The chords whose spans
lie in this window stay inside the strip. Hence their total drop is at most
the vertical width of the strip. How well this measures the drop, however,
depends on the length of the window. If the window is much longer than the spans, the strip has to enclose the
curve also far away from the interval that is being tracked, where the chords never reach.
A bend of the curve there can make the strip too wide, leading to a bound on the drop that
is a large overestimate.
On the other hand, if the
window is shorter than the spans, then it can entirely miss the drop (\cref{fig:scales}(a)).
Thus a window that roughly fits the spans of the chords is required to get an accurate estimate of the drop (\cref{fig:scales}(b)).

The difficulty is that the span of each chord depends on the ordering and widens
over time, so no single window suits all the chords. We therefore enlarge the window in stages,
doubling its length from one scale to the next, and measure each chord against
the window whose length matches its span. Importantly, these windows and their
strips depend only on the final mass curve, and not on the ordering.

With this picture in mind, we now set up some notation and prove a preparatory
fact about these chords.

\paragraph{Setup and a preparatory fact.}
Fix \(x\in\R\) and a dyadic length \(B=2^{k}\) with \(k\in\Z\). We refer to the interval \([x-B,\,x+B]\) as a \emph{window} and denote it by \(W_B(x)\). When \(x\) and \(B\) are clear from the context, we simply write \(W\) instead of  \(W_B(x)\).

\begin{figure}[H]
\centering
\begin{tikzpicture}[x=0.6cm,y=0.45cm,font=\small]
\draw[->,gray] (-0.2,0)--(9.6,0);
\draw[->,gray] (0,-0.2)--(0,5.4);
\fill[black!8] (2.5,0) rectangle (6.5,4.6);
\draw[densely dotted] (2.5,0)--(2.5,4.6);
\draw[densely dotted] (4.5,0)--(4.5,4.6);
\draw[densely dotted] (6.5,0)--(6.5,4.6);
\node[below,text height=1.5ex,text depth=0.4ex] at (2.5,0) {$x-B$};
\node[below,text height=1.5ex,text depth=0.4ex] at (4.5,0) {$x$};
\node[below,text height=1.5ex,text depth=0.4ex] at (6.5,0) {$x+B$};
\draw[<->] (2.5,4.2)--(4.5,4.2);
\draw[<->] (4.5,4.2)--(6.5,4.2);
\node[above] at (3.5,4.2) {$B$};
\node[above] at (5.5,4.2) {$B$};
\node[above] at (4.5,4.75) {$W$};
\draw[line width=1.2pt] (0,0)--(1,1)--(2,1)--(3,2)--(4,3)--(5,3)--(6,3)
  --(7,3)--(8,3)--(9,4);
\node[below right] at (8.0,3.0) {$m_g$};
\draw[dashed,thick] (2.5,1.5)--(6.5,3.0);
\fill (2.5,1.5) circle (2pt);
\fill (6.5,3.0) circle (2pt);
\node[below right] at (4.6,2.2) {$\chi_W$};
\end{tikzpicture}
\caption{A window \(W=[x-B,x+B]\) and its window chord \(\chi_W\), the chord of
\(m_g\) over \(W\); its slope is the gradient \(\langle\tilde g\rangle_W\).}
\label{fig:window}
\end{figure}
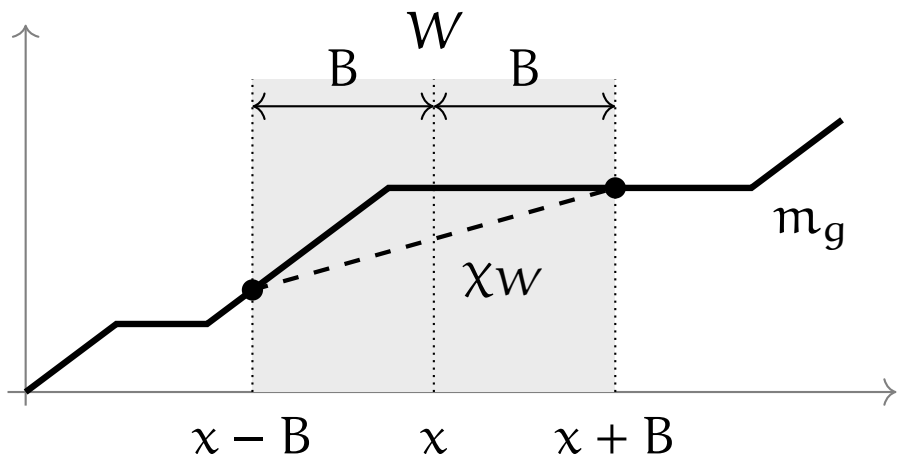

The \emph{window chord} \(\chi_W\) (see \cref{fig:window}) is the chord of \(m_g\) over \(W\), that is,
\[
\chi_W(y)=m_g(x-B)+\langle\tilde g\rangle_{W}\cdot (y-x+B).
\]
We define the \emph{tilted mass curve} \(\widehat{m_g}=m_g-\chi_W\), that is, the mass
curve with its window chord subtracted. Clearly \(\widehat{m_g}\) depends on the
window \(W\), but we keep this dependence implicit. The next quantity, which we call
the \emph{normalized deviation} of \(m_g\), will be used to measure how far a chord can
drop.

\begin{figure}[!htbp]
\centering
\begin{tikzpicture}[x=0.9cm,y=0.8cm,font=\small]
\fill[black!7] (0,-0.25)--(8,3.75)--(8,4.75)--(0,0.75)--cycle;
\draw[black!45] (0,-0.25)--(8,3.75);
\draw[black!45] (0,0.75)--(8,4.75);
\draw[dashed,black!60] (0,0)--(8,4);
\draw[black!55,line width=2pt] (0.5,0)--(5.5,3);
\draw[line width=1.2pt] (0,0)--(0.5,0)--(2.5,2)--(3.5,2)--(4.5,3)--(6.5,3)
  --(7.5,4)--(8,4);
\draw[<->,thick] (8.25,3.75)--(8.25,4.75);
\node[right] at (8.3,4.25) {$B\cdot\Delta_{B,x}$};
\node[left,black!60] at (-0.1,0.0) {window chord};
\node[left,black!60] at (-0.1,0.95) {strip};
\node[black!70] at (3.6,0.9) {a chord};
\draw[black!50] (0,-1.0)--(8,-1.0);
\foreach \u/\l in {0/x-B,4/x,8/x+B}{
  \draw[black!50] (\u,-1.1)--(\u,-0.9);
  \node[below] at (\u,-1.1) {$\l$};}
\end{tikzpicture}
\caption{The normalized deviation \(\Delta_{B,x}\).}
\label{fig:discrepancy}
\end{figure}
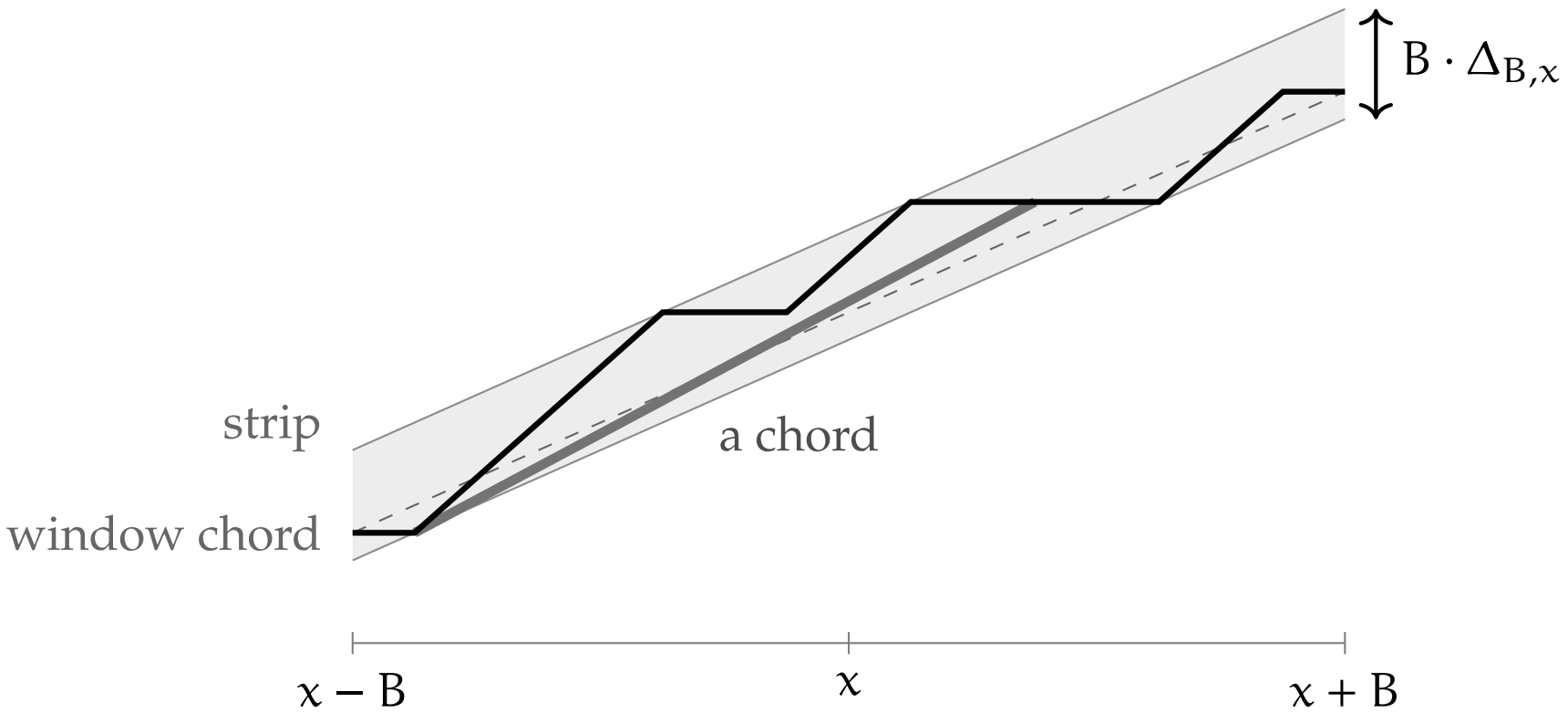

The normalized deviation of \(m_g\) with respect to the chord over the window \(W=W_B(x)\) is the
quantity \(\Delta_{B,x}\) given by
\[
\Delta_{B,x}=\frac{1}{B}\Bigl(\max_{W}\widehat{m_g}-\min_{W}\widehat{m_g}\Bigr).
\]
Equivalently, \(B\cdot \,\Delta_{B,x}\) is the vertical width of the narrowest strip parallel
to \(\chi_W\) that contains the graph of \(m_g\) over \(W\); see \cref{fig:discrepancy}.
\Needspace{9\baselineskip}

The following simple fact says that every chord of \(m_g\) over a subinterval of the window, after subtracting the window chord, stays inside this strip.
\begin{fact}\label{fact:chord-in-strip}
	Fix \(x\) and a dyadic \(B\), and let \(W=W_B(x)\). If \(\Lambda\) is the chord of
	\(m_g\) over \([c,d]\subseteq W\), then
	\[
	\Lambda(y)-\chi_W(y)\in\Bigl[\min_{W}\widehat{m_g},\ \max_{W}\widehat{m_g}\Bigr]
	\qquad\text{for every }y\in[c,d].
	\]
\end{fact}
\begin{proof}
	The function \(\Lambda-\chi_W\) is affine, and at \(c\) and \(d\) it equals
	\(\widehat{m_g}\) since \(\Lambda=m_g\) there. So on \([c,d]\) it lies between its
	two endpoint values, both of which lie in
	\(\bigl[\min_W\widehat{m_g},\max_W\widehat{m_g}\bigr]\).
\end{proof}

\Needspace{7\baselineskip}
Finally, let
\[
 T_B=\bigl\{t\in\{0,\ldots,K\}:\ B/2\le|J_t|<B\bigr\}
\]
be the set of times at which the span \(J_t\) (\cref{clm:nested-chords}) has
length in \([B/2,B)\). Note that \(T_B\) depends only on \(B\), and not on \(x\);
like \(J_t\), it also depends on the fixed interval \(I_i\) that is being tracked and on the
ordering \(\pi\).

\subsection{Measuring chord drop using dyadic scales.}

As we saw above, every chord at scale \(B\) lies inside the strip over
the window \(W_B(x)\) for any \(x\in I_i\), which limits how far they can drop.
The drop from one chord to the next can be measured at any point that lies in
both spans, but the amount that we observe depends
on the point at which we measure it. For example, two successive chords may
share an endpoint, and near this endpoint the drop is negligible. In this case,
the drop is captured near the opposite endpoint instead, but we do not know in
advance which side this will be. The key observation is that the gap between
two successive chords changes linearly along the span. So if the drop is large
at one endpoint of the earlier span, then a constant fraction of it is also visible at any
point well inside the span. We therefore measure the drop at the midpoint of the
first span at scale \(B\), which stays well inside all later spans as they
widen.

\begin{claim}\label{clm:one-scale}
Fix \(x\in I_i\) and a dyadic \(B=2^k\), and let \(t_0<t_1<\cdots<t_n\) be the times
in \(T_B\). Then
\[
 \sum_{j=1}^{n}\bigl|p_{t_j}-p_{t_{j-1}}\bigr|\le4\,\Delta_{B,x}.
\]
\end{claim}

\begin{proof}
	We first show that, at a fixed horizontal  point \(y\), the chord can go down by at most
	\(B\cdot\Delta_{B,x}\) in total. We then show that each step lowers it at \(y\) by
	at least \(\frac{B}{4}\) times the change in slope.

	Recall that, by \cref{clm:nested-chords}, at each time \(t_j\) the resting line
	\(\Lambda_{t_j}\) of the string \(\rho_{t_j}\) is the chord of \(m_g\) over the
	interval \(J_{t_j}=[c_{t_j},d_{t_j}]\supseteq[a,b]\), and its slope is \(p_{t_j}\).
	Let \(y\) be the midpoint of \(J_{t_0}\). By \cref{clm:nested-chords}(b),
	\(y\in J_{t_0}\subseteq J_{t_j}\) for every \(j\).

	Note that \(J_{t_j}\subseteq W=W_B(x)\). This is because \(|J_{t_j}|<B\) as
	\(t_j\in T_B\), and \(x\in[a,b]\subseteq J_{t_j}\); therefore every \(z\in J_{t_j}\)
	has \(|z-x|<B\). Since \(\Lambda_{t_j}\) is the chord of \(m_g\) over
	\(J_{t_j}\) and \(y\in J_{t_j}\), \cref{fact:chord-in-strip} gives (see \cref{fig:strip-chord} for an illustration)
	\[
		\Lambda_{t_j}(y)-\chi_W(y)\in\Bigl[\min_{W}\widehat{m_g},\ \max_{W}\widehat{m_g}\Bigr]
		\qquad\text{for every }j.
	\]
This leads to the following bound:
\begin{equation}\label{eq:total-drop}
	\Lambda_{t_0}(y)-\Lambda_{t_n}(y)
	=\bigl(\Lambda_{t_0}(y)-\chi_W(y)\bigr)-\bigl(\Lambda_{t_n}(y)-\chi_W(y)\bigr)
	\le\max_{W}\widehat{m_g}-\min_{W}\widehat{m_g}=B\cdot\Delta_{B,x}.
\end{equation}

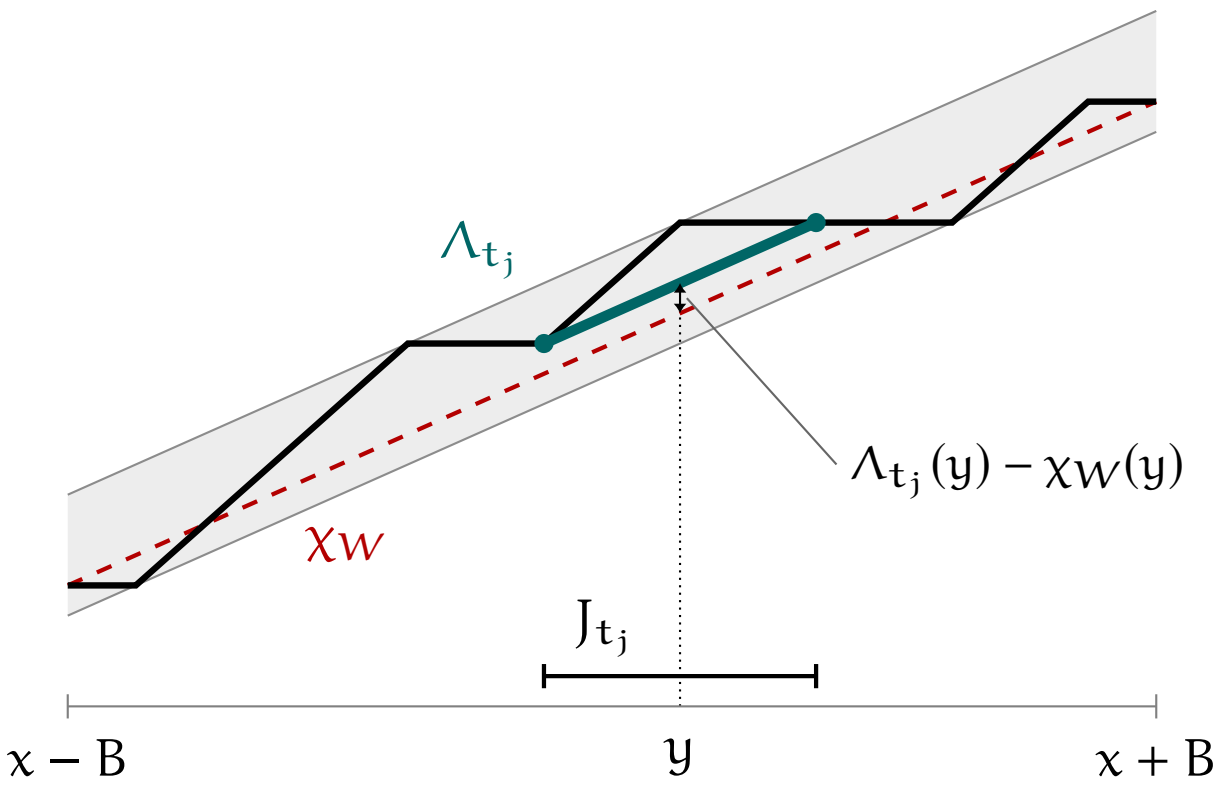
\begin{figure}[!htbp]
\centering
\begin{tikzpicture}[x=0.9cm,y=0.8cm,font=\small]
\fill[black!7] (0,-0.25)--(8,3.75)--(8,4.75)--(0,0.75)--cycle;
\draw[black!45] (0,-0.25)--(8,3.75);
\draw[black!45] (0,0.75)--(8,4.75);
\draw[dashed,thick,red!70!black] (0,0)--(8,4);
\node[below right,red!70!black] at (1.6,0.65) {$\chi_W$};
\draw[line width=1.2pt] (0,0)--(0.5,0)--(2.5,2)--(3.5,2)--(4.5,3)--(6.5,3)
  --(7.5,4)--(8,4);
\draw[teal!80!black,line width=2pt] (3.5,2)--(5.5,3);
\fill[teal!80!black] (3.5,2) circle (1.8pt);
\fill[teal!80!black] (5.5,3) circle (1.8pt);
\node[above left,teal!80!black] at (3.5,2.38) {$\Lambda_{t_j}$};
\draw[densely dotted] (4.5,-1.0)--(4.5,2.25);
\draw[{Latex[length=1.8pt,width=2.5pt]}-{Latex[length=1.8pt,width=2.5pt]}]
  (4.5,2.25)--(4.5,2.5);
\draw[black!60] (4.55,2.375)--(5.65,1.0);
\node[right] at (5.6,0.95) {\footnotesize$\Lambda_{t_j}(y)-\chi_W(y)$};
\draw[black!50] (0,-1.0)--(8,-1.0);
\foreach \u/\l in {0/x-B,8/x+B}{
  \draw[black!50] (\u,-1.1)--(\u,-0.9);
  \node[below] at (\u,-1.1) {$\l$};}
\node[below] at (4.5,-1.1) {$y$};
\draw[thick] (3.5,-0.75)--(5.5,-0.75);
\draw[thick] (3.5,-0.85)--(3.5,-0.65);
\draw[thick] (5.5,-0.85)--(5.5,-0.65);
\node[above] at (3.95,-0.75) {$J_{t_j}$};
\end{tikzpicture}
\caption{The difference \(\Lambda_{t_j}-\chi_W\), with the chord \(\Lambda_{t_j}\) (teal
solid line), the window chord \(\chi_W\) (red dashed line), and \(m_g\) (black solid line).}
\label{fig:strip-chord}
\end{figure}

	To turn \eqref{eq:total-drop} into a bound on the variation of the slopes,
	we now show how far the chord must drop at \(y\) for a given change in slope.
	Since \(y\) is the midpoint of \(J_{t_0}\subseteq J_{t_j}\), it is at distance at least
	\(\frac12|J_{t_0}|\ge\frac{B}{4}\) from both ends of every \(J_{t_j}\). Let us fix
	\(j\ge1\) and write \(t=t_{j-1}\) and \(u=t_j\). The function
	\(\eta=\Lambda_t-\Lambda_u\) is affine with slope \(p_t-p_u\), and it is nonnegative
	at both ends of \(J_t\) by \cref{clm:nested-chords}(a). Let \(\xi\) be the end of
	\(J_t\) from which \(\eta\) increases towards \(y\). Combining these observations we get,
	\begin{equation}\label{eq:descent}
	 \eta(y)=\eta(\xi)+|p_u-p_t|\cdot|y-\xi|\ \ge\ \frac{B}{4}\,|p_u-p_t|,
	\end{equation}
	since \(\eta(\xi)\ge0\) and \(|y-\xi|\ge\frac{B}{4}\); see \cref{fig:descent}.
\begin{figure}[!htbp]
\centering
\begin{tikzpicture}[x=0.9cm,y=0.9cm,font=\small]
\draw[black!50] (0,0)--(8,0);
\draw[densely dashed,black!40] (0.3,0)--(0.3,1.4);
\draw[densely dashed,black!40] (7.3,0)--(7.3,0.73);
\node[below] at (0.3,0) {$\xi=c_t$};
\node[below] at (7.3,0) {$d_t$};
\draw[thick] (0.3,1.9)--(7.6,2.5) node[right] {$\Lambda_t$};
\draw[thick,dashed] (0.3,1.4)--(7.6,0.7) node[right] {$\Lambda_u$};
\draw[densely dotted] (4.4,0)--(4.4,1.0);
\node[below] at (4.4,0) {$y$};
\draw[<->] (4.4,1.01)--(4.4,2.23);
\node[right] at (4.45,1.62) {$\eta(y)\ge\frac{B}{4}\,|p_u-p_t|$};
\draw[<->] (0.3,1.41)--(0.3,1.89);
\node[left] at (0.25,1.65) {$\eta(\xi)\ge0$};
\draw[<->] (0.3,0.6)--(4.4,0.6);
\node[below] at (2.35,0.6) {$|y-\xi|\ge\frac{B}{4}$};
\end{tikzpicture}
\caption{Descent of the chord at a point \(y\) far from both ends of \(J_t\).}
\label{fig:descent}
\end{figure}
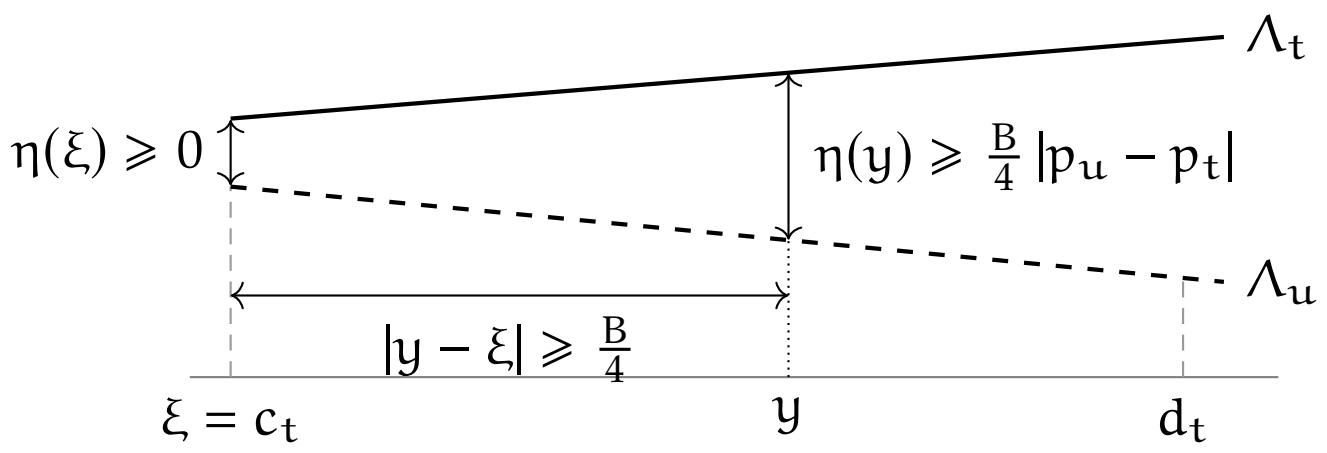

	Combining the two, we obtain
	\begin{align*}
	 \frac{B}{4}\sum_{j=1}^{n}\bigl|p_{t_j}-p_{t_{j-1}}\bigr|
	 &\le\sum_{j=1}^{n}\bigl(\Lambda_{t_{j-1}}(y)-\Lambda_{t_j}(y)\bigr)
	 \tag*{(by \eqref{eq:descent})}\\
	 &=\Lambda_{t_0}(y)-\Lambda_{t_n}(y)
	 \tag*{(telescoping)}\\
	 &\le B\cdot\Delta_{B,x}.
	 \tag*{(by \eqref{eq:total-drop})}
	\end{align*}
	Dividing by \(B/4\) proves the claim.
\end{proof}

\Cref{clm:one-scale}, which we just proved, handles the case when all chord intervals throughout the entire timeline stay within a single dyadic scale. However, we cannot guarantee this, and thus we need to account for the drops when the chord intervals grow out of one dyadic scale into a larger one.  Before we do this, we prove the following useful fact that bounds the difference between the gradient of \(m_g\) over a subinterval of a window and the gradient of the window chord.

\begin{fact}\label{fact:gradient-window}
	Fix \(x\) and a dyadic \(B\), and let \(W=W_B(x)\). For every \([c,d]\subseteq W\)
	with \(c<d\),
	\[
	 \bigl|\langle\tilde g\rangle_{[c,d]}-\langle\tilde g\rangle_{W}\bigr|
	 \le\frac{B\cdot\Delta_{B,x}}{d-c}.
	\]
\end{fact}
\begin{proof}The proof follows from a direct calculation.
	Let \(\Lambda\) be the chord of \(m_g\) over \([c,d]\). Then \(\Lambda-\chi_W\) is affine
	with slope \(\langle\tilde g\rangle_{[c,d]}-\langle\tilde g\rangle_{W}\). So we have
	\begin{align*}
	 \bigl|\langle\tilde g\rangle_{[c,d]}-\langle\tilde g\rangle_{W}\bigr|
	 &=\frac{\bigl|(\Lambda-\chi_W)(d)-(\Lambda-\chi_W)(c)\bigr|}{d-c}
	 \tag*{(\(\Lambda-\chi_W\) is affine)}\\
	 &\le\frac{\max_W\widehat{m_g}-\min_W\widehat{m_g}}{d-c}
	 \tag*{(\cref{fact:chord-in-strip} at \(c\) and \(d\))}\\
	 &=\frac{B\cdot\Delta_{B,x}}{d-c}.
	 \tag*{(defn.\ of \(\Delta_{B,x}\))}
	\end{align*}
\end{proof}

Now we will account for the case when chord intervals move from one dyadic scale to another. The key idea is to bound the slope change across such a step by passing through
the sequence of windows at all intermediate dyadic scales. We compare the gradients
of consecutive windows in this sequence and combine the comparisons using the
triangle inequality.

\begin{claim}[Crossing dyadic scale]\label{clm:crossing-step}
	Fix \(x\in I_i\). If \(t-1\in T_B\) and \(t\in T_{B'}\) for dyadic \(B<B'\), then
	\[
	 \bigl|p_t-p_{t-1}\bigr|\le2\,\Delta_{B,x}
	 +\sum_{\substack{B''\text{ dyadic}\\ B<B''\le B'}}\Delta_{B'',x}
	 +2\,\Delta_{B',x}.
	\]
\end{claim}

\begin{proof}
	By \cref{clm:nested-chords}, \(p_{t-1}=\langle\tilde g\rangle_{J_{t-1}}\) and
	\(p_t=\langle\tilde g\rangle_{J_t}\). Since \(J_{t-1}\) contains \(x\) and has length
	in \([B/2,B)\), it lies in \(W_B(x)\). Similarly, \(J_t\subseteq W_{B'}(x)\) and
	\(|J_t|\ge B'/2\). So we have
	\begin{align}
	 \bigl|p_{t-1}-\langle\tilde g\rangle_{W_B(x)}\bigr|
	 &\le\frac{B\cdot\Delta_{B,x}}{|J_{t-1}|}
	 &&\text{(by \cref{fact:gradient-window})}\notag\\
	 &\le2\,\Delta_{B,x},
	 &&\text{(since \(|J_{t-1}|\ge B/2\))}\label{eq:crossing-left}
	\end{align}
	and in the same way,
	\begin{equation}\label{eq:crossing-right}
	 \bigl|p_t-\langle\tilde g\rangle_{W_{B'}(x)}\bigr|\le2\,\Delta_{B',x}.
	\end{equation}
	The windows are defined even at scales that the chord intervals skip,
	so we can compare the gradients of \(W_B(x)\) and \(W_{B'}(x)\) one
	scale at a time. For each dyadic \(B''\) with \(B\le B''<B'\), the
	window \(W_{B''}(x)\) lies inside \(W_{2B''}(x)\) and has half its
	length. Applying \cref{fact:gradient-window} to these two windows gives
	\begin{align*}
	 \bigl|\langle\tilde g\rangle_{W_{B''}(x)}-\langle\tilde g\rangle_{W_{2B''}(x)}\bigr|
	 &\le\frac{2B''\cdot\Delta_{2B'',x}}{2B''}
	 \tag*{(by \cref{fact:gradient-window} in \(W_{2B''}(x)\))}\\
	 &=\Delta_{2B'',x}.
	\end{align*}
	Summing over \(B''=B,2B,\ldots,B'/2\) and using the triangle inequality, we get
	\begin{equation}\label{eq:crossing-walk}
	 \bigl|\langle\tilde g\rangle_{W_B(x)}-\langle\tilde g\rangle_{W_{B'}(x)}\bigr|
	 \le\sum_{\substack{B''\text{ dyadic}\\ B<B''\le B'}}\Delta_{B'',x}.
	\end{equation}
	Finally, the triangle inequality gives
	\begin{align*}
	 \bigl|p_t-p_{t-1}\bigr|
	 &\le\bigl|p_{t-1}-\langle\tilde g\rangle_{W_B(x)}\bigr|
	 +\bigl|\langle\tilde g\rangle_{W_B(x)}-\langle\tilde g\rangle_{W_{B'}(x)}\bigr|
	 +\bigl|\langle\tilde g\rangle_{W_{B'}(x)}-p_t\bigr|\\
	 &\le2\,\Delta_{B,x}+\sum_{\substack{B''\text{ dyadic}\\ B<B''\le B'}}\Delta_{B'',x}
	 +2\,\Delta_{B',x}.
	 \tag*{(by \eqref{eq:crossing-left}, \eqref{eq:crossing-walk}, \eqref{eq:crossing-right})}
	\end{align*}
\end{proof}

\subsection{Bounding bit flips using \textit{deviations}.}
Now we combine the results so far to bound the expected number of bit flips at a
single interval in terms of the normalized deviations \(\Delta_{B,x}\) at all
relevant dyadic scales. We will need another technical fact about windows for this.

\begin{fact}\label{fact:deviation-size}
	Fix \(x\) and a dyadic \(B\), and let \(W=W_B(x)\). Then:
	\begin{enumerate}[label=(\roman*)]
	 \item \(|\widehat{m_g}|\le\min\{2B,G\}\) on \(W\);
	 \item \(\Delta_{B,x}\le\min\{2,\,G/B\}\).
	\end{enumerate}
\end{fact}
\begin{proof}
	Let \(G_W=m_g(x+B)-m_g(x-B)\) be the mass of the target in \(W\). For any
	\(y_1\le y_2\) in \(W\), both \(m_g(y_2)-m_g(y_1)\) and
	\(\langle\tilde g\rangle_W\,(y_2-y_1)\) lie in \([0,G_W]\), so
	\[
	 \bigl|\widehat{m_g}(y_2)-\widehat{m_g}(y_1)\bigr|
	 =\bigl|\bigl(m_g(y_2)-m_g(y_1)\bigr)-\langle\tilde g\rangle_W\,(y_2-y_1)\bigr|
	 \le G_W\le\min\{2B,G\},
	\]
	where the last inequality holds because \(W\) has length \(2B\), \(g\le1\), and the
	total mass of the target is \(G\).
	 Taking \(y_1=x-B\), where \(\widehat{m_g}=0\),
	gives \(|\widehat{m_g}|\le\min\{2B,G\}\) on \(W\).

	 Taking \(y_1,y_2\) to be a
	minimizer and a maximizer of \(\widehat{m_g}\) on \(W\), in either order, gives
	\[
	 B\cdot\Delta_{B,x}=\max_W\widehat{m_g}-\min_W\widehat{m_g}
	 =\bigl|\widehat{m_g}(y_2)-\widehat{m_g}(y_1)\bigr|\le\min\{2B,G\}.
	\]
\end{proof}

\begin{claim}\label{clm:one-interval}
	If \(G>0\), then for every \(i\in[M]\) and every \(x\in I_i\),
	\[
	 V_g(i)\le37+18\sum_{\substack{B\text{ dyadic}\\ w_i<B\le G}}\Delta_{B,x}.
	\]
\end{claim}

\begin{proof}
	Fix \(i\), \(x\in I_i\), and an ordering \(\pi\). Let \(B_1<\cdots<B_q\) be the dyadic
	scales \(B\) with \(T_B\ne\emptyset\). Since the chord intervals \(J_t\) only grow
	(\cref{clm:nested-chords}(b)), every step \(t-1\to t\) either lies inside some block
	\(T_{B_j}\), or is the crossing step from \(T_{B_j}\) to \(T_{B_{j+1}}\).
	\Cref{clm:one-scale} bounds the change of slope inside \(T_{B_j}\) by
	\(4\,\Delta_{B_j,x}\), and \cref{clm:crossing-step} bounds the crossing step from
	\(T_{B_j}\) to \(T_{B_{j+1}}\). Moreover, every \(J_t\) contains \(I_i\) and lies in
	\(D\), so \(w_i\le|J_t|\le|D|\), and hence every scale that occurs satisfies
	\(w_i<B\le2|D|\). For \(j<q\), let \(s_j=\min T_{B_{j+1}}\) be the crossing step from
	\(T_{B_j}\) to \(T_{B_{j+1}}\). Adding these bounds, we get
	\begin{align}
	 \sum_{t=1}^{K}\bigl|p_t-p_{t-1}\bigr|
	 &=\sum_{j=1}^{q}\ \sum_{\substack{t\ge1\\ t-1,\,t\in T_{B_j}}}\bigl|p_t-p_{t-1}\bigr|
	 +\sum_{j=1}^{q-1}\bigl|p_{s_j}-p_{s_j-1}\bigr|\notag\\
	 &\le\sum_{j=1}^{q}4\,\Delta_{B_j,x}
	 +\sum_{j=1}^{q-1}\Bigl(2\,\Delta_{B_j,x}
	 +\sum_{\substack{B''\text{ dyadic}\\ B_j<B''\le B_{j+1}}}\Delta_{B'',x}
	 +2\,\Delta_{B_{j+1},x}\Bigr)\notag\\
	 &\le9\sum_{\substack{B\text{ dyadic}\\ w_i<B\le2|D|}}\Delta_{B,x}.
	 \label{eq:total-slope}
	\end{align}
	The first sum on the second line comes from \cref{clm:one-scale}, and the second
	from \cref{clm:crossing-step}.
	Here each dyadic \(B\) is charged at most \(9\) times \(\Delta_{B,x}\). A scale \(B_j\)
	is charged \(4\) times in its own block (\cref{clm:one-scale}), \(2\) times in each
	of the two crossing steps next to it, and once more in the middle sum of the
	crossing step into it (\cref{clm:crossing-step}), for a total of
	\(4+2+2+1=9\). A scale strictly between \(B_j\) and \(B_{j+1}\) is charged once.

	Now we apply \cref{cor:flips-to-slopes}. The scales above \(G\) are inexpensive, since
	\(\Delta_{B,x}\le G/B\) by \cref{fact:deviation-size}(ii). Therefore,
	\begin{align*}
	 \Ex{\alpha}{\Flips_\pi(\alpha)}
	 &\le1+2\sum_{t=1}^{K}\bigl|p_t-p_{t-1}\bigr|
	 \tag*{(by \cref{cor:flips-to-slopes})}\\
	 &\le1+18\sum_{\substack{B\text{ dyadic}\\ w_i<B\le2|D|}}\Delta_{B,x}
	 \tag*{(by \eqref{eq:total-slope})}\\
	 &\le1+18\sum_{\substack{B\text{ dyadic}\\ w_i<B\le G}}\Delta_{B,x}
	 +18\sum_{\substack{B\text{ dyadic}\\ B>G}}\frac{G}{B}
	 \tag*{(by \cref{fact:deviation-size}(ii))}\\
	 &\le37+18\sum_{\substack{B\text{ dyadic}\\ w_i<B\le G}}\Delta_{B,x}.
	 \tag*{(\(\textstyle\sum_{B>G}G/B<2\))}
	\end{align*}
	The right-hand side does not depend on \(\pi\), so it also bounds \(V_g(i)\).
\end{proof}

\subsection{Analytical claims.}
To summarize our progress so far, we have bounded
\(V_g(i)=\max_{\pi}\,\Ex{\alpha}{\Flips_{\pi,i}(\alpha)}\) in terms of
the normalized deviations of the mass curve \(m_g\) from its window
chords at different dyadic scales. Geometrically, \(B\Delta_{B,x}\) is
the vertical width of the narrowest strip parallel to the window chord
that contains the graph of \(m_g\) over \(W_B(x)\).

We now use two results from analysis to bound the weighted sum
\(\sum_{i=1}^M w_i V_g(i)\). If we applied \cref{clm:one-interval} to
every interval, the constant term alone would contribute \(37|D|\),
which can be arbitrarily large compared with \(G\). We therefore first
show that the intervals on which \(V_g(i)\) is nonzero have total
length at most \(4G\). To control the sum of deviations, we then show
that summing their squares over all dyadic scales and integrating over
\(x\) gives \(O(G)\). Combining these two estimates by Cauchy--Schwarz
will give us the factor \(O(\sqrt{\log_2 M})\) in \cref{lem:static-variation}.

\paragraph{Measure theoretic tools.}
For an integrable function \(\psi\ge0\) on \(\R\), the \emph{left maximal function} of \(\psi\) is
\[
M^-\psi(x)=\sup_{c<x}\frac{1}{x-c}\int_c^x\psi .
\]
We use the following form of Riesz's rising sun
lemma~\cite{Riesz32}, as stated in~\cite[Lemma~1]{GMS97}
(see also~\cite[\S1.6]{Tao11}).
\begin{theorem}[Rising sun lemma]\label{thm:rising-sun}
	Let \(\psi\ge0\) be integrable on \(\R\) and let \(\lambda>0\). The set
	\(E_\lambda=\{x\in\R\colon M^-\psi(x)>\lambda\}\) is open, and
	\[
	|E_\lambda|=\frac{1}{\lambda}\int_{E_\lambda}\psi\le\frac{1}{\lambda}\int_{\R}\psi .
	\]
\end{theorem}
Using the Rising sun lemma, we obtain the following corollary:
\begin{corollary}\label{cor:rising-sun}
	The set of \(x\in\R\) such that \(\langle\tilde g\rangle_{[c,x]}>1/4\) for some
	\(c<x\) has length at most \(4G\).
\end{corollary}
\begin{proof}
	Since \(g\) is Boolean and supported on finitely many intervals, \(\tilde g\ge0\) is
	integrable on \(\R\). For every \(c<x\), by the definition of \(m_g\),
	\[
	\frac{1}{x-c}\int_c^x\tilde g=\frac{m_g(x)-m_g(c)}{x-c}=\langle\tilde g\rangle_{[c,x]}.
	\]
	So the set in question is exactly \(E_{1/4}\) in \cref{thm:rising-sun} with
	\(\psi=\tilde g\) and \(\lambda=1/4\). Moreover,
	\[
	\int_{\R}\tilde g=\sum_{i=1}^{M}w_i\,g(i)=G,
	\]
	and hence \cref{thm:rising-sun} gives \(|E_{1/4}|\le4G\).
\end{proof}

\begin{proposition}[Localization]\label{prop:localization}
	Let
	\[
	\Omega=\bigcup_{i\colon V_g(i)>0} I_i .
	\]
	Then \(|\Omega|\le 4G\).
\end{proposition}

\begin{proof}
	By \cref{cor:rising-sun}, it suffices to show that every \(x\in\Omega\) has some
	\(c<x\) with \(\langle\tilde g\rangle_{[c,x]}>1/4\). Fix such an \(x\), and let
	\(I_i=(a,b)\) be the interval containing it, so that \(V_g(i)>0\). Since
	\(V_g(i)=\max_{\pi}\,\Ex{\alpha}{\Flips_{\pi,i}(\alpha)}\), there is an ordering \(\pi\)
	with \(\Ex{\alpha}{\Flips_\pi(\alpha)}>0\). By \cref{cor:flips-to-slopes}, some time
	\(t\) of its process has \(p_t>1/4\). By \cref{clm:nested-chords},
	\(x\in[a,b]\subseteq J_t=[c_t,d_t]\), so \(c_t\le a<x\), and the chord \(\Lambda_t\)
	of \(m_g\) over \(J_t\) has slope \(p_t\) and lies below \(m_g\) on \(J_t\)
	(see \cref{fig:nested-chords}). Therefore,
	\begin{align*}
	 m_g(x)-m_g(c_t)
	 &\ge\Lambda_t(x)-\Lambda_t(c_t)
	 \tag*{(\(\Lambda_t\le m_g\) on \(J_t\) and \(\Lambda_t(c_t)=m_g(c_t)\))}\\
	 &=p_t\,(x-c_t)
	 \tag*{(\(\Lambda_t\) has slope \(p_t\))}\\
	 &>\tfrac14\,(x-c_t).
	 \tag*{(\(p_t>1/4\) and \(x>c_t\))}
	\end{align*}
	Dividing by \(x-c_t\) gives \(\langle\tilde g\rangle_{[c_t,x]}>1/4\), as required.
\end{proof}

To bound the sum of deviations in \cref{clm:one-interval}, we use a
result of Jones, Rosenblatt and Wierdl that bounds the variation in the
averages of a function over nearby intervals at the same dyadic scale.
For a function \(\psi\colon\R\to\R\) that is integrable on every bounded
interval, write
\(\langle\psi\rangle_I=\frac{1}{|I|}\int_I\psi\) for its average over \(I\).
Fix \(x\in\R\) and a dyadic scale \(B\). We compare the averages over
all intervals of length in \([B,2B)\) contained in \([x-2B,x+2B)\).
The \emph{oscillation} at \(x\) and scale \(B\) is the supremum of the
absolute difference between any two such averages. We use the corollary
to Theorem~C in~\cite[\S6]{JRW03} with \(d=1\), \(p=2\), region
\(A=[0,1]\) and dilation factor \(2\).
\begin{theorem}[Oscillation inequality]\label{thm:oscillation}
	There is an absolute constant \(C\) such that every \(\psi\in L^2(\R)\) satisfies
	\[
	\int_{\R}\ \sum_{B\text{ dyadic}}\ \sup_{I,J}\bigl|\langle\psi\rangle_I-\langle\psi\rangle_J\bigr|^2\,dx
	\le C\int_{\R}\psi^2,
	\]
	where, for each \(x\) and \(B\), the supremum is over all intervals
	\(I,J\subseteq[x-2B,\,x+2B)\) with lengths in \([B,2B)\).
\end{theorem}

Informally, the theorem says that averages of \(\tilde g\) over nearby intervals
of comparable length cannot differ substantially at many scales around many
points. For our target, the right-hand side is \(CG\), since \(\tilde g\) is
Boolean and \(\int_{\mathbb R}\tilde g^2=\int_{\mathbb R}\tilde g=G\).
To obtain a similar bound for the squared deviations, it suffices to show
that \(\Delta_{B,x}\) is at most a constant times the oscillation of these
averages at \(x\) and scale \(B\).
Since averages of \(\tilde g\) are slopes of chords of \(m_g\), the desired
comparison has a simple geometric interpretation. We want to bound the
normalized width of the strip over \(W_B(x)\) in terms of the differences
between the slopes of chords whose spans have lengths between \(B\) and \(2B\).

\begin{proposition}[A square estimate]\label{prop:square}
	\[
	\int_{\R}\ \sum_{B\text{ dyadic}}\Delta_{B,x}^2\,dx=O(G).
	\]
\end{proposition}
\begin{proof}
	Since \(\tilde g\) is bounded and supported on finitely many intervals,
	\(\tilde g\in L^2(\R)\). Fix \(x\) and a dyadic \(B\), let \(W=W_B(x)\), and let
	\(\sigma_{B,x}\) be the supremum in \cref{thm:oscillation} for \(\psi=\tilde g\), that is,
	\[
	 \sigma_{B,x}=\sup_{I,J}\bigl|\langle\tilde g\rangle_I-\langle\tilde g\rangle_J\bigr|.
	\]
	We will show that \(\Delta_{B,x}\le4\,\sigma_{B,x}\). Given this, squaring, summing
	over \(B\), integrating over \(x\) and applying \cref{thm:oscillation} gives
	\begin{align*}
	 \int_{\R}\ \sum_{B\text{ dyadic}}\Delta_{B,x}^2\,dx
	 &\le16\int_{\R}\ \sum_{B\text{ dyadic}}\sigma_{B,x}^2\,dx
	 \tag*{(\(\Delta_{B,x}\le4\,\sigma_{B,x}\))}\\
	 &\le16\,C\int_{\R}\tilde g^2
	 \tag*{(\cref{thm:oscillation})}\\
	 &=16\,C\,G.
	 \tag*{(\(\tilde g^2=\tilde g\) and \(\textstyle\int_{\R}\tilde g=G\))}
	\end{align*}

	Now fix \(y\in W\) other than an endpoint of \(W\). Let \(e\) be the endpoint of \(W\)
	farther from \(y\), and let \(J\) be the closed interval between \(y\) and \(e\), so that
	\(B\le|J|<2B\). Since \(\widehat{m_g}(e)=0\) and \(\chi_W\) is affine with slope
	\(\langle\tilde g\rangle_W\), we have
	\begin{align*}
	 \bigl|\widehat{m_g}(y)\bigr|
	 &=\bigl|\widehat{m_g}(y)-\widehat{m_g}(e)\bigr|
	 \tag*{(\(\widehat{m_g}(e)=0\))}\\
	 &=\bigl|m_g(y)-m_g(e)-\langle\tilde g\rangle_W\,(y-e)\bigr|
	 \tag*{(defn.\ of \(\widehat{m_g}\) and \(\chi_W\))}\\
	 &=|J|\cdot\bigl|\langle\tilde g\rangle_J-\langle\tilde g\rangle_W\bigr|.
	 \tag*{(defn.\ of \(\langle\tilde g\rangle_J\))}
	\end{align*}
	The window \(W\) has length \(2B\), just outside the range of lengths in
	\cref{thm:oscillation}. However, for \(0<\delta\le B\) the interval
	\(I_\delta=[x-B,\,x+B-\delta]\subseteq W\) has length in \([B,2B)\), and
	\(\langle\tilde g\rangle_{I_\delta}\to\langle\tilde g\rangle_W\) as \(\delta\to0\) since
	\(m_g\) is continuous. As \(J,I_\delta\subseteq W\subseteq[x-2B,x+2B)\), we get
	\(\bigl|\langle\tilde g\rangle_J-\langle\tilde g\rangle_{I_\delta}\bigr|\le\sigma_{B,x}\)
	for every such \(\delta\), and hence
	\(\bigl|\langle\tilde g\rangle_J-\langle\tilde g\rangle_W\bigr|\le\sigma_{B,x}\). Since
	\(|J|<2B\), this gives \(|\widehat{m_g}(y)|\le2B\cdot\sigma_{B,x}\). This also holds at
	the endpoints of \(W\), where \(\widehat{m_g}=0\). Therefore
	\[
	 B\cdot\Delta_{B,x}=\max_W\widehat{m_g}-\min_W\widehat{m_g}
	 \le2\max_W\bigl|\widehat{m_g}\bigr|\le4B\cdot\sigma_{B,x},
	\]
	that is, \(\Delta_{B,x}\le4\,\sigma_{B,x}\).
\end{proof}

\subsection{Putting everything together}
We are now ready to prove the main lemma of this section.

\staticvariation*

\begin{proof}
	If \(G=0\), then \(|\Omega|=0\) by \cref{prop:localization}. Since every interval
	\(I_i\) has positive length, \(\Omega\) is empty, and so \(V_g(i)=0\) for every \(i\).
	So assume \(G>0\), and let \(L=1+\log_2M\). For \(x\in\R\) lying in some interval
	\(I_i\), we write \(\mathrm{ind}(x)=i\).

	We first rewrite the left-hand side as an integral over \(\Omega\). Since
	\(w_i\,V_g(i)=\int_{I_i}V_g(i)\,dx\), and \(V_g(i)=0\) whenever \(I_i\not\subseteq\Omega\),
	\cref{clm:one-interval} gives
	\begin{align}
	 \sum_{i=1}^{M}w_i\,V_g(i)
	 &=\int_{\Omega}V_g\bigl(\mathrm{ind}(x)\bigr)\,dx\notag\\
	 &\le\int_{\Omega}\Bigl(37+18\sum_{\substack{B\text{ dyadic}\\ w_{\mathrm{ind}(x)}<B\le G}}\Delta_{B,x}\Bigr)\,dx
	 \tag*{(\cref{clm:one-interval})}\\
	 &\le37\,|\Omega|+18\,S_{\mathrm{small}}+18\,S_{\mathrm{large}},
	 \label{eq:main-split}
	\end{align}
	where we split the scales at \(G/M\), that is,
	\[
	 S_{\mathrm{small}}=\int_{\Omega}\sum_{\substack{B\text{ dyadic}\\ w_{\mathrm{ind}(x)}<B\le G/M}}\Delta_{B,x}\,dx
	 \qquad\text{and}\qquad
	 S_{\mathrm{large}}=\int_{\Omega}\sum_{\substack{B\text{ dyadic}\\ G/M<B\le G}}\Delta_{B,x}\,dx.
	\]
	By \cref{prop:localization}, \(|\Omega|\le4G\). We now bound \(S_{\mathrm{small}}\) and
	\(S_{\mathrm{large}}\).

	For \(S_{\mathrm{small}}\), observe that a scale \(B\) contributes at \(x\) only if
	\(w_{\mathrm{ind}(x)}<B\). For a fixed \(B\), the intervals of width less than \(B\) have total
	length less than \(MB\), and \(\Delta_{B,x}\le2\) by \cref{fact:deviation-size}(ii).
	Summing a geometric series, we get
	\[
	 S_{\mathrm{small}}\le\sum_{\substack{B\text{ dyadic}\\ B\le G/M}}2MB\le4G.
	\]

	For \(S_{\mathrm{large}}\), note that there are at most \(L\) dyadic scales in
	\((G/M,G]\). So
	\begin{align*}
	 S_{\mathrm{large}}
	 &\le\bigl(L\,|\Omega|\bigr)^{1/2}
	 \Bigl(\int_{\Omega}\sum_{\substack{B\text{ dyadic}\\ G/M<B\le G}}\Delta_{B,x}^2\,dx\Bigr)^{1/2}
	 \tag*{(Cauchy--Schwarz)}\\
	 &\le\bigl(4LG\bigr)^{1/2}
	 \Bigl(\int_{\R}\sum_{B\text{ dyadic}}\Delta_{B,x}^2\,dx\Bigr)^{1/2}
	 \tag*{(\cref{prop:localization})}\\
	 &=\bigl(4LG\bigr)^{1/2}\cdot O\bigl(G^{1/2}\bigr)=O\bigl(G\sqrt{L}\bigr).
	 \tag*{(\cref{prop:square})}
	\end{align*}
	Plugging the three bounds into \eqref{eq:main-split}, and using \(L\ge1\), we get
	\[
	 \sum_{i=1}^{M}w_i\,V_g(i)\le148\,G+72\,G+O\bigl(G\sqrt{L}\bigr)
	 =O\bigl(G\sqrt{\log_2M}\bigr).\qedhere
	\]
\end{proof}

\paragraph{Acknowledgments.}
The authors would like to thank Kasturi Varadarajan for the many helpful discussions.

\begingroup
\raggedright
\phantomsection
\addcontentsline{toc}{section}{References}
\bibliographystyle{alphaurl}
\bibliography{references}
\endgroup

\end{document}